\PassOptionsToPackage{table}{xcolor}
\documentclass[acmsmall,screen,nonacm]{acmart}
\setcopyright{none}
\usepackage{listings,subcaption,xspace,makecell,fontawesome,tcolorbox,tikz,pifont,multirow,adjustbox,rotating}
\newlength{\portraitwidth}
\AtBeginDocument{\setlength{\portraitwidth}{\textwidth}}
\definecolor{magnitudeS}{HTML}{FFF176}
\definecolor{magnitudeM}{HTML}{FFB74D}
\definecolor{magnitudeL}{HTML}{E57373}
\definecolor{magnitudeN}{HTML}{E0E0E0}
\definecolor{lightgray}{gray}{0.95} %
\definecolor{annoVolume}{HTML}{9A3412}  %
\definecolor{annoBranch}{HTML}{1D4ED8}  %
\definecolor{annoNest}{HTML}{7E22CE}    %
\definecolor{annoLint}{HTML}{047857}    %
\definecolor{patchGray}{HTML}{6B7280}  %
\newcommand{\volumemark}{\,\colorbox{annoVolume!15}{\textcolor{annoVolume}{\scriptsize\ding{192}}}}
\newcommand{\branchmark}{\,\colorbox{annoBranch!15}{\textcolor{annoBranch}{\scriptsize\ding{193}}}}
\newcommand{\nestmark}{\,\colorbox{annoNest!15}{\textcolor{annoNest}{\scriptsize\ding{194}}}}
\newcommand{\lintmark}{\,\colorbox{annoLint!15}{\textcolor{annoLint}{\scriptsize\ding{195}}}}

\newcommand{\stepcirc}[1]{%
  \tikz[baseline=(char.base)]{
    \node[
      circle,
      draw=red,
      fill=red,
      line width=0.4pt,
      inner sep=0.5pt,
      minimum size=0.9em,
      text=white
    ] (char) {\scriptsize\textbf{#1}};
  }%
}

\lstdefinestyle{patch}{
  basicstyle=\ttfamily\scriptsize,
  breaklines=true,
  frame=single,
  numbers=none,
  numberstyle=\tiny\color{gray},
  xleftmargin=2em,
  columns=fullflexible,
  keepspaces=true,
  escapeinside={(*@}{@*)},
  showstringspaces=false,
}

\newcommand{\rqblock}[1]{\par\medskip\noindent{#1}\par\nobreak\smallskip}

\newcommand{\RQone}{\textit{\textbf{RQ\textsubscript{1}: How do LLM-generated patches differ from human-written patches?}}\xspace}

\newcommand{\RQtwo}{\textit{\textbf{RQ\textsubscript{2}: How does the structural quality of LLM-generated patches compare with that of human-written patches?}}\xspace}

\newcommand{\RQthree}{\textit{\textbf{RQ\textsubscript{3}: How do LLM-generated and human-written patches differ in their adherence to coding standards?}}\xspace}

\begin{document}

\title[Same Issues, Different Fixes]{Same Issues, Different Fixes: Code Quality in LLM-Generated and Human-Written Patches}

\author{Issam Oukhay}
\orcid{0009-0005-6196-7455}
\affiliation{%
  \institution{École de technologie supérieure, University of Quebec}
  \city{Montreal}
  \state{Quebec}
  \country{Canada}}
  \email{issam.oukhay.1@ens.etsmtl.ca}

\author{Moataz Chouchen}
\affiliation{%
  \institution{Concordia University, Montreal}
  \city{Montreal}
  \country{Canada}}
\email{moataz.chouchen@concordia.ca}
\orcid{0000-0002-1134-1324}

\author{Ali Ouni}
\affiliation{%
  \institution{École de technologie supérieure, University of Quebec}
  \city{Montreal}
  \country{Canada}}
  \email{ali.ouni@etsmtl.ca}
  \orcid{0000-0003-4708-0362}

\author{Eman Abdullah AlOmar}
\affiliation{%
  \institution{Stevens Institute of Technology, Hoboken, New Jersey}
  \city{Hoboken, New Jersey}
  \country{USA}}
  \email{ealomar@stevens.edu}
  \orcid{0000-0003-1800-9268}

\renewcommand{\shortauthors}{Oukhay et al.}
\begin{abstract}

Large language models (LLMs) are increasingly used in software development workflows to generate code changes that are reviewed and integrated by developers. Their evaluation, however, remains centered on execution-based benchmarks, where success is measured by test pass rates and provide limited insight into code quality. Patches that satisfy the same tests can still differ in maintainability, complexity, modularity, and compliance with coding standards, all of which influence long-term maintenance effort. As a result, it remains unclear whether LLM generated patches achieve correctness with code quality comparable to that of human-written patches. This paper addresses that question through a paired empirical study of patches that resolve the same real-world GitHub issues in SWE-Bench Pro. The study analyzes 704 patch pairs from three Python repositories, comparing LLM generated patches from seven LLMs with the corresponding human-written fixes. The analysis uses established structural code metrics and coding-standard checks to evaluate differences beyond functional correctness. The results indicate that LLM generated patches touches fewer files and a smaller part of the codebase, and more additive than human-written patches, relying more often on inserting new code than on revising existing logic which introduce higher cyclomatic complexity, whereas other structural properties, including coupling and inheritance, remain comparable between the two groups. At the coding-standard level, LLM code shows a mixed profile: they include more documentation, but they more frequently introduce unused imports and overly broad exception handling. These results show that a passing test suite is not a reliable proxy for code quality, LLM patches resolve the same issues as human patches while introducing more complexity and more coding-standard violations. Benchmarks that score agents on functional correctness alone therefore reward this trade-off rather than expose it. We argue that code quality must become a first-class evaluation criterion in agent benchmarks.

\end{abstract}



\maketitle

\section{Introduction}
Large language model (LLM)-based coding tools are becoming part of routine software development and code-review workflows~\cite{robbes2026agentic,duma2026these}. Tools such as GitHub Copilot~\cite{harding2024coding}, ChatGPT~\cite{achiam2023gpt}, and autonomous coding agents translate natural-language requests into code changes ranging from individual functions~\cite{chen2021evaluating} to complete fixes for GitHub issues~\cite{yang2024swe,jimenez2023swe}. This growing adoption is supported by evidence of productivity gains, studies report that developers complete coding tasks faster and finish more tasks with AI assistance~\cite{peng2023impact,ziegler2024measuring}.

As LLM-generated patches enter existing review pipelines, reviewers must assess not only whether a patch works but also whether it is well structured and maintainable~\cite{bacchelli2013expectations}. Widely used benchmarks such as HumanEval~\cite{chen2021evaluating}, MBPP~\cite{austin2021program}, SWE-bench~\cite{jimenez2023swe}, and AIDev~\cite{li2025rise} primarily evaluate functional correctness through test outcomes. A passing test suite does not show that the implementation is simple, modular, or easy to maintain. Two patches that pass the same tests may differ in complexity, coupling, scope, and adherence to coding standards. These differences matter because poorly structured code contributes to technical debt~\cite{kruchten2012technical,das2022technical}, increases debugging effort~\cite{tornhill2022code,lavazza2023empirical}, and raises the cognitive cost of future reviews and maintenance~\cite{kruchten2012technical}.

Recent studies have therefore begun to evaluate properties beyond correctness. Yeti\c{s}tiren et al.~\cite{yeticstiren2023evaluating} used SonarQube to assess the correctness, security, and maintainability of code generated by Copilot, CodeWhisperer, and ChatGPT on HumanEval. Tosi~\cite{tosi2024studying} examined structural quality in LLM-generated solutions to Java programming problems, while Fu et al.~\cite{fu2023security} identified security weaknesses in 29.5\% of Copilot-generated Python snippets. Closest to our work, Chen and Jiang~\cite{chen2025evaluating} compared 4,892 patches from ten agents with developer patches on SWE-bench Verified and found differences in complexity and in the files and functions modified. At the project level, He et al.~\cite{he2025speed} similarly found that the development-speed gains associated with adopting an AI assistant can coincide with long-term quality costs.

Despite this progress, three gaps limit what is known about the quality of LLM-generated patches. First, much of the evidence comes from function-level programming tasks or from benchmark issues with less contextual and architectural complexity than the production-scale issues in SWE-Bench Pro~\cite{chen2021evaluating,austin2021program,deng2025swe}. Such tasks provide limited opportunity to observe how a patch distributes changes across files and affects the surrounding design. Second, prior comparisons with developer patches have largely characterized aggregate patterns rather than estimating paired, issue-level differences across a broad set of quality dimensions~\cite{chen2025evaluating}. An issue-level pairing is important because it holds the task constant: each LLM patch is evaluated against the human patch for the same issue and base commit, reducing confounding from differences in task difficulty. Third, existing studies do not jointly characterize deep structural properties and surface-level coding-standard violations. These layers capture different maintenance costs: structural metrics reflect properties associated with longer-term maintenance effort~\cite{chidamber1994metrics,tornhill2022code}, whereas linter violations affect immediate code review and continuous-integration decisions~\cite{vassallo2020developers,bafatakis2019python}.

To address these gaps, we conducted a paired empirical study of 704 LLM--human patch pairs drawn from 266 Python issues in three production repositories in SWE-Bench Pro~\cite{deng2025swe}. The LLM-generated patches come from seven models: Claude 4.5 Haiku, Claude 4.5 Sonnet, Codex, Gemini 2.5 Pro, GLM 4.5, GPT-5 High, and GPT-OSS. Each LLM patch that passes the benchmark's own tests is compared with the human-written patch for the same issue from the same base commit. We characterize patch structure, measure 26 structural metrics spanning seven design dimensions, and analyze Pylint signals across five coding-standard categories.In this paper, we answer the following research questions:

\hangindent=2mm \hangafter=0
\RQone LLM-generated patches are more localized and more additive than the matched human-written patches. All seven LLMs change a median of one production file, compared with two for humans, and delete fewer lines (medians of 5--9.5 versus 13--15). Their median addition ratios exceed the corresponding human baselines for every model, reaching 0.90.

\hangindent=2mm \hangafter=0

\RQtwo LLM-generated patches increase per-function cyclomatic complexity more than the matched human patches in 65.2\% of instances, whereas the reverse occurs in 17.2\%; the difference is statistically significant for six of the seven LLMs. By contrast, most comparisons for coupling, cohesion, and inheritance are negligible or not statistically significant.

\hangindent=2mm \hangafter=0
\RQthree LLM-generated patches show a mixed coding-standard profile. Five of the seven LLMs introduce fewer missing-docstring violations than their matched human patches, with a large effect for four of them. In the other direction, five LLMs leave more unused imports, with a large effect for GLM, and GPT-5 High introduces more broad exception handlers, also with a large effect.

This paper makes the following contributions:
\begin{enumerate}
    \item A paired, issue-level methodology that compares the effect of an LLM-generated patch with that of the human-written patch for the same GitHub issue and base commit, using Wilcoxon signed-rank tests and Cliff's delta to quantify differences while controlling for task identity.
    \item A two-layer quality assessment that combines 26 structural metrics in seven design dimensions with Pylint signals in five coding-standard categories, connecting long-term design properties with issues visible during review and continuous integration.
    \item A dataset containing 704 matched LLM--human patch pairs, the measurement harness, and the analysis scripts, enabling researchers to reproduce the study and evaluate future models beyond test-pass rates \cite{replication_package}.
\end{enumerate}

For practitioners, these findings identify complexity, unused imports, and broad exception handling as concrete review targets when integrating LLM-generated patches. For researchers and benchmark designers, they show that test outcomes alone can conceal meaningful implementation differences and motivate evaluating code quality alongside functional correctness.

\textbf{Replication Package.} To facilitate replication and further studies, we provide all data and analysis scripts in our replication package \cite{replication_package}.

\textbf{Paper Structure.}  Section~\ref{sec:motivating} presents a motivating example illustrating quality differences. Section~\ref{sec:methodology} describes our study design, data collection, metrics, and statistical procedure. Section~\ref{sec:results} presents empirical results for each research question. Section~\ref{sec:related} reviews related work. Section~\ref{sec:discussion} discusses implications for research and practice. Section~\ref{sec:threats} addresses threats to validity. Section~\ref{sec:conclusion} concludes.

\section{Motivating Example}
\label{sec:motivating}

As an illustrative example, we consider the Ansible issue \# \texttt{748f534}\footnote{\url{https://github.com/ansible/ansible/commit/748f534312f2073a25a87871f5bd05882891b8c4}} which reports that package-manager discovery selects the wrong default on Fedora and Amazon Linux. On a Fedora~38 minimal container where \texttt{microdnf} resolves to \texttt{dnf5}, the fact is set to \texttt{unknown}, and on Fedora~39 and later the collector assumes \texttt{dnf5} even when only \texttt{dnf4} is installed. The fix belongs in a single method, and before any patch is applied that method already has a cyclomatic complexity of 15, nests control flow five levels deep, and is reported by Pylint with \texttt{too-many-branches}. Six of the seven LLMs solve this issue. Figure~\ref{fig:mot-code} shows the starting point together with two of the seven patches.

The human patch (Figure~\ref{fig:mot-human}) replaces the branch structure rather than extending it. The three-way dispatch on distribution is reduced to a two-element loop over the candidate binaries\volumemark, and the remaining version rules are combined into a single boolean guard\lintmark, the one line Pylint later flags as \texttt{too-many-boolean-expressions}. The method's cyclomatic complexity remains at 15, but its nesting falls from five levels to two. The patch also deletes a helper that is no longer used. For the file as a whole, total cyclomatic complexity falls from 45 to 40 and source lines from 115 to 101, making it the only one of the seven patches that reduces the size of the modified file. The \texttt{too-many-branches} diagnostic is removed. The patch also adds a changelog fragment, a form of repository-level maintenance that the test suite does not capture. Gemini~2.5~Pro (Figure~\ref{fig:mot-gemini}) keeps the original control structure and extends it. The three-way dispatch on distribution is preserved\branchmark, and within the Fedora branch Gemini nests its own existence check for \texttt{/usr/bin/dnf}\nestmark, followed by an \texttt{elif} for \texttt{/usr/bin/microdnf} that Pylint later flags\lintmark, and a further nested version check inside the \texttt{yum} fallback\nestmark. Rather than factoring this logic out, the same resolve-and-return block is repeated a second time for the Amazon branch\volumemark\ and a third time for the RHEL family\volumemark, so each additional case adds a branch to the structure already present. Complexity rises from 15 to 21, and nesting increases from five levels to six. The method now returns from 15 separate statements. Pylint reports \texttt{too-many-branches} again after the patch, together with \texttt{too-many-return-statements} and two \texttt{no-else-return} findings. Codex applies a different strategy with a different cost. It reduces the method to a complexity of 7 and two levels of nesting, which is lower than the original value and enough to remove \texttt{too-many-branches}. The removed logic, however, is moved into four new private helpers whose complexities sum to 16. The file therefore becomes 20 lines longer and 5 points more complex in total than before the fix, so the complexity is spread across the class rather than removed. The remaining four patches show variants of the same additive pattern. Sonnet and GLM add cases in place, raising the method to 16 and 17 and nesting to six levels, and both leave the \texttt{too-many-branches} diagnostic in place. Haiku extracts a single helper that absorbs part of the logic but leaves the original method at 13 and five levels deep, keeps the diagnostic, and adds three \texttt{trailing-whitespace} and two \texttt{no-else-return} findings. GPT-5~High reduces the method to a complexity of 12 and removes the diagnostic, and is the only LLM patch that also makes the file smaller, from 115 to 113 source lines. It does so behind a bare \texttt{except Exception}, which Pylint reports as \texttt{broad-except}, and it returns from 11 statements.

These results do not indicate that the LLMs produce low-quality code and the human produces high-quality code. Two of the six LLM patches, Codex and GPT-5~High, remove the same diagnostic that the human patch removes, and GPT-5~High also makes the file smaller. The human patch is not free of findings either: it introduces six \texttt{line-too-long} findings and one \texttt{too-many-boolean-expressions} warning\lintmark, because it replaces nested branches with a single compound condition. What varies across the six LLMs is not whether the issue is resolved, but how: each follows a different repair strategy, extending the branch structure, decomposing it into helpers, or patching around it, and it is this choice of strategy, not a shared shortfall, that raises complexity or introduces coding-standard violations relative to the human patch.

\begin{figure}[!t]
\centering

\begin{subfigure}{\linewidth}
\begin{lstlisting}[style=patch, basicstyle=\ttfamily\tiny,
  title={\scriptsize\textbf{Before the fix} --- \texttt{\_check\_rh\_versions()}: CC 15, nesting 5, \texttt{too-many-branches}}]
 def _check_rh_versions(self, pkg_mgr_name, collected_facts):
     if os.path.exists('/run/ostree-booted'):
         return "atomic_container"
(*@\textcolor{annoBranch}{     if collected\_facts['ansible\_distribution'] == 'Fedora':}\branchmark@*)
         try:
(*@\textcolor{annoNest}{             if int(...major\_version']) < 23:}\nestmark@*)
(*@\textcolor{annoNest}{                 if self.\_pkg\_mgr\_exists('yum'):}@*)
                     pkg_mgr_name = 'yum'
             elif int(...major_version']) >= 39:
                 if self._pkg_mgr_exists('dnf'):
                     pkg_mgr_name = 'dnf5'
         except ValueError:
             pkg_mgr_name = 'dnf'
(*@\textcolor{annoBranch}{     elif collected\_facts['ansible\_distribution'] == 'Amazon':}@*)
         (*@\textcolor{patchGray}{[same nested shape repeated for Amazon]}@*)
(*@\textcolor{annoBranch}{     else:}@*)
         (*@\textcolor{patchGray}{[and again for the RHEL family]}@*)
     return pkg_mgr_name
\end{lstlisting}
\caption{The method the fix has to land in: a three-way dispatch, each arm nesting version checks inside binary-existence checks.}
\label{fig:mot-base}
\end{subfigure}

\vspace{2pt}

\begin{subfigure}{0.49\linewidth}
\begin{lstlisting}[style=patch, basicstyle=\ttfamily\tiny,
  title={\scriptsize\textbf{Human} --- CC 15 (unchanged), nesting 5$\to$2, file $-$14 SLOC}]
+    pkg_mgr_name = self._default_unknown_pkg_mgr
(*@\textcolor{annoVolume}{+    for bin\_path in ('/usr/bin/dnf',}\volumemark@*)
+                     '/usr/bin/microdnf'):
+        if os.path.exists(bin_path):
+            pkg_mgr_name = 'dnf5' if os.path.realpath(
+                bin_path) == '/usr/bin/dnf5' else 'dnf'
+            break
+    try:
+        distro_major_ver = int(
+            collected_facts['..._major_version'])
+    except ValueError:
+        return self._default_unknown_pkg_mgr
(*@\textcolor{annoLint}{+    if (}\lintmark@*)
+        (dist == 'Fedora' and distro_major_ver < 23)
+        or (dist == 'Amazon' and distro_major_ver < 2022)
+        or distro_major_ver < 8
+    ) and any(pm for pm in PKG_MGRS
+              if pm['name'] == 'yum'
+              and os.path.exists(pm['path'])):
+        pkg_mgr_name = 'yum'
+    return pkg_mgr_name
\end{lstlisting}
\caption{Three nested arms collapse into one loop and one guard. Marker~\ding{195} is where the traded-off \texttt{too-many-boolean-expressions} lands.}
\label{fig:mot-human}
\end{subfigure}\hfill
\begin{subfigure}{0.49\linewidth}
\begin{lstlisting}[style=patch, basicstyle=\ttfamily\tiny,
  title={\scriptsize\textbf{Gemini 2.5 Pro} --- CC 15$\to$21, 15 returns}]
(*@\textcolor{annoBranch}{     if collected\_facts.get(...) == 'Fedora':}\branchmark@*)
(*@\textcolor{annoNest}{+        if os.path.exists('/usr/bin/dnf'):}\nestmark@*)
+            if 'dnf5' in os.path.realpath('/usr/bin/dnf'):
+                return 'dnf5'
+            return 'dnf'
(*@\textcolor{annoLint}{+        elif os.path.exists('/usr/bin/microdnf'):}\lintmark@*)
+            if 'dnf5' in os.path.realpath('/usr/bin/microdnf'):
+                return 'dnf5'
+            return 'dnf'
+        elif self._pkg_mgr_exists('yum'):
+            try:
(*@\textcolor{annoNest}{+                if int(...major\_version']) < 22:}\nestmark@*)
+                    return 'yum'
+            except (ValueError, KeyError):
+                pass
+        return 'unknown'
(*@\textcolor{annoBranch}{     elif collected\_facts.get(...) == 'Amazon':}@*)
(*@\textcolor{annoVolume}{         [the same resolve-and-return block again]}\volumemark@*)
(*@\textcolor{annoBranch}{     else:}@*)
(*@\textcolor{annoVolume}{         [and a third time for the RHEL family]}\volumemark@*)
\end{lstlisting}
\caption{The original three-way shape is preserved and each arm is filled in, so every new case is a branch added on top of the existing ones.}
\label{fig:mot-gemini}
\end{subfigure}

\vspace{2pt}
{\centering\scriptsize
  \volumemark~Repeated logic (SLOC, statements) \quad
  \branchmark~Decision points (cyclomatic complexity)\par
  \nestmark~Nested control flow (maximum nesting) \quad
  \lintmark~Line carrying a Pylint diagnostic\par}

\caption{The starting point and two of the seven test-passing patches for Ansible issue \texttt{748f534}. Ellipses abbreviate identifiers and repeated blocks; complete files are in the replication package.}
\label{fig:mot-code}
\end{figure}

\section{Empirical Study Design}
\label{sec:methodology}

The goal of this study is to analyse test-passing patches produced by LLM-based coding agents and by human developers, for the purpose of characterising their internal code quality, with respect to patch structure, structural design properties, and coding-standard conformance, in the context of real GitHub issues from three open-source Python repositories in SWE-Bench Pro.

\subsection{Research Questions}
\label{sec:rqs}

Section~\ref{sec:motivating} showed that patches receiving the same benchmark verdict can differ in size, control-flow structure, and static-analysis findings. We define three research questions to test whether such differences recur across issues and models. The questions move from the observable form of a patch to the properties it leaves in the code base. For each question, we state its motivation and the analysis applied; the measurement procedure common to all three is defined in Section~\ref{sec:measurement} and the statistical procedure in Section~\ref{sec:statistical-analysis}.

\rqblock{\RQone}

\textbf{Motivation.} A reviewer first sees a patch as a set of changed files and changed lines. Patch size and scope affect review effectiveness, integration risk, and maintenance effort~\cite{cohen2006best,purushothaman2005toward,kamei2012large}, and they are visible before any tool is run. Differences in how the two sources compose and distribute a change also indicate different repair strategies, which provides the context needed to interpret the structural results in RQ2 and the coding-standard results in RQ3. We therefore begin by describing how the two sources differ in patch form, before measuring the effect on quality.

\textbf{Approach.} For every retained pair, we compute nine patch-level metrics covering three dimensions. Change volume is measured by the number of added lines, the number of deleted lines, the net change, and the change ratio, defined as added lines divided by total churn, so that a value of 1.0 denotes a purely additive patch~\cite{nagappan2005use,ogenrwot2026ai}. File scope is the number of production files the patch modifies~\cite{kamei2012large,ehsani2026ai}. Change dispersion is measured by four metrics: the Shannon entropy of the distribution of changed lines over the changed files, which is zero when all change falls in a single file~\cite{hassan2009predicting}, the number of distinct directories containing a changed file, the number of distinct first-level directories the patch reaches, and the greatest directory depth of any changed file~\cite{kamei2012large}.

\rqblock{\RQtwo}

\textbf{Motivation.} RQ1 describes how a patch is composed, but not what that composition costs. A larger or more localized patch is not necessarily worse, provided that it keeps complexity low and cohesion intact. RQ2 therefore tests whether the patterns observed in RQ1 correspond to measurable differences in established quality attributes such as complexity, coupling, cohesion, and inheritance~\cite{chowdhury2011using,alomar2019impact}, which are associated with long-term maintenance effort~\cite{chidamber1994metrics,tornhill2022code}. Establishing where the two sources differ and where they do not indicates which properties of a generated patch require additional review.

\textbf{Approach.} For each retained pair and each of the 26 metrics in Table~\ref{tab:quality-attributes-ours}, we measure the modified entities before and after applying each patch. Metrics are reported at file, class, or function level depending on the metric, and entity-level changes are summed to one patch-level value. This yields the matched pair $(\Delta^{\text{human}}_{m,i}, \Delta^{\text{LLM}}_{m,i})$ for every metric $m$ and issue $i$. Results are reported by quality attribute.

\rqblock{\RQthree}

\textbf{Motivation.} Quality assessment in practice extends beyond design-level metrics. Continuous-integration pipelines, code-review tools, and IDE inspections use linters to report coding-standard violations such as missing documentation, inconsistent naming, overly long lines, and unsafe exception handling~\cite{bafatakis2019python}. These findings affect whether a change is accepted, and they cover concerns that no design metric expresses~\cite{vassallo2020developers,beller2016analyzing}. RQ3 therefore asks whether LLM-generated and human-written patches differ in the diagnostics they introduce and remove, and whether any difference recurs across models.

\textbf{Approach.} We run Pylint on each modified file before and after applying each patch. For every patch and message symbol we record the number of diagnostics introduced, the number removed, and the net change, and we group symbols into Pylint's five message categories. Pylint reports a large number of distinct symbols, so to keep the analysis interpretable we report, within each category, the five symbols with the largest absolute Cliff's $\delta$ across the seven LLMs.

\subsection{Study Subjects}
\label{sec:subjects}

\subsubsection{Benchmark Selection}

These questions require a data set in which an LLM-generated patch and a human-written patch belong to the same task and are evaluated from the same starting state. Most code-generation benchmarks do not provide this. HumanEval~\cite{chen2021evaluating} and MBPP~\cite{austin2021program} contain self-contained functions with no surrounding system, and data sets built from agentic pull requests, such as AIDev~\cite{li2025rise}, contain real integration behaviour but no human-written patch for the same issue. We therefore select \textsc{SWE-Bench Pro}~\cite{deng2025swe}. Each instance provides the three elements our design requires: a real GitHub issue, the human-written patch that resolved it, and the exact base commit against which candidate patches are evaluated. This allows the human patch to be treated as a matched observation rather than an external baseline, which removes issue difficulty, repository conventions, and starting code as sources of variation between the two groups. We select SWE-Bench Pro rather than SWE-bench~\cite{jimenez2023swe} because its tasks are larger and more context-dependent~\cite{deng2025swe}, so a patch can distribute changes across files and affect the surrounding design, which is the behaviour we measure. Throughout this paper, a patch ``passes'' when SWE-Bench Pro's evaluation harness reports a PASSED verdict for every test in the instance's suite after the patch is applied to the base commit. This is the same benchmark-provided PASSED/FAILED outcome used to compute the leaderboard pass rates in Table~\ref{tab:pass-rates}, we do not re-run the tests ourselves or verify the verdicts independently.

\subsubsection{Language Scope}
The public release of SWE-Bench Pro contains 731 instances from 11 repositories written in Python, Go, JavaScript, and TypeScript~\cite{deng2025swe}. We restrict the analysis to Python. The reason is comparability of measurements, two of our three tools are Python-specific, DesignitePy~\cite{boloori2025dpy} analyses only Python, and Pylint implements a rule set with no equivalent in other languages. SciTools Understand supports the remaining languages, but does not compute the same metrics for them. Several object-oriented measures in Table~\ref{tab:quality-attributes-ours}, including LCOM and DIT, are undefined for Go, whose type system has no class hierarchy. Covering the other languages would require different tools with different rule sets and different metric definitions. Differences measured across such a mixture could not be attributed to the patches rather than to the tools. Python is also the language used in most prior studies of generated-code quality~\cite{chen2025evaluating,fu2023security}, which makes our results comparable with theirs. We treat the resulting language restriction as a threat to external validity and discuss it in Section~\ref{sec:threats}. The Python subset contains 266 instances from three repositories, \texttt{ansible}, \texttt{openlibrary}, and \texttt{qutebrowser}, which represent 36.4\% of the public benchmark.\footnote{We use the public dataset release at \url{https://huggingface.co/datasets/ScaleAI/SWE-bench_Pro}, accessed in January 2026.}

\subsubsection{LLM Selection}
As of January 2026, the SWE-Bench Pro leaderboard contained 23 public submissions. Several correspond to the same model family in different versions or configurations, and including all of them would give some families more weight than others. We therefore keep the most recent submission of each family. This procedure yields the seven LLMs listed in Table~\ref{tab:pass-rates}: Claude 4.5 Haiku, Claude 4.5 Sonnet, Codex, Gemini 2.5 Pro, GLM 4.5, GPT-5 High, and GPT-OSS. Pass rates on the Python subset range from 18.1\% (GPT-OSS) to 54.1\% (Claude 4.5 Sonnet). Each model solves a different subset of issues, so the analysis is paired within a model and never pools instances across models.

\begin{table}[!t]
\centering
\caption{Selected LLMs, their pass rates on the 266-instance Python subset, and the number of patch pairs entering the quality analysis after the filtering described in Section~\ref{sec:filtering}.}
\label{tab:pass-rates}
\begin{adjustbox}{max width=\linewidth}
\begin{tabular}{@{}l c c c c@{}}
\toprule
\textbf{Model} & \textbf{Passed} & \textbf{Attempted} & \textbf{Pass Rate} & \textbf{Analysed Pairs} \\
\midrule
Claude 4.5 Sonnet & 144 & 266 & 54.1\% & 142 \\
Claude 4.5 Haiku  & 136 & 266 & 51.1\% & 134 \\
GLM 4.5           & 113 & 266 & 42.5\% & 112 \\
Codex             & 105 & 253 & 41.5\% & 105 \\
GPT-5 High        &  91 & 266 & 34.2\% &  89 \\
Gemini 2.5 Pro    &  75 & 266 & 28.2\% &  75 \\
GPT-OSS           &  48 & 265 & 18.1\% &  47 \\
\midrule
\textbf{Total}    & \textbf{712} & & & \textbf{704} \\
\bottomrule
\end{tabular}
\end{adjustbox}
\end{table}

\subsection{Patch Filtering and Pair Construction}
\label{sec:filtering}
\begin{figure}[h]
    \centering
    \includegraphics[width=\textwidth]{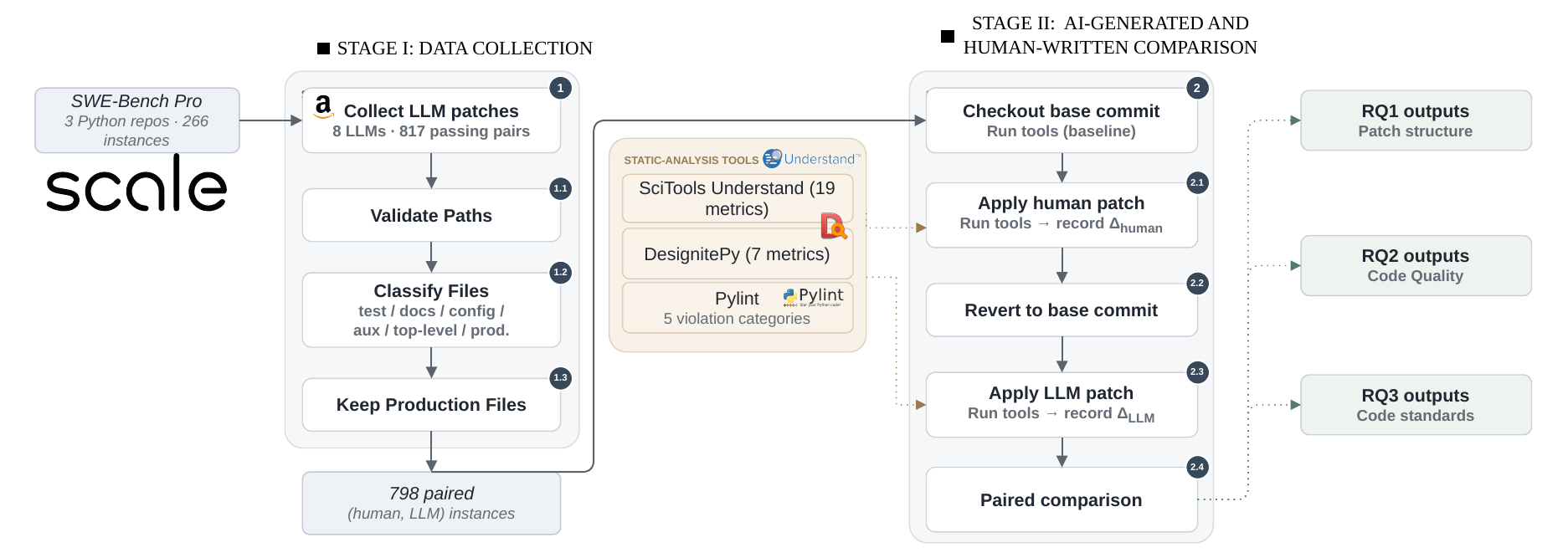}
    \caption{Overview of the study pipeline. Stage~I constructs matched LLM--human patch pairs; Stage~II measures each pair against a common baseline.}
    \label{fig:overview}
\end{figure}

Figure~\ref{fig:overview} shows the full pipeline. Stage~I converts the patches into matched pairs, and Stage~II measures them.

A submitted patch contains more than the fix. LLMs frequently include files that are not part of the change being evaluated, such as regression tests, reproduction scripts, debugging files, and files written to the repository root. Measuring structural quality over these files would not answer our research questions. A model that adds 900 lines of test files next to a 40-line fix would record a large increase in lines of code and in function count, and none of that increase describes the fix. In addition, the models differ substantially in how many such files they submit (Table~\ref{tab:file-filtering}), so retaining them would measure how patches are packaged rather than code quality. We therefore reduce each patch to the production code it changes and apply the same rules to both the LLM-generated and the human-written patches.

Filtering proceeds in three steps.
\begin{enumerate}
    \item \textbf{Path validation (Step~\stepcirc{1.1}).} For every path in the patch hunks, we verify that it exists at the base commit or is created inside an existing repository directory. This step rejects invalid paths and identifies newly created stand-alone files.

    \item \textbf{File classification (Step~\stepcirc{1.2}).} We label the remaining files using deterministic path and extension rules: \emph{test} files (\texttt{test\_*.py}, \texttt{*\_test.py}, \texttt{*\_tests.py}, or under \texttt{test/}, \texttt{tests/}, \texttt{testing/}); \emph{documentation} (\texttt{.md}, \texttt{.rst}, \texttt{.txt}, or under \texttt{doc/}, \texttt{docs/}, \texttt{documentation/}); \emph{configuration} (\texttt{.yaml}, \texttt{.yml}, \texttt{.cfg}, \texttt{.ini}, \texttt{.conf}, \texttt{.toml}, \texttt{.json}, excluding package metadata); \emph{auxiliary scripts} (stand-alone reproduction, debugging, or verification scripts); and \emph{top-level new files} (newly created repository-root files outside the production layout). Rules are applied in priority order, so each file is counted once.

    \item \textbf{Production-code retention (Step~\stepcirc{1.3}).} Python source files outside test directories are retained as production code. All other files are excluded. Auxiliary scripts and top-level new files are reported together as \emph{non-source} in Table~\ref{tab:file-filtering}.
\end{enumerate}

A pair enters Stage~II if we can measure both patches on the same base commit. Of the 712 test-passing pairs, 704 meet this condition. We excluded the other eight because the LLM patch did not apply cleanly or left no file that the tools could parse. Table~\ref{tab:pass-rates} gives the counts per model.  In 10 of the 704 pairs, the LLM patch changes no production file. It edits only tests, documentation, configuration, or helper scripts, which Steps~\stepcirc{1.1}--\stepcirc{1.3} remove. We keep these pairs and set the LLM change to zero for every metric. A patch that passes the tests without touching production code is a real result, not a failed measurement, and dropping such pairs would remove the cases where an LLM solves an issue with the least production code.

Table~\ref{tab:file-filtering} summarizes the file-level results. The LLM-generated patches change 2,091 files, of which 816 (39.0\%) are excluded and 1,275 are retained. The excluded files are mostly tests (452 files, 55.4\%), followed by non-source files (235, 28.8\%), documentation (86, 10.5\%), and configuration (43, 5.3\%). The exclusion rate varies by an order of magnitude between models, from 8.1\% for Gemini to 62.0\% for GLM, and Claude Sonnet and GLM together account for most of the excluded test files. Because the same rules are applied to every model and to the human patches, this variation reflects how the models package their solutions rather than model-specific filtering.

\begin{table}[!t]
\centering
\caption{Per-model file classification and production-code filtering. Category columns are mutually exclusive and sum to \textbf{Dropped}.}
\label{tab:file-filtering}
\begin{adjustbox}{max width=\linewidth}
\begin{tabular}{@{}l c c c c c c c@{}}
\toprule
\textbf{Model} & \textbf{Test} & \textbf{Docs} & \textbf{Config} & \textbf{Non-source} & \textbf{Dropped} & \textbf{Total} & \textbf{\% Drop} \\
\midrule
Claude Haiku & 40 & 15 & 10 & 2 & 67 & 312 & 21.5\% \\
Claude Sonnet & 133 & 60 & 12 & 24 & 229 & 507 & 45.2\% \\
Codex & 8 & 1 & 7 & 45 & 61 & 242 & 25.2\% \\
Gemini & 2 & 4 & 2 & 6 & 14 & 173 & 8.1\% \\
GLM & 253 & 6 & 7 & 74 & 340 & 548 & 62.0\% \\
GPT-5 High & 4 & 0 & 2 & 74 & 80 & 213 & 37.6\% \\
GPT-OSS & 12 & 0 & 3 & 10 & 25 & 96 & 26.0\% \\
\midrule
\textbf{Total} & \textbf{452} & \textbf{86} & \textbf{43} & \textbf{235} & \textbf{816} & \textbf{2,091} & \textbf{39.0\%} \\
\bottomrule
\end{tabular}
\end{adjustbox}

\vspace{2pt}
\end{table}

\subsection{Quality Measurement}
\label{sec:measurement}

\subsubsection{Measurement Procedure}
For each retained pair we perform the before--after procedure shown in Step~\stepcirc{2}. We check out the issue's base commit, which represents the repository immediately before the human fix, and measure it with all three tools. We apply the human-written patch (Step~\stepcirc{2.1}), measure again, and record its before--after change. We then reset the repository to the same base commit (Step~\stepcirc{2.2}), apply the matched LLM-generated patch (Step~\stepcirc{2.3}), and repeat the measurement. The harness treats both sources identically. It derives the changed-file set from the unified diff, verifies that set against the working tree after \texttt{git apply}, measures the before and after revisions, and resets the repository before processing the next patch. Therefore, both patches are measured with the same tool versions, the same configuration, the same repository state, and the same file-selection rules, so any difference between them can be attributed to the patches.

For metric $m$, issue $i$, and source $s \in \{\text{human}, \text{LLM}\}$, the change produced by the patch is
\[
\Delta^{s}_{m,i} = M^{s,\text{after}}_{m,i} - M^{\text{before}}_{m,i},
\]
and the paired observation used in the analysis is $(\Delta^{\text{human}}_{m,i}, \Delta^{\text{LLM}}_{m,i})$ (Step~\stepcirc{2.4}).

\subsubsection{Structural Metrics}

\label{sec:quality-metrics}
\begin{table}[!t]
\fontsize{6}{7}\selectfont
\centering
\caption{Quality attributes, software metrics, and source tool. An upward arrow (\(\uparrow\)) indicates that a higher value is conventionally interpreted as worse for that attribute. Metrics without an arrow are context-dependent: the sign of $\Delta$ does not map to better or worse without knowing the intent of the patch. \textbf{U} = SciTools Understand; \textbf{D} = DesignitePy. Pylint is used separately for RQ3}
\label{tab:quality-attributes-ours}
\begin{adjustbox}{max width=\linewidth}
\begin{tabular}{@{}l l c@{}}
\toprule
\textbf{Quality Attribute} & \textbf{Software Metric} & \textbf{Tool} \\
\midrule
Cohesion
  & Lack of Cohesion in Methods (LCOM)~$\uparrow$~\cite{chidamber1994metrics} & D \\
\midrule
Coupling
  & Coupling Between Objects (CBO)~$\uparrow$~\cite{chidamber1994metrics} & U \\
  & Response For Class (RFC)~$\uparrow$~\cite{chidamber1994metrics} & U \\
  & Fan-in (FANIN)~\cite{henry1981software} & D \\
  & Fan-out (FANOUT)~$\uparrow$~\cite{henry1981software} & D \\
\midrule
Complexity
  & Cyclomatic Complexity (CC)~$\uparrow$~\cite{mccabe1976complexity} & D \\
  & Weighted Methods per Class (WMC)~$\uparrow$~\cite{chidamber1994metrics} & U \\
  & Maximum Nesting Level (MaxNest)~$\uparrow$~\cite{misra2018suite} & U \\
  & Number of Paths (NPATH)~$\uparrow$~\cite{nejmeh1988npath} & U \\
\midrule
Inheritance
  & Depth of Inheritance Tree (DIT)~$\uparrow$~\cite{chidamber1994metrics} & D \\
  & Number of Children (NOC)~$\uparrow$~\cite{chidamber1994metrics} & U \\
  & Base Classes (IFANIN)~$\uparrow$~\cite{alomar2019impact} & U \\
\midrule
Encapsulation
  & Number of Public Fields (NOPF)~$\uparrow$~\cite{lorenz1994object} & D \\
  & Number of Public Methods (NOPM)~\cite{lorenz1994object} & D \\
\midrule
Abstraction
  & Declared Methods (CountDeclMethod)~\cite{lorenz1994object} & U \\
  & Number of Methods (NOM)~\cite{lorenz1994object} & U \\
  & Number of Fields (NOF)~\cite{lorenz1994object} & U \\
\midrule
Design Size
  & Lines of Code (LOC)~\cite{fenton2014software} & U \\
  & Comment Lines of Code (CLOC)~\cite{fenton2014software} & U \\
  & Total Lines (NL)~\cite{fenton2014software} & U \\
  & Blank Lines of Code (BLOC)~\cite{fenton2014software} & U \\
  & Number of Statements (STMTC)~\cite{fenton2014software} & U \\
  & Number of Classes~\cite{alomar2019impact} & U \\
  & Number of Functions~\cite{alomar2019impact} & U \\
  & Number of Instance Methods (NIM)~\cite{alomar2019impact} & U \\
  & Number of Instance Variables (NIV)~\cite{alomar2019impact} & U \\
\bottomrule
\end{tabular}
\end{adjustbox}
\end{table}

We measure structural quality with 26 metrics taken from the Chidamber--Kemerer suite~\cite{chidamber1994metrics} and established extensions~\cite{alomar2019impact,misra2018suite,shivashankar2024better,shivashankar2025enhancing,henry1981software,fenton2014software,lorenz1994object}. Table~\ref{tab:quality-attributes-ours} maps each metric to one of seven quality attributes: cohesion, coupling, complexity, inheritance, encapsulation, abstraction, and design size. Reporting attributes rather than individual numbers keeps the analysis interpretable, and grouping metrics in this way is common in studies that relate measurements to internal quality properties~\cite{sharma2020we,alomar2019impact}. SciTools Understand provides 19 of the 26 metrics and is widely used in empirical software-engineering research~\cite{suh2024empirical,jin2024pyanalyzer,noei2025empirical,zhan2025just,alomar2019impact,sharma2020empirical,han2022code}. DesignitePy~\cite{boloori2025dpy} provides the seven Python-specific metrics that Understand does not compute. Not every metric has a quality direction. For metrics marked with an upward arrow in Table~\ref{tab:quality-attributes-ours}, a higher value is conventionally interpreted as less desirable, so a positive $\Delta$ indicates a change in the unfavorable direction. The remaining metrics are context-dependent: adding a method, a field, or a line of code can be required by the issue, and the sign of $\Delta$ cannot be interpreted as an improvement or a degradation without knowing the intent of the patch. We report these metrics descriptively and do not combine any metric into a composite quality score.

\subsubsection{Coding-Standard Diagnostics}

Structural metrics describe design properties but not the issues that a reviewer or a CI pipeline reports during integration. We therefore also use Pylint, a widely used Python linter that has been applied in empirical work on coding standards~\cite{bafatakis2019python,vassallo2020developers,beller2016analyzing}. Pylint reports individual message symbols, such as \texttt{missing-function-docstring}, \texttt{unused-import}, \texttt{too-many-branches}, and \texttt{broad-except}, and assigns each to one of five categories: convention (C), refactor (R), warning (W), error (E), and fatal (F). For each patch and symbol we record the number of diagnostics \emph{introduced} (present after the patch but not before), the number \emph{removed} (present before but not after), and the net change
\[
\Delta_{\text{net}} = \text{introduced} - \text{removed}.
\]
A positive net change means that the patch leaves more diagnostics of that symbol than it found. We report the introduced and removed counts separately, and not only the net value, because this distinguishes a patch that adds new diagnostics from one that does not remove existing ones.

\subsubsection{Entity-Level Aggregation}

Static analyzers report at different levels of granularity: some metrics are defined per file, some per class, and some per function. To obtain one value per patch, we sum the entity-level changes over all modified entities. The patch-level change in LCOM, for example, is the sum of the class-level LCOM changes across every class the patch modifies. Summation preserves the total effect of a patch that changes several entities, whereas a mean would hide it.

\subsection{Statistical Analysis}
\label{sec:statistical-analysis}

All analyses are paired, because each LLM-generated patch has a human-written counterpart for the same issue. Pairing allows a difference to be attributed to the patch rather than to the task, and it is the reason we do not compare the two groups as independent samples. We use rank-based procedures. The observed distributions are non-normal, and many metrics contain a large proportion of zero changes. We confirm non-normality with the Shapiro--Wilk test~\cite{yap2011comparisons}, which rejects the null hypothesis of normality across the analysed (LLM, metric) and (LLM, symbol) units. For each LLM and each outcome, we apply a two-sided Wilcoxon signed-rank test~\cite{wilcoxon1992individual}.
\[
d_i = \Delta_{\text{LLM},i} - \Delta_{\text{human},i}.
\]
The test evaluates whether the distribution of non-zero paired differences is centred at zero. We use a two-sided alternative because both directions are informative: an LLM patch may produce a larger or a smaller change than the human patch. We set $\alpha = 0.05$ and report the resulting $p$-values. Statistical significance does not establish practical importance, especially at these sample sizes, where small differences can reach significance. We therefore report Cliff's $\delta$~\cite{cliff1993dominance} with every test. A positive $\delta$ indicates that LLM-generated patches tend to produce larger values, and a negative $\delta$ indicates that human-written patches do. Following Romano et al.~\cite{romano2006appropriate}, we classify $|\delta|$ as negligible ($|\delta| < 0.147$), small ($0.147 \leq |\delta| < 0.33$), medium ($0.33 \leq |\delta| < 0.474$), or large ($|\delta| \geq 0.474$). Where a result is statistically significant but the effect size is negligible, we report it as such and do not interpret it as a meaningful difference.

\section{Empirical Study Results and Discussions}
\label{sec:results}

\subsection{\RQone}

 Table~\ref{tab:patch-structure} reports patch-level structural metrics for each of the seven LLMs against its matched human counterpart. Three patterns emerge, LLMs and humans differ in how change is \emph{composed} (volume), they differ in how change is \emph{scoped} (files), but they target the same architectural levels (dispersion).

\textit{\underline{Volume.}} Across the four volume metrics, the comparison is nuanced. For Lines Added, five LLMs show negligible effect sizes for Lines Added, though three of these (Sonnet, Codex, GPT-5H) still reach statistical significance at p<0.05, a divergence too small to matter practically despite being detectable, while two diverge in the opposite direction: Gemini adds fewer lines than humans and GPT-OSS does likewise. Lines Deleted, by contrast, exhibit a gap: every LLM removes fewer lines than its matched human with effect sizes ranging from negligible to medium across the seven models. The composition of change captures this asymmetry most clearly. Every LLM's Change Ratio (additions divided by total churn) exceeds the human baseline of 0.75--0.80, reaching 0.77--0.90; Haiku and Sonnet show the strongest tilt (0.89 and 0.90, both medium effect) while Gemini sits at the conservative end (negligible). Net Change reflects the combined effect: five of the seven LLMs produce larger net patches than humans (small effects), while Gemini and GPT-OSS again move in the opposite direction. We read this as an additive default in LLM-generated patches, regardless of whether the overall patch is verbose or compact, LLMs resolve issues by appending new code rather than restructuring or removing existing logic, a pattern humans break by deleting roughly twice as many lines per patch.

\textit{\underline{Scope.}} Every LLM has a median Files Changed of one, while every human has a median of two (small to medium effect for all seven comparisons). Sonnet, GPT-5H confine their changes to a single file just as tightly as Gemini and GPT-OSS. Humans, on the contrary, routinely touch a second file along with the primary fix, a second production file whose effect on internal quality we analyze in RQ2.

\textit{\underline{Dispersion.}} The single-file scope forces two of the four dispersion metrics: Entropy is zero for every LLM (versus 0.59--0.87 for humans) and Unique Directories is one for every LLM (versus two for humans). The remaining two metrics, however, separate signal from artifact. Top-Level Directories are identical for LLMs and humans (median of one for both, all effects negligible), and Max Depth is identical at four for both groups. When humans extend their patches to a second file, they remain within the same top-level module and the same depth in the directory tree. LLMs and humans therefore share the same architectural locus; the dispersion gap is purely lateral, between sibling files within the same module, not vertical into deeper layers of the project.

RQ1 portrays LLMs as making more localized and more additive changes than humans. The seven LLMs fall into three behavioural clusters defined  by patch volume: a verbose cluster (Haiku, Sonnet, GPT-5H) producing the largest additive patches, with GPT-5H adding the most lines of any LLM; a verbose-rewriter cluster (Codex) that adds while deleting more than its peers; and a conservative cluster (Gemini, GPT-OSS) producing patches smaller than the human baseline. What unites all three clusters, however, are the axes that distinguish them collectively from human authors: a single-file scope, an additive composition, and a reluctance to delete. This localized, additive style raises the central question of RQ2: does packing the entire fix into one file with mostly new code preserve quality, or does it concentrate complexity, coupling, and design debt at the point of edit?

\begin{tcolorbox}\textbf{Summary of RQ1.} Compared to the human patch for the same issue, LLM patches are more localized (a single production file vs. two), delete fewer lines, and weight change toward addition rather than restructuring
\end{tcolorbox}

\begin{table}[t]
\centering
\caption{Patch-level metrics of LLM-generated and human-written patches.}
\label{tab:patch-structure}
\resizebox{\textwidth}{!}{%
\begin{tabular}{lrrcrrcrrcrrcrrcrrcrrc}
\toprule
 & \multicolumn{3}{c}{\textbf{Haiku}} & \multicolumn{3}{c}{\textbf{Sonnet}} & \multicolumn{3}{c}{\textbf{Codex}} & \multicolumn{3}{c}{\textbf{Gemini}} & \multicolumn{3}{c}{\textbf{GLM}} & \multicolumn{3}{c}{\textbf{GPT-5H}} & \multicolumn{3}{c}{\textbf{GPT-OSS}} \\
\cmidrule(lr){2-4} \cmidrule(lr){5-7} \cmidrule(lr){8-10} \cmidrule(lr){11-13} \cmidrule(lr){14-16} \cmidrule(lr){17-19} \cmidrule(lr){20-22}
\textbf{Metric} & \textbf{LLM} & \textbf{Human} & \textbf{Sig.} & \textbf{LLM} & \textbf{Human} & \textbf{Sig.} & \textbf{LLM} & \textbf{Human} & \textbf{Sig.} & \textbf{LLM} & \textbf{Human} & \textbf{Sig.} & \textbf{LLM} & \textbf{Human} & \textbf{Sig.} & \textbf{LLM} & \textbf{Human} & \textbf{Sig.} & \textbf{LLM} & \textbf{Human} & \textbf{Sig.} \\
\midrule

Lines Added & 45.00 & 37.00 & \cellcolor{magnitudeN}N & 45.00 & 40.00 & \cellcolor{magnitudeN}N* & 49.50 & 37.00 & \cellcolor{magnitudeN}N* & 25.00 & 37.00 & \cellcolor{magnitudeM}M**** & 41.00 & 36.50 & \cellcolor{magnitudeN}N & 52.00 & 40.00 & \cellcolor{magnitudeN}N* & 30.00 & 37.50 & \cellcolor{magnitudeS}S** \\
Lines Deleted & 6.000 & 13.00 & \cellcolor{magnitudeM}M**** & 5.000 & 13.00 & \cellcolor{magnitudeS}S**** & 9.500 & 13.00 & \cellcolor{magnitudeN}N* & 6.000 & 13.00 & \cellcolor{magnitudeS}S**** & 7.000 & 15.00 & \cellcolor{magnitudeM}M**** & 7.000 & 13.00 & \cellcolor{magnitudeS}S*** & 5.000 & 15.00 & \cellcolor{magnitudeM}M*** \\
Net Change & 31.00 & 24.00 & \cellcolor{magnitudeS}S**** & 38.00 & 23.00 & \cellcolor{magnitudeS}S**** & 33.00 & 22.00 & \cellcolor{magnitudeS}S*** & 14.00 & 22.00 & \cellcolor{magnitudeS}S** & 32.00 & 20.50 & \cellcolor{magnitudeS}S**** & 40.00 & 22.00 & \cellcolor{magnitudeS}S**** & 24.00 & 24.50 & \cellcolor{magnitudeN}N \\
Change Ratio (add/total) & 0.889 & 0.783 & \cellcolor{magnitudeM}M**** & 0.897 & 0.767 & \cellcolor{magnitudeM}M**** & 0.820 & 0.787 & \cellcolor{magnitudeS}S**** & 0.774 & 0.759 & \cellcolor{magnitudeN}N* & 0.847 & 0.748 & \cellcolor{magnitudeS}S**** & 0.869 & 0.776 & \cellcolor{magnitudeS}S**** & 0.835 & 0.801 & \cellcolor{magnitudeS}S* \\
Files Changed & 1.000 & 2.000 & \cellcolor{magnitudeS}S**** & 1.000 & 2.000 & \cellcolor{magnitudeS}S**** & 1.000 & 2.000 & \cellcolor{magnitudeS}S**** & 1.000 & 2.000 & \cellcolor{magnitudeS}S**** & 1.000 & 2.000 & \cellcolor{magnitudeS}S**** & 1.000 & 2.000 & \cellcolor{magnitudeM}M**** & 1.000 & 2.000 & \cellcolor{magnitudeM}M*** \\
Entropy & 0.000 & 0.773 & \cellcolor{magnitudeS}S**** & 0.000 & 0.852 & \cellcolor{magnitudeS}S**** & 0.000 & 0.745 & \cellcolor{magnitudeS}S**** & 0.000 & 0.871 & \cellcolor{magnitudeS}S**** & 0.000 & 0.814 & \cellcolor{magnitudeS}S**** & 0.000 & 0.586 & \cellcolor{magnitudeM}M**** & 0.000 & 0.652 & \cellcolor{magnitudeS}S*** \\
Unique Directories & 1.000 & 2.000 & \cellcolor{magnitudeS}S**** & 1.000 & 2.000 & \cellcolor{magnitudeS}S**** & 1.000 & 2.000 & \cellcolor{magnitudeS}S**** & 1.000 & 2.000 & \cellcolor{magnitudeS}S*** & 1.000 & 2.000 & \cellcolor{magnitudeS}S**** & 1.000 & 2.000 & \cellcolor{magnitudeM}M**** & 1.000 & 2.000 & \cellcolor{magnitudeS}S** \\
Top-Level Directories & 1.000 & 1.000 & \cellcolor{magnitudeN}N** & 1.000 & 1.000 & \cellcolor{magnitudeN}N* & 1.000 & 1.000 & \cellcolor{magnitudeN}N & 1.000 & 1.000 & \cellcolor{magnitudeN}N & 1.000 & 1.000 & \cellcolor{magnitudeN}N** & 1.000 & 1.000 & \cellcolor{magnitudeN}N* & 1.000 & 1.000 & \cellcolor{magnitudeN}N \\
Max Depth & 4.000 & 4.000 & \cellcolor{magnitudeN}N**** & 4.000 & 4.000 & \cellcolor{magnitudeN}N*** & 4.000 & 4.000 & \cellcolor{magnitudeN}N*** & 4.000 & 4.000 & \cellcolor{magnitudeN}N* & 4.000 & 4.000 & \cellcolor{magnitudeN}N*** & 4.000 & 4.000 & \cellcolor{magnitudeN}N*** & 4.000 & 4.000 & \cellcolor{magnitudeN}N** \\
\bottomrule
\end{tabular}}
\end{table}

\subsection{\RQtwo}

\begin{figure*}[tp]
    \captionsetup[subfigure]{skip=2pt}
    \centering

    \begin{subfigure}{0.49\linewidth}
        \centering
        \includegraphics[width=\linewidth]{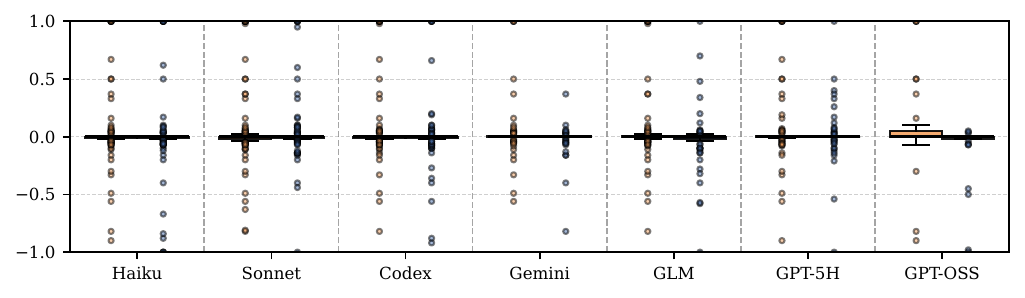}
        \caption{LCOM}
        \label{fig:lcom}
    \end{subfigure}
    \begin{subfigure}{0.49\linewidth}
        \centering
        \includegraphics[width=\linewidth]{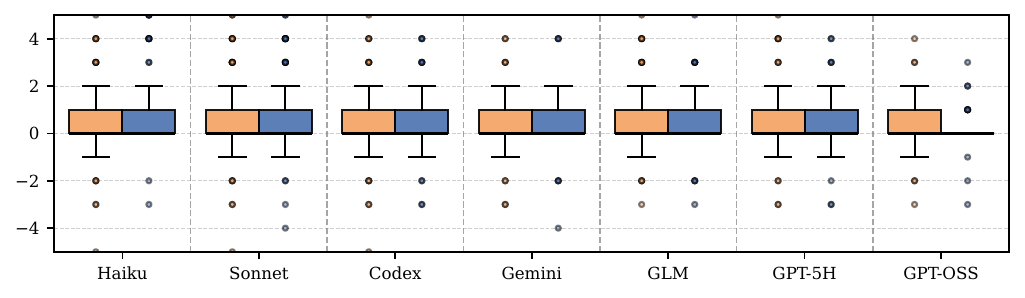}
        \caption{CBO}
        \label{fig:cbo}
    \end{subfigure}

    \begin{subfigure}{0.49\linewidth}
        \centering
        \includegraphics[width=\linewidth]{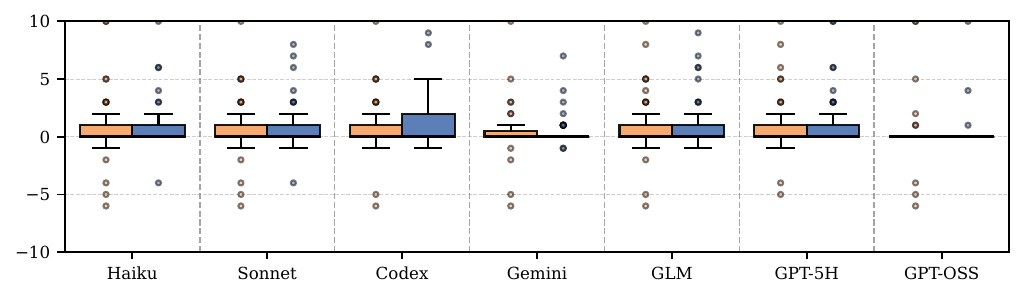}
        \caption{RFC}
        \label{fig:rfc}
    \end{subfigure}
    \begin{subfigure}{0.49\linewidth}
        \centering
        \includegraphics[width=\linewidth]{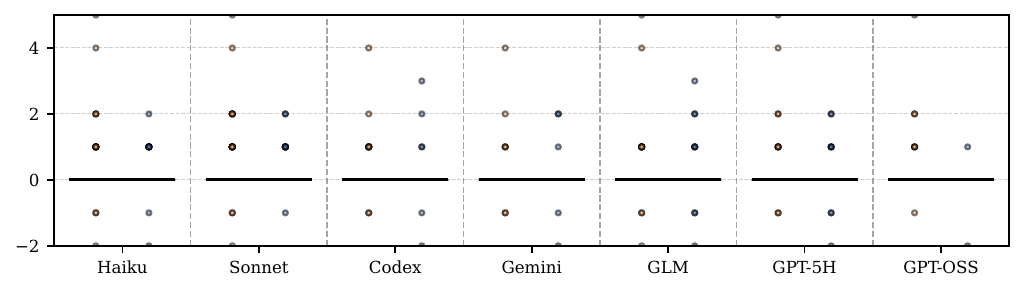}
        \caption{FANIN}
        \label{fig:fanin}
    \end{subfigure}

    \begin{subfigure}{0.49\linewidth}
        \centering
        \includegraphics[width=\linewidth]{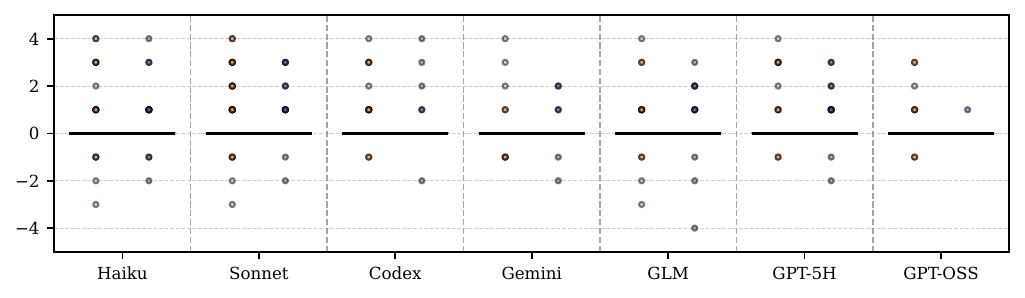}
        \caption{FANOUT}
        \label{fig:fanout}
    \end{subfigure}
    \begin{subfigure}{0.49\linewidth}
        \centering
        \includegraphics[width=\linewidth]{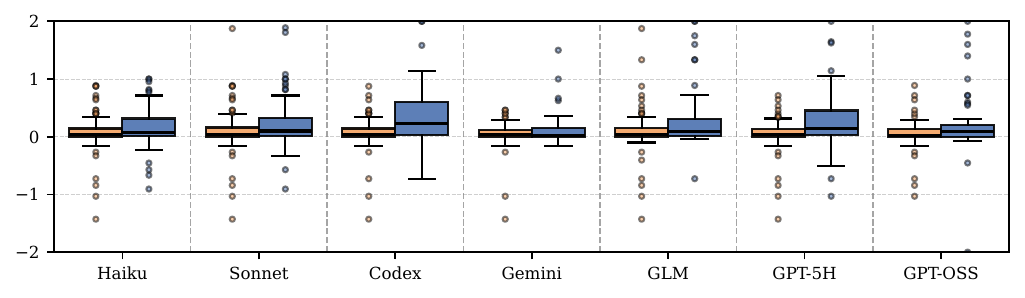}
        \caption{CC}
        \label{fig:cc}
    \end{subfigure}

    \begin{subfigure}{0.49\linewidth}
        \centering
        \includegraphics[width=\linewidth]{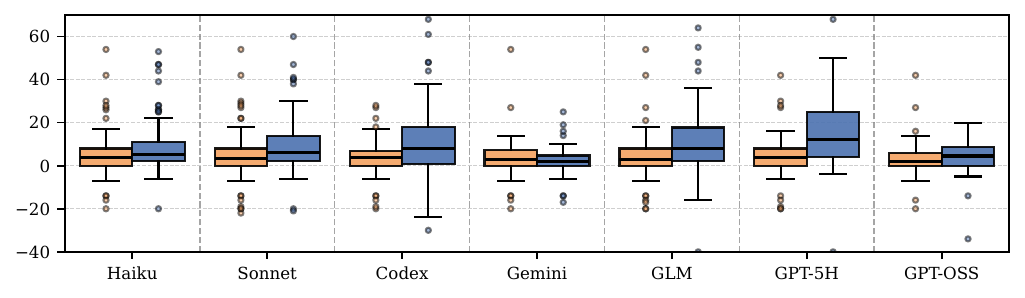}
        \caption{WMC}
        \label{fig:wmc}
    \end{subfigure}
    \begin{subfigure}{0.49\linewidth}
        \centering
        \includegraphics[width=\linewidth]{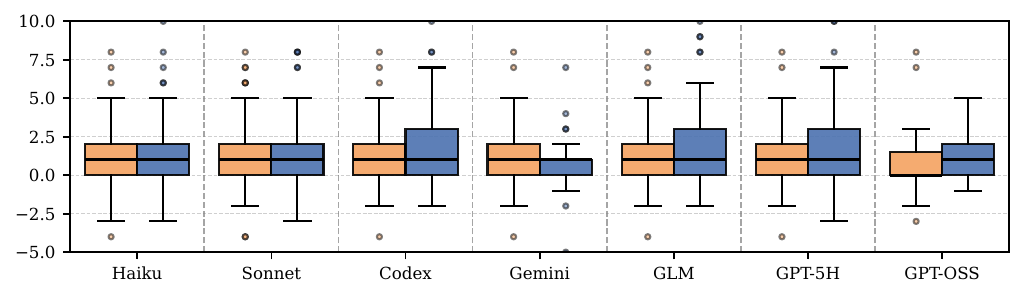}
        \caption{MaxNest}
        \label{fig:maxnest}
    \end{subfigure}

    \begin{subfigure}{0.49\linewidth}
        \centering
        \includegraphics[width=\linewidth]{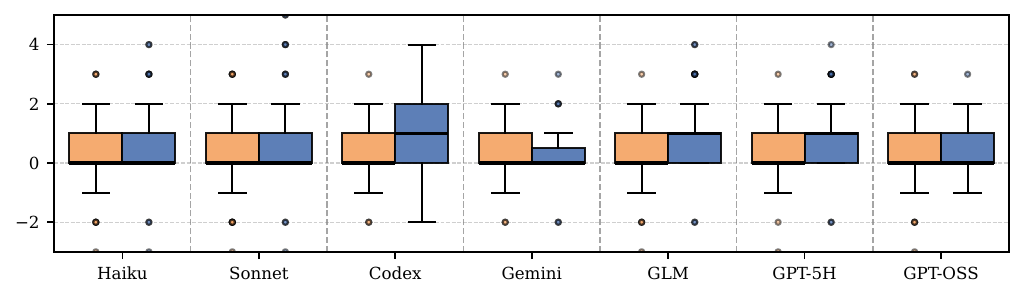}
        \caption{NPATH}
        \label{fig:npath}
    \end{subfigure}
    \begin{subfigure}{0.49\linewidth}
        \centering
        \includegraphics[width=\linewidth]{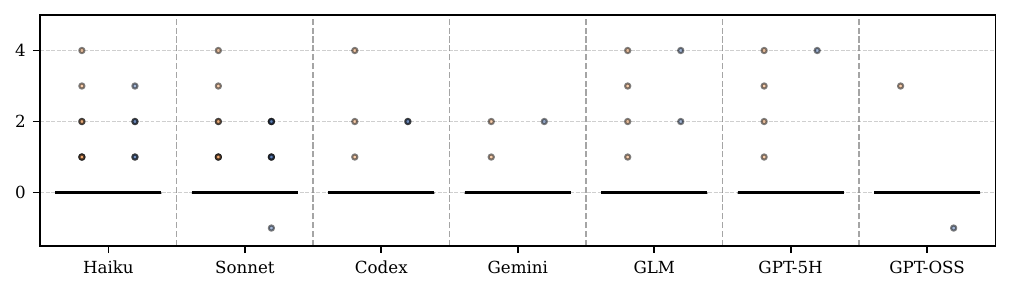}
        \caption{DIT}
        \label{fig:dit}
    \end{subfigure}

    \begin{subfigure}{0.49\linewidth}
        \centering
        \includegraphics[width=\linewidth]{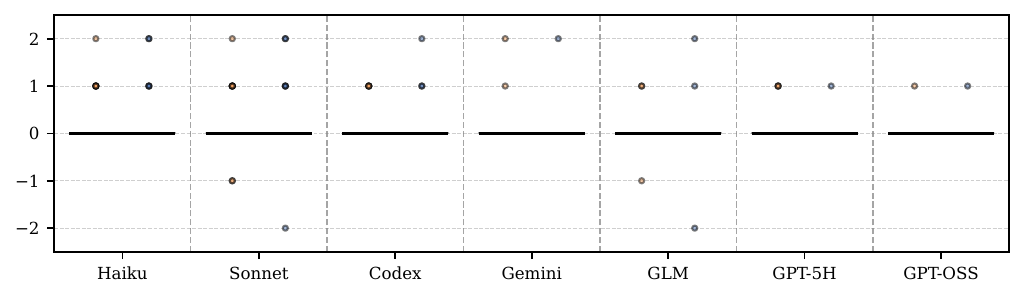}
        \caption{NOC}
        \label{fig:noc}
    \end{subfigure}
    \begin{subfigure}{0.49\linewidth}
        \centering
        \includegraphics[width=\linewidth]{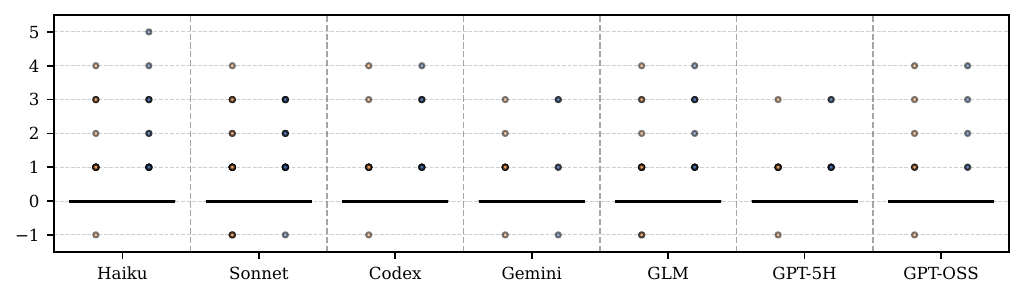}
        \caption{IFANIN}
        \label{fig:ifanin}
    \end{subfigure}

    \begin{subfigure}{0.49\linewidth}
        \centering
        \includegraphics[width=\linewidth]{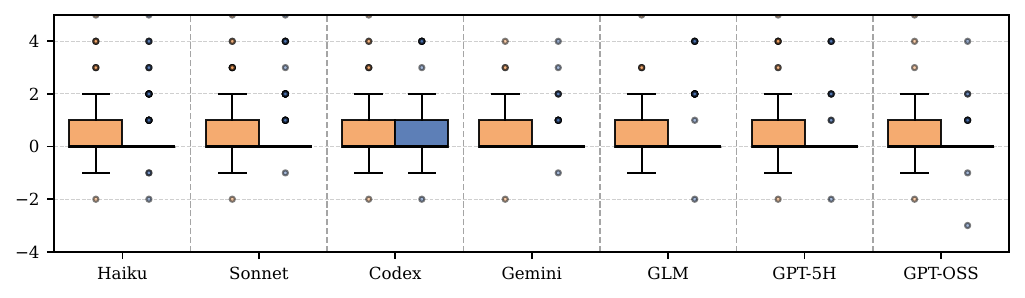}
        \caption{NOPF}
        \label{fig:nopf}
    \end{subfigure}
    \begin{subfigure}{0.49\linewidth}
        \centering
        \includegraphics[width=\linewidth]{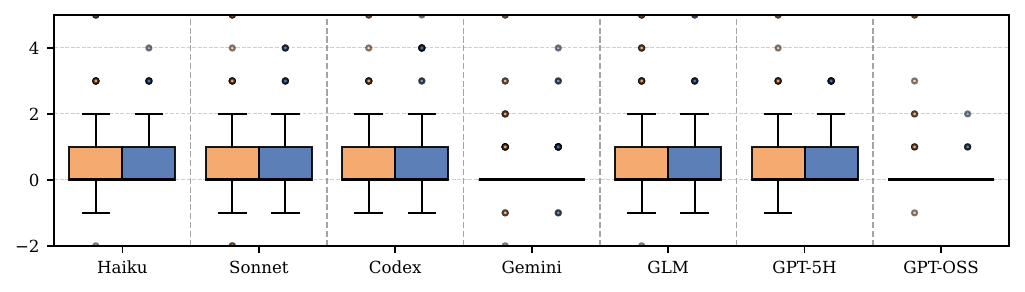}
        \caption{WMC(CountDeclMethod)}
        \label{fig:wmcdecl}
    \end{subfigure}

    \caption{Boxplots of metrics values of pre- and post-submitted patches.}
    \Description{Performance comparison by metric.}

    \label{fig:metrics-box-plot-1}
\end{figure*}

\begin{figure*}[tp]
    \captionsetup[subfigure]{skip=2pt}
    \centering
    \begin{subfigure}{0.49\linewidth}
        \centering
        \includegraphics[width=\linewidth]{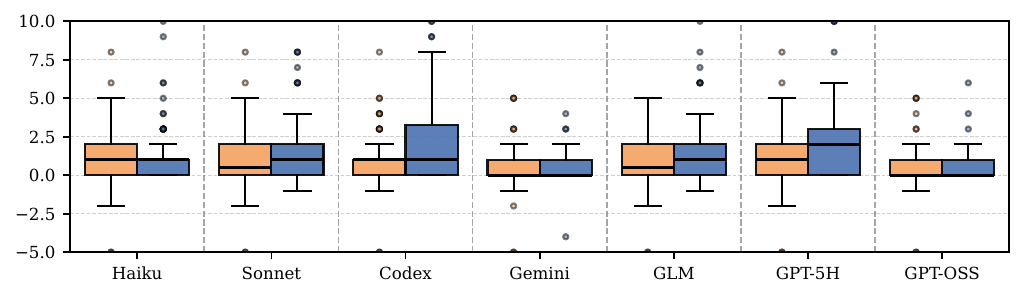}
        \caption{NOM}
        \label{fig:nom}
    \end{subfigure}
    \begin{subfigure}{0.49\linewidth}
        \centering
        \includegraphics[width=\linewidth]{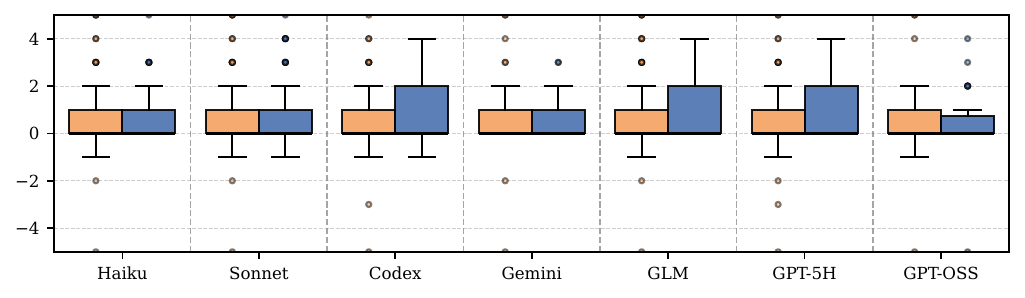}
        \caption{NOPM}
        \label{fig:nopm}
    \end{subfigure}

    \begin{subfigure}{0.49\linewidth}
        \centering
        \includegraphics[width=\linewidth]{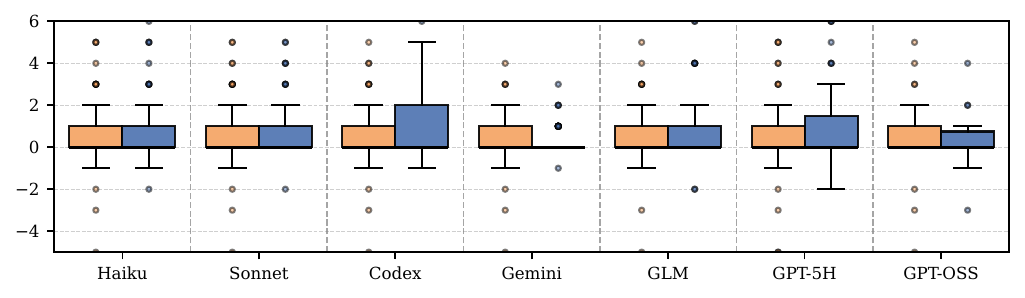}
        \caption{NOF}
        \label{fig:nof}
    \end{subfigure}
    \begin{subfigure}{0.49\linewidth}
        \centering
        \includegraphics[width=\linewidth]{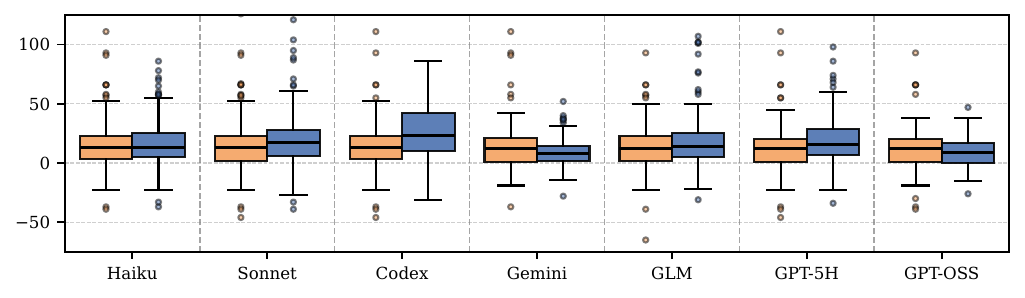}
        \caption{LOC}
        \label{fig:loc}
    \end{subfigure}

    \begin{subfigure}{0.49\linewidth}
        \centering
        \includegraphics[width=\linewidth]{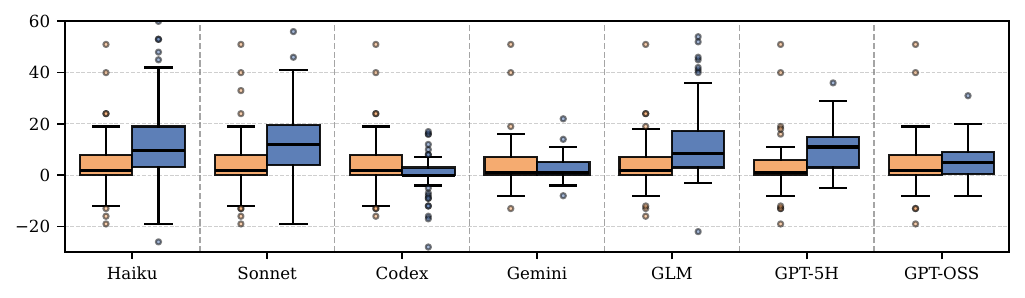}
        \caption{CLOC}
        \label{fig:cloc}
    \end{subfigure}
    \begin{subfigure}{0.49\linewidth}
        \centering
        \includegraphics[width=\linewidth]{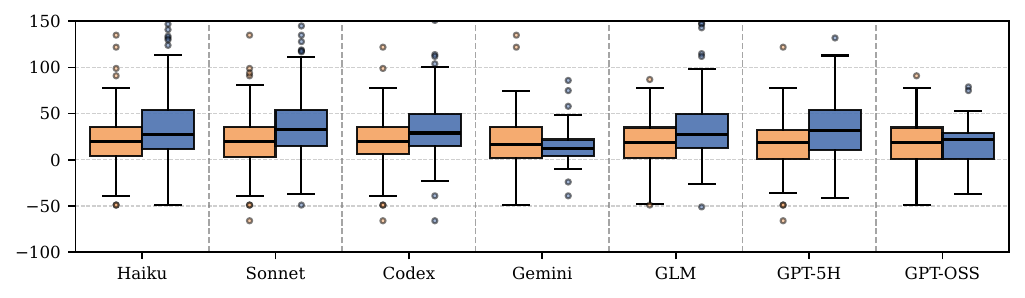}
        \caption{NL}
        \label{fig:nl}
    \end{subfigure}

    \begin{subfigure}{0.49\linewidth}
        \centering
        \includegraphics[width=\linewidth]{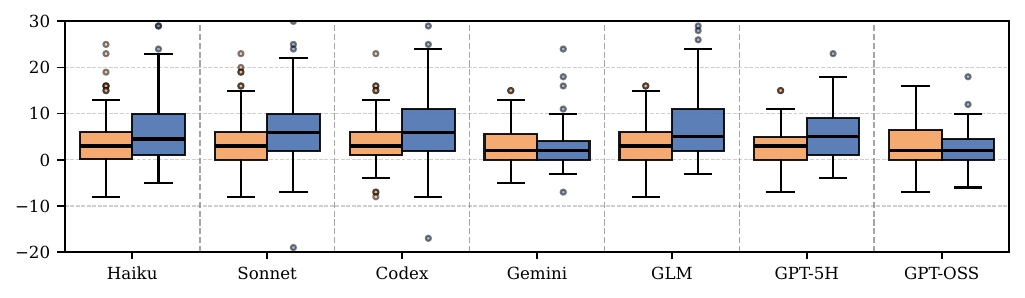}
        \caption{BLOC}
        \label{fig:bloc}
    \end{subfigure}
    \begin{subfigure}{0.49\linewidth}
        \centering
        \includegraphics[width=\linewidth]{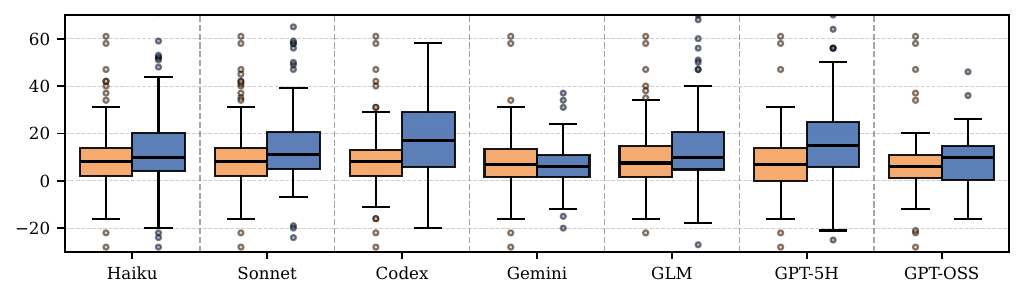}
        \caption{STMTC}
        \label{fig:stmtc}
    \end{subfigure}

    \begin{subfigure}{0.49\linewidth}
        \centering
        \includegraphics[width=\linewidth]{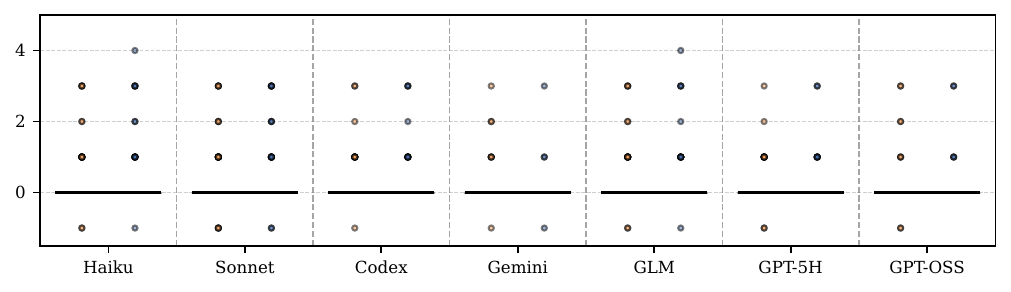}
        \caption{CDL}
        \label{fig:cdl}
    \end{subfigure}
    \begin{subfigure}{0.49\linewidth}
        \centering
        \includegraphics[width=\linewidth]{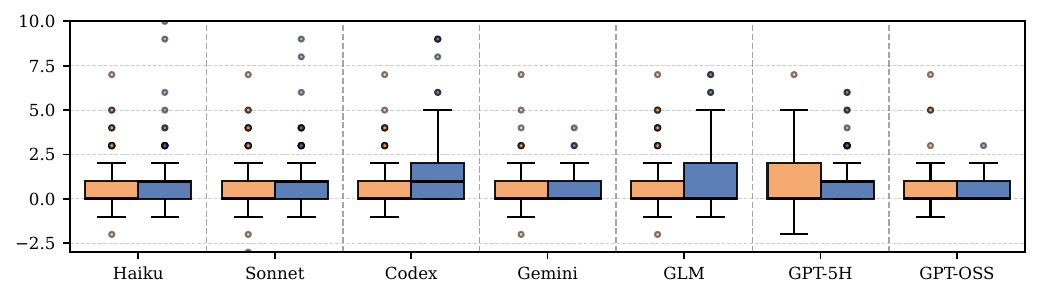}
        \caption{NF}
        \label{fig:nf}
    \end{subfigure}

    \begin{subfigure}{0.49\linewidth}
        \centering
        \includegraphics[width=\linewidth]{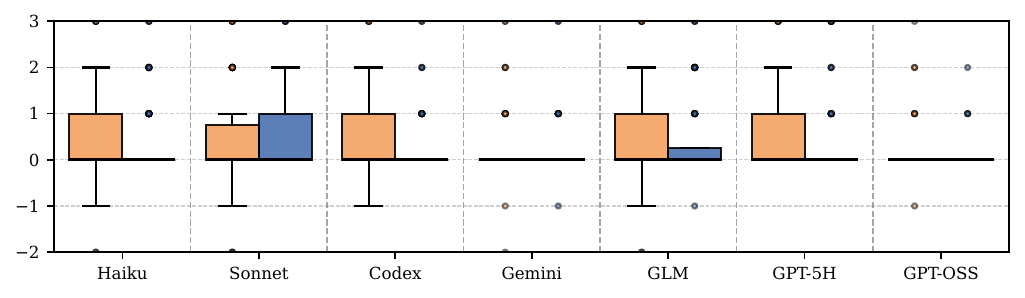}
        \caption{NIM}
        \label{fig:nim}
    \end{subfigure}
    \begin{subfigure}{0.49\linewidth}
        \centering
        \includegraphics[width=\linewidth]{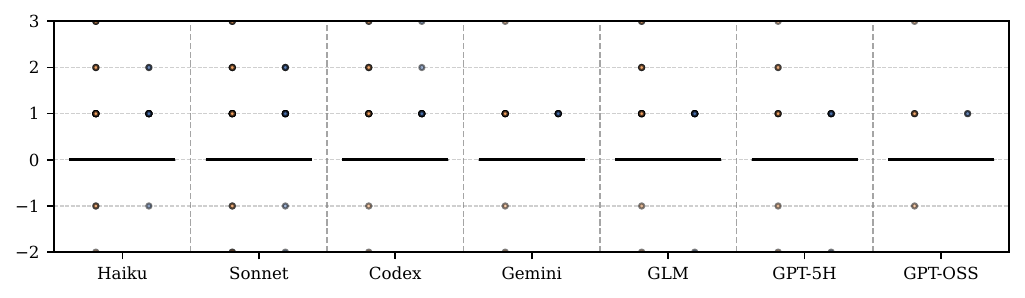}
        \caption{NIV}
        \label{fig:niv}
    \end{subfigure}

    \caption{Boxplots of metrics values of pre- and post-submitted patches.}
    \Description{Performance comparison by metric.}
    \label{fig:metrics-box-plot-2}
    
\end{figure*}

\begin{table*}[t]
\centering
\setlength{\tabcolsep}{3pt}
\renewcommand{\arraystretch}{1.1}
\caption{Structural metric differences between LLM-generated and human-written patches.}
\label{tab:all_models_llm_vs_gold}
\resizebox{1\textwidth}{!}{
\begin{tabular}{ll r r r r c r r r r c r r r r c r r r r c r r r r c r r r r c r r r r c}
\toprule
\textbf{Quality Attr.} & \textbf{Metric} & \multicolumn{5}{c}{\textbf{Haiku}} & \multicolumn{5}{c}{\textbf{Sonnet}} & \multicolumn{5}{c}{\textbf{Codex}} & \multicolumn{5}{c}{\textbf{Gemini}} & \multicolumn{5}{c}{\textbf{GLM}} & \multicolumn{5}{c}{\textbf{GPT-5H}} & \multicolumn{5}{c}{\textbf{GPT-OSS}} \\
\cmidrule(lr){3-7} \cmidrule(lr){8-12} \cmidrule(lr){13-17} \cmidrule(lr){18-22} \cmidrule(lr){23-27} \cmidrule(lr){28-32} \cmidrule(lr){33-37}
\textbf{} & \textbf{} & \textbf{Gold} & \textbf{LLM} & \textbf{$p$} & \textbf{$\delta$} & \textbf{Mag.} & \textbf{Gold} & \textbf{LLM} & \textbf{$p$} & \textbf{$\delta$} & \textbf{Mag.} & \textbf{Gold} & \textbf{LLM} & \textbf{$p$} & \textbf{$\delta$} & \textbf{Mag.} & \textbf{Gold} & \textbf{LLM} & \textbf{$p$} & \textbf{$\delta$} & \textbf{Mag.} & \textbf{Gold} & \textbf{LLM} & \textbf{$p$} & \textbf{$\delta$} & \textbf{Mag.} & \textbf{Gold} & \textbf{LLM} & \textbf{$p$} & \textbf{$\delta$} & \textbf{Mag.} & \textbf{Gold} & \textbf{LLM} & \textbf{$p$} & \textbf{$\delta$} & \textbf{Mag.} \\
\midrule

\multirow{1}{*}{Cohesion}& LCOM & 0.00 & 0.00 & 0.575 & -0.030 & \cellcolor{magnitudeN}(N) & 0.00 & 0.00 & 0.845 & -0.001 & \cellcolor{magnitudeN}(N) & 0.00 & 0.00 & 0.352 & -0.028 & \cellcolor{magnitudeN}(N) & 0.00 & 0.00 & 0.280 & -0.067 & \cellcolor{magnitudeN}(N) & 0.00 & 0.00 & 0.264 & -0.055 & \cellcolor{magnitudeN}(N) & 0.00 & 0.00 & 0.908 & 0.006 & \cellcolor{magnitudeN}(N) & 0.00 & 0.00 & \textbf{*} & -0.244 & \cellcolor{magnitudeS}(S) \\
\midrule

\multirow{4}{*}{Coupling} & CBO & 0.00 & 0.00 & 0.145 & 0.056 & \cellcolor{magnitudeN}(N) & 0.00 & 0.00 & 0.584 & 0.004 & \cellcolor{magnitudeN}(N) & 0.00 & 0.00 & \textbf{*} & 0.099 & \cellcolor{magnitudeN}(N) & 0.00 & 0.00 & 0.355 & -0.063 & \cellcolor{magnitudeN}(N) & 0.00 & 0.00 & 0.462 & 0.004 & \cellcolor{magnitudeN}(N) & 0.00 & 0.00 & 0.146 & 0.062 & \cellcolor{magnitudeN}(N) & 0.00 & 0.00 & 0.258 & -0.063 & \cellcolor{magnitudeN}(N) \\
\cmidrule(lr){2-37}
 & RFC & 0.00 & 0.00 & 0.991 & 0.006 & \cellcolor{magnitudeN}(N) & 0.00 & 0.00 & 0.333 & 0.013 & \cellcolor{magnitudeN}(N) & 0.00 & 0.00 & \textbf{*} & 0.033 & \cellcolor{magnitudeN}(N) & 0.00 & 0.00 & 0.170 & -0.011 & \cellcolor{magnitudeN}(N) & 0.00 & 0.00 & 0.988 & -0.003 & \cellcolor{magnitudeN}(N) & 0.00 & 0.00 & 0.669 & -0.009 & \cellcolor{magnitudeN}(N) & 0.00 & 0.00 & 0.419 & -0.009 & \cellcolor{magnitudeN}(N) \\
\cmidrule(lr){2-37}
& Fan-In & 0.00 & 0.00 & 0.252 & -0.010 & \cellcolor{magnitudeN}(N) & 0.00 & 0.00 & 0.161 & -0.031 & \cellcolor{magnitudeN}(N) & 0.00 & 0.00 & 0.206 & -0.046 & \cellcolor{magnitudeN}(N) & 0.00 & 0.00 & 0.521 & -0.026 & \cellcolor{magnitudeN}(N) & 0.00 & 0.00 & 0.626 & -0.017 & \cellcolor{magnitudeN}(N) & 0.00 & 0.00 & 0.500 & -0.034 & \cellcolor{magnitudeN}(N) & 0.00 & 0.00 & 0.432 & -0.044 & \cellcolor{magnitudeN}(N) \\
\cmidrule(lr){2-37}
 & Fan-Out & 0.00 & 0.00 & 0.596 & -0.004 & \cellcolor{magnitudeN}(N) & 0.00 & 0.00 & 0.178 & -0.025 & \cellcolor{magnitudeN}(N) & 0.00 & 0.00 & 0.241 & -0.038 & \cellcolor{magnitudeN}(N) & 0.00 & 0.00 & 0.946 & -0.002 & \cellcolor{magnitudeN}(N) & 0.00 & 0.00 & 0.996 & 0.008 & \cellcolor{magnitudeN}(N) & 0.00 & 0.00 & 0.864 & 0.006 & \cellcolor{magnitudeN}(N) & 0.00 & 0.00 & 0.639 & -0.025 & \cellcolor{magnitudeN}(N) \\
\midrule

\multirow{4}{*}{Complexity} & CC & 0.04 & 0.08 & \textbf{***} & 0.190 & \cellcolor{magnitudeS}(S) & 0.03 & 0.10 & \textbf{***} & 0.242 & \cellcolor{magnitudeS}(S) & 0.04 & 0.22 & \textbf{***} & 0.372 & \cellcolor{magnitudeM}(M) & 0.03 & 0.03 & 0.052 & 0.059 & \cellcolor{magnitudeN}(N) & 0.04 & 0.09 & \textbf{***} & 0.264 & \cellcolor{magnitudeS}(S) & 0.04 & 0.14 & \textbf{***} & 0.352 & \cellcolor{magnitudeM}(M) & 0.03 & 0.08 & \textbf{**} & 0.203 & \cellcolor{magnitudeS}(S) \\
\cmidrule(lr){2-37}
 & WMC & 2.00 & 3.00 & \textbf{***} & 0.152 & \cellcolor{magnitudeS}(S) & 2.00 & 4.00 & \textbf{***} & 0.209 & \cellcolor{magnitudeS}(S) & 2.00 & 6.00 & \textbf{***} & 0.353 & \cellcolor{magnitudeM}(M) & 2.00 & 2.00 & 0.307 & -0.059 & \cellcolor{magnitudeN}(N) & 3.00 & 4.00 & \textbf{***} & 0.211 & \cellcolor{magnitudeS}(S) & 2.00 & 5.00 & \textbf{***} & 0.326 & \cellcolor{magnitudeS}(S) & 1.00 & 3.00 & \textbf{*} & 0.157 & \cellcolor{magnitudeS}(S) \\
\cmidrule(lr){2-37}
 & MaxNest & 1.00 & 1.00 & \textbf{***} & 0.143 & \cellcolor{magnitudeN}(N) & 1.00 & 1.00 & \textbf{***} & 0.196 & \cellcolor{magnitudeS}(S) & 1.00 & 1.00 & \textbf{***} & 0.287 & \cellcolor{magnitudeS}(S) & 1.00 & 1.00 & 0.478 & -0.037 & \cellcolor{magnitudeN}(N) & 1.00 & 1.00 & \textbf{***} & 0.226 & \cellcolor{magnitudeS}(S) & 1.00 & 1.00 & \textbf{***} & 0.245 & \cellcolor{magnitudeS}(S) & 0.00 & 1.00 & \textbf{*} & 0.152 & \cellcolor{magnitudeS}(S) \\
\cmidrule(lr){2-37}
 & NPATH & 0.00 & 0.00 & \textbf{***} & 0.180 & \cellcolor{magnitudeS}(S) & 0.00 & 0.00 & \textbf{***} & 0.206 & \cellcolor{magnitudeS}(S) & 0.00 & 1.00 & \textbf{***} & 0.349 & \cellcolor{magnitudeM}(M) & 0.00 & 0.00 & 0.618 & -0.013 & \cellcolor{magnitudeN}(N) & 0.00 & 1.00 & \textbf{***} & 0.289 & \cellcolor{magnitudeS}(S) & 0.00 & 1.00 & \textbf{***} & 0.301 & \cellcolor{magnitudeS}(S) & 0.00 & 0.00 & 0.123 & 0.115 & \cellcolor{magnitudeN}(N) \\
\midrule

\multirow{3}{*}{Inheritance} & DIT & 0.00 & 0.00 & 0.991 & -0.007 & \cellcolor{magnitudeN}(N) & 0.00 & 0.00 & 0.657 & -0.014 & \cellcolor{magnitudeN}(N) & 0.00 & 0.00 & 0.556 & 0.000 & \cellcolor{magnitudeN}(N) & 0.00 & 0.00 & 0.317 & -0.013 & \cellcolor{magnitudeN}(N) & 0.00 & 0.00 & \textbf{*} & -0.027 & \cellcolor{magnitudeN}(N) & 0.00 & 0.00 & 0.555 & -0.011 & \cellcolor{magnitudeN}(N) & 0.00 & 0.00 & 0.317 & -0.024 & \cellcolor{magnitudeN}(N) \\
\cmidrule(lr){2-37}

& NOC & 0.00 & 0.00 & 0.157 & 0.001 & \cellcolor{magnitudeN}(N) & 0.00 & 0.00 & 0.178 & -0.014 & \cellcolor{magnitudeN}(N) & 0.00 & 0.00 & 0.556 & 0.001 & \cellcolor{magnitudeN}(N) & 0.00 & 0.00 & 0.317 & -0.013 & \cellcolor{magnitudeN}(N) & 0.00 & 0.00 & 1.000 & 0.000 & \cellcolor{magnitudeN}(N) & 0.00 & 0.00 & 0.994 & -0.011 & \cellcolor{magnitudeN}(N) & 0.00 & 0.00 & 1.000 & 0.000 & \cellcolor{magnitudeN}(N) \\
\cmidrule(lr){2-37}
 & IFANIN & 0.00 & 0.00 & 0.203 & 0.001 & \cellcolor{magnitudeN}(N) & 0.00 & 0.00 & 1.000 & -0.000 & \cellcolor{magnitudeN}(N) & 0.00 & 0.00 & 0.467 & 0.010 & \cellcolor{magnitudeN}(N) & 0.00 & 0.00 & 0.268 & -0.038 & \cellcolor{magnitudeN}(N) & 0.00 & 0.00 & 0.751 & -0.008 & \cellcolor{magnitudeN}(N) & 0.00 & 0.00 & 0.989 & -0.011 & \cellcolor{magnitudeN}(N) & 0.00 & 0.00 & 1.000 & -0.001 & \cellcolor{magnitudeN}(N) \\
\midrule

\multirow{2}{*}{Encapsulation} & NOPF & 0.00 & 0.00 & 0.158 & -0.054 & \cellcolor{magnitudeN}(N) & 0.00 & 0.00 & 0.365 & -0.038 & \cellcolor{magnitudeN}(N) & 0.00 & 0.00 & \textbf{**} & 0.038 & \cellcolor{magnitudeN}(N) & 0.00 & 0.00 & 0.053 & -0.110 & \cellcolor{magnitudeN}(N) & 0.00 & 0.00 & 0.503 & -0.025 & \cellcolor{magnitudeN}(N) & 0.00 & 0.00 & 0.464 & -0.017 & \cellcolor{magnitudeN}(N) & 0.00 & 0.00 & 0.350 & -0.087 & \cellcolor{magnitudeN}(N) \\
\cmidrule(lr){2-37}

& NOPM & 0.00 & 0.00 & 0.477 & 0.044 & \cellcolor{magnitudeN}(N) & 0.00 & 0.00 & \textbf{**} & 0.102 & \cellcolor{magnitudeN}(N) & 0.00 & 0.00 & \textbf{***} & 0.118 & \cellcolor{magnitudeN}(N) & 0.00 & 0.00 & 0.145 & -0.056 & \cellcolor{magnitudeN}(N) & 0.00 & 0.00 & \textbf{***} & 0.129 & \cellcolor{magnitudeN}(N) & 0.00 & 0.00 & \textbf{***} & 0.199 & \cellcolor{magnitudeS}(S) & 0.00 & 0.00 & 0.826 & 0.009 & \cellcolor{magnitudeN}(N) \\
\midrule

\multirow{3}{*}{Abstraction} & Declarative Methods & 0.00 & 0.00 & 0.990 & -0.006 & \cellcolor{magnitudeN}(N) & 0.00 & 0.00 & 0.927 & 0.026 & \cellcolor{magnitudeN}(N) & 0.00 & 0.00 & \textbf{*} & 0.039 & \cellcolor{magnitudeN}(N) & 0.00 & 0.00 & 0.266 & -0.001 & \cellcolor{magnitudeN}(N) & 0.00 & 0.00 & 0.784 & -0.012 & \cellcolor{magnitudeN}(N) & 0.00 & 0.00 & 0.332 & 0.021 & \cellcolor{magnitudeN}(N) & 0.00 & 0.00 & 0.593 & -0.014 & \cellcolor{magnitudeN}(N) \\
\cmidrule(lr){2-37}
& NOM & 1.00 & 1.00 & 0.395 & 0.037 & \cellcolor{magnitudeN}(N) & 0.00 & 1.00 & \textbf{**} & 0.123 & \cellcolor{magnitudeN}(N) & 1.00 & 1.00 & \textbf{***} & 0.220 & \cellcolor{magnitudeS}(S) & 0.00 & 0.00 & 0.148 & -0.028 & \cellcolor{magnitudeN}(N) & 1.00 & 1.00 & \textbf{***} & 0.136 & \cellcolor{magnitudeN}(N) & 1.00 & 2.00 & \textbf{***} & 0.216 & \cellcolor{magnitudeS}(S) & 0.00 & 0.00 & 0.788 & -0.054 & \cellcolor{magnitudeN}(N) \\
\cmidrule(lr){2-37}
& NOF & 0.00 & 0.00 & 0.411 & -0.035 & \cellcolor{magnitudeN}(N) & 0.00 & 0.00 & 0.289 & -0.050 & \cellcolor{magnitudeN}(N) & 0.00 & 0.00 & \textbf{***} & 0.093 & \cellcolor{magnitudeN}(N) & 0.00 & 0.00 & 0.312 & -0.099 & \cellcolor{magnitudeN}(N) & 0.00 & 0.00 & 0.124 & -0.020 & \cellcolor{magnitudeN}(N) & 0.00 & 0.00 & \textbf{*} & 0.051 & \cellcolor{magnitudeN}(N) & 0.00 & 0.00 & 0.916 & -0.050 & \cellcolor{magnitudeN}(N) \\

\midrule
\multirow{9}{*}{Design Size} & NL & 20.00 & 27.00 & \textbf{***} & 0.193 & \cellcolor{magnitudeS}(S) & 20.00 & 33.00 & \textbf{***} & 0.272 & \cellcolor{magnitudeS}(S) & 20.00 & 29.00 & \textbf{***} & 0.202 & \cellcolor{magnitudeS}(S) & 17.00 & 12.00 & \textbf{*} & -0.108 & \cellcolor{magnitudeN}(N) & 19.00 & 27.50 & \textbf{***} & 0.243 & \cellcolor{magnitudeS}(S) & 19.00 & 32.00 & \textbf{***} & 0.309 & \cellcolor{magnitudeS}(S) & 19.00 & 22.00 & 0.641 & -0.004 & \cellcolor{magnitudeN}(N) \\
\cmidrule(lr){2-37}
 & LOC & 13.00 & 13.00 & \textbf{*} & 0.046 & \cellcolor{magnitudeN}(N) & 13.00 & 17.00 & \textbf{***} & 0.117 & \cellcolor{magnitudeN}(N) & 13.00 & 23.00 & \textbf{***} & 0.267 & \cellcolor{magnitudeS}(S) & 12.00 & 8.00 & \textbf{*} & -0.122 & \cellcolor{magnitudeN}(N) & 12.50 & 14.00 & \textbf{*} & 0.101 & \cellcolor{magnitudeN}(N) & 12.00 & 16.00 & \textbf{***} & 0.192 & \cellcolor{magnitudeS}(S) & 12.00 & 9.00 & 0.857 & -0.052 & \cellcolor{magnitudeN}(N) \\
\cmidrule(lr){2-37}
 & BLOC & 3.00 & 4.50 & \textbf{***} & 0.218 & \cellcolor{magnitudeS}(S) & 3.00 & 6.00 & \textbf{***} & 0.267 & \cellcolor{magnitudeS}(S) & 3.00 & 6.00 & \textbf{***} & 0.325 & \cellcolor{magnitudeS}(S) & 2.00 & 2.00 & 0.324 & -0.051 & \cellcolor{magnitudeN}(N) & 3.00 & 5.00 & \textbf{***} & 0.311 & \cellcolor{magnitudeS}(S) & 3.00 & 5.00 & \textbf{***} & 0.225 & \cellcolor{magnitudeS}(S) & 2.00 & 2.00 & 0.687 & -0.052 & \cellcolor{magnitudeN}(N) \\
\cmidrule(lr){2-37}
 & CLOC & 2.00 & 9.50 & \textbf{***} & 0.447 & \cellcolor{magnitudeM}(M) & 2.00 & 12.00 & \textbf{***} & 0.497 & \cellcolor{magnitudeL}(L) & 2.00 & 0.00 & \textbf{***} & -0.305 & \cellcolor{magnitudeS}(S) & 1.00 & 1.00 & 0.382 & -0.063 & \cellcolor{magnitudeN}(N) & 2.00 & 8.50 & \textbf{***} & 0.427 & \cellcolor{magnitudeM}(M) & 1.00 & 11.00 & \textbf{***} & 0.516 & \cellcolor{magnitudeL}(L) & 2.00 & 5.00 & \textbf{*} & 0.224 & \cellcolor{magnitudeS}(S) \\
\cmidrule(lr){2-37}
 & STMTC & 8.00 & 10.00 & \textbf{***} & 0.146 & \cellcolor{magnitudeN}(N) & 8.00 & 11.00 & \textbf{***} & 0.191 & \cellcolor{magnitudeS}(S) & 8.00 & 17.00 & \textbf{***} & 0.357 & \cellcolor{magnitudeM}(M) & 7.00 & 6.00 & 0.201 & -0.079 & \cellcolor{magnitudeN}(N) & 7.50 & 10.00 & \textbf{***} & 0.193 & \cellcolor{magnitudeS}(S) & 7.00 & 15.00 & \textbf{***} & 0.317 & \cellcolor{magnitudeS}(S) & 6.00 & 10.00 & \textbf{*} & 0.155 & \cellcolor{magnitudeS}(S) \\
\cmidrule(lr){2-37}
 & Classes & 0.00 & 0.00 & 0.530 & -0.006 & \cellcolor{magnitudeN}(N) & 0.00 & 0.00 & 0.763 & 0.000 & \cellcolor{magnitudeN}(N) & 0.00 & 0.00 & 0.477 & 0.010 & \cellcolor{magnitudeN}(N) & 0.00 & 0.00 & 0.058 & -0.053 & \cellcolor{magnitudeN}(N) & 0.00 & 0.00 & 0.531 & 0.000 & \cellcolor{magnitudeN}(N) & 0.00 & 0.00 & 1.000 & -0.012 & \cellcolor{magnitudeN}(N) & 0.00 & 0.00 & 0.641 & -0.005 & \cellcolor{magnitudeN}(N) \\
\cmidrule(lr){2-37}
 & Functions & 0.00 & 1.00 & 0.211 & 0.036 & \cellcolor{magnitudeN}(N) & 0.00 & 1.00 & 0.102 & 0.074 & \cellcolor{magnitudeN}(N) & 0.00 & 1.00 & \textbf{***} & 0.182 & \cellcolor{magnitudeS}(S) & 0.00 & 0.00 & 0.162 & -0.028 & \cellcolor{magnitudeN}(N) & 0.00 & 0.00 & 0.072 & 0.037 & \cellcolor{magnitudeN}(N) & 0.00 & 1.00 & 0.073 & 0.095 & \cellcolor{magnitudeN}(N) & 0.00 & 0.00 & 0.961 & 0.011 & \cellcolor{magnitudeN}(N) \\
\cmidrule(lr){2-37}
 & NIM & 0.00 & 0.00 & 0.930 & 0.004 & \cellcolor{magnitudeN}(N) & 0.00 & 0.00 & 0.867 & 0.041 & \cellcolor{magnitudeN}(N) & 0.00 & 0.00 & 0.062 & 0.028 & \cellcolor{magnitudeN}(N) & 0.00 & 0.00 & 0.283 & 0.004 & \cellcolor{magnitudeN}(N) & 0.00 & 0.00 & 0.739 & -0.002 & \cellcolor{magnitudeN}(N) & 0.00 & 0.00 & 0.545 & 0.008 & \cellcolor{magnitudeN}(N) & 0.00 & 0.00 & 0.624 & -0.012 & \cellcolor{magnitudeN}(N) \\
\cmidrule(lr){2-37}
 & NIV & 0.00 & 0.00 & 0.149 & -0.012 & \cellcolor{magnitudeN}(N) & 0.00 & 0.00 & 0.251 & -0.010 & \cellcolor{magnitudeN}(N) & 0.00 & 0.00 & 0.525 & 0.023 & \cellcolor{magnitudeN}(N) & 0.00 & 0.00 & 0.743 & -0.004 & \cellcolor{magnitudeN}(N) & 0.00 & 0.00 & 0.796 & -0.012 & \cellcolor{magnitudeN}(N) & 0.00 & 0.00 & 0.190 & 0.041 & \cellcolor{magnitudeN}(N) & 0.00 & 0.00 & 0.641 & 0.018 & \cellcolor{magnitudeN}(N) \\
\bottomrule
\end{tabular}
}
\vspace{-.5cm}
\end{table*}

Unless stated otherwise, the near-zero median deltas observed across most metrics are expected in this context: patches predominantly address specific, localized issues rather than undertaking architectural refactoring\, a judgment based on manual analysis of the diffs, so both LLMs and human developers tend to preserve the structural properties of the surrounding codebase.

\faBook\, \textit{\textbf{Cohesion}.} Cohesion measures how tightly the methods of a class are related to its shared state. We capture it with the Lack of Cohesion of Methods (sLCOM) metric~\cite{chidamber1994metrics}, which records the proportion of method pairs within a class that do not share access to an instance variable, lower values indicate stronger intra-class cohesion. Figure~\ref{fig:lcom} reports the post-LLM and post-human delta distributions of LCOM. The LLM patch leaves LCOM unchanged in 55.1\% of instances, and in 43.8\% neither patch changes it. This fits the localised nature of bug-fixing patches, which rarely require reorganisation of method-to-field access relationships. When the LLM patch does change LCOM, the two directions occur with similar frequency: it degrades cohesion in 20.1\% of instances and improves it in 24.7\%. Six of the seven LLMs show no significant differences from the matched human patch (all $p > 0.18$ in Table~\ref{tab:all_models_llm_vs_gold}, medians of $0$ for both sources, $|\delta| \leq 0.07$). GPT-OSS is the only LLM reaching nominal significance ($p < 0.05$, $\delta = -0.244$, small effect), but the per-instance medians for both sources remain at zero, indicating a small shift in the tails rather than a systematic divergence. Cohesion is therefore not a quality attribute on which LLM patches differ from human patches. Manual inspection identifies two recurring mechanisms regardless of patch source, patches that remove the sole instance variable shared across a class's methods, and patches that add module-level procedural constructs.

\faBook\ \textit{\textbf{Coupling.}} To assess how LLMs and humans manage class dependencies, we rely on four structural metrics~\cite{chidamber1994metrics,henry1981software}: Coupling Between Objects (CBO, the number of classes a class is coupled to), Response For Class (RFC, the number of methods a class can invoke including inherited ones), Fan-In (the number of modules that import a given module), and Fan-Out (the number of modules a given module imports). Figures~\ref{fig:cbo}, \ref{fig:rfc}, \ref{fig:fanin}, and~\ref{fig:fanout} report their post-LLM and post-human delta distributions. Across the four metrics the pattern is consistent, LLM patches do not introduce more coupling than humans. For CBO, the median $\Delta$ is zero for every LLM and every human source, six of the seven LLMs are non-significant, and effect sizes are negligible throughout. Codex reaches nominal significance ($p < 0.05$, $\delta < 0.10$, negligible) in the direction of slightly higher coupling, but the per-instance medians remain at zero. RFC reproduces the same insight: more than 70\% of instances show no change at all, and only Codex reaches nominal significance with a negligible effect size. Fan-In and Fan-Out are similar; when shifts occur, they are spread across LLMs rather than concentrated in any one, and the aggregate differences are negligible. The non-difference conceals two distinct repair strategies; human patches frequently bundle dependency-management work alongside the bug fix, while LLM patches focus on the failing logic and leave the surrounding dependencies alone. Three instances illustrate the strategy gap. For CBO, in the OpenLibrary MARC library instance (\texttt{openlibrary-9c392b} \footnote{\url{https://github.com/issam0ukhay/Replication-Package-TOSEM/tree/main/coupling_cbo}}), the human patch propagates changes across five classes in three files through cross-layer refactoring, raising CBO, whereas six of the seven LLMs confine their changes to a single file with no CBO change. For RFC, in the Ansible inventory plugin instance (\texttt{ansible-3b823d}\footnote{\url{https://github.com/issam0ukhay/Replication-Package-TOSEM/tree/main/coupling_rfc}}), the human patch restructures the inheritance chain of \texttt{BaseInventoryPlugin} and its subclasses, causing each to inherit 31 additional methods and raising the aggregate RFC by 124 across four classes, while six of the seven LLMs address the defect without touching the inheritance hierarchy at all.
This findings runs counter to the common assumption that LLM-generated code accumulates dependencies relative to human-written code~\cite{jiang2024survey,liu2023your}.

\faBook\, \textit{\textbf{Complexity}.} Code complexity is captured in our analysis by four classical metrics: CC~\cite{mccabe1976complexity}, WMC~\cite{chidamber1994metrics}, MaxNest~\cite{misra2018suite}, and NPATH~\cite{nejmeh1988npath}. The post-LLM and post-human delta distributions of these four metrics are sketched in Figures~\ref{fig:cc}, \ref{fig:wmc}, \ref{fig:maxnest}, and~\ref{fig:npath}. The four complexity metrics tell the same story, LLM patches are more complex than the matched human patches. For CC, LLM patches increase mean per-function CC more often than human patches in 65.2\% of instances against 17.2\% in the opposite direction; six of the seven LLMs reach significance, with effect sizes ranging from small to medium. The medium effects concentrate in the verbose-rewriter cluster identified in RQ1, Codex ($\delta = 0.372$) and GPT-5H ($\delta = 0.352$). Gemini is the exception across all four metrics ($\delta < 0.06$, negligible), aligning with its conservative volume profile. WMC, MaxNest, and NPATH reproduce the same pattern: LLM patches increase WMC in 57.2\% of instances against 21.7\%, MaxNest in 43.6\% against 14.8\%, and NPATH in 38.2\% against 9.7\%. Three behaviours generate this surplus: LLMs add branching conditions within existing functions, they decompose logic into helper functions whose combined complexity equals the removed code, and they apply both moves at broader scope than the bug strictly requires. Instance \texttt{ansible-748f53}\footnote{\url{https://github.com/issam0ukhay/Replication-Package-TOSEM/tree/main/complexity}} illustrates all three. The issue requires a fix to \texttt{\_check\_rh\_versions()} in \texttt{pkg\_mgr.py}, a method whose cyclomatic complexity sits at 15 and whose maximum nesting level reaches four due to branching logic for detecting Linux distributions. The human patch simplifies the method itself, dropping its cyclomatic complexity from 15 to 7 and its maximum nesting level from 4 to 2, and removes a now-unused helper function, for an overall reduction of 1.43 in mean CC, 10 in WMC, and 4 in MaxNest. Six LLMs attempt the same fix and take four different approaches: GPT-5H removes three branches but leaves the rest of the structure untouched, yielding a CC reduction of 0.5 and a WMC reduction of three, going in the right direction but achieving less than the human, Sonnet, GLM, and Gemini add branches instead of removing them, with Gemini pushing the method's cyclomatic complexity to 21, an increase of 1.0 in mean CC and six in WMC, Haiku reduces the method slightly but extracts a new helper that absorbs the removed complexity, ending up with a net CC increase of 0.43 and a WMC increase of three; and Codex performs the most decomposition, cutting the method's cyclomatic complexity to 6 but spreading the removed logic across four new helper functions whose combined cyclomatic complexity of 15 leaves a net WMC increase of 6. All six LLM patches pass the same tests as the human patch, but only the human actually reduces complexity, the LLMs add branches, redistribute complexity across helpers, or do both at broader scope, without simplifying the surrounding structure.

\faBook\, \textit{\textbf{Inheritance.}} We characterize inheritance using DIT and NOC~\cite{chidamber1994metrics}, together with IFANIN~\cite{alomar2019impact}, their LLM and human delta distributions are reported in Figures~\ref{fig:dit}, \ref{fig:noc}, and~\ref{fig:ifanin}. The median $\Delta$ is zero for both patch sources in every model-level comparison for inheritance. The results reflect frequency, most issues in the studied SWE-Bench Pro subset do not require changes to class hierarchies, so both LLM-generated and human-written patches usually leave inheritance unchanged. Through manual inspection, we can see in instance \texttt{ansible-502270c}\footnote{\url{https://github.com/issam0ukhay/Replication-Package-TOSEM/tree/main/inheritance}} that this stability does not imply fidelity when inheritance is central to the task. The issue concerns \texttt{lib/ansible/modules/hostname.py}, where a unit test gathers subclasses of \texttt{GenericStrategy} even though the module is being migrated to a different primary base class. All five successful LLM-generated patches produce inheritance changes at least as large as those of the human-written patch. Sonnet most closely approximates the human profile, whereas GLM and Haiku preserve a similar change in maximum hierarchy depth but introduce broader structural changes. GPT-5 High and Codex exhibit the largest combined increases in hierarchy depth and breadth. The human patch retires the obsolete hierarchy: it deletes \texttt{GenericStrategy}, which previously had ten subclasses, removes \texttt{DebianStrategy}, and introduces \texttt{BaseStrategy}, \texttt{CommandStrategy}, and \texttt{FileStrategy} as a clean two-level replacement. All LLM-generated patches pass the same tests as the human-written patch, yet four retain, stack upon, or orphan the obsolete abstraction rather than removing it. The near-zero aggregate effect therefore means that inheritance changes are rare, not that the sources behave identically when hierarchy refactoring is required. This instance also reinforces the additive tendency observed in RQ1, most LLMs satisfy the test by adding or rearranging abstractions, whereas the human patch explicitly removes the obsolete root.

\faBook\, \textit{\textbf{Encapsulation}.} Encapsulation in Python is operationalized through two metrics that quantify the size of a class's public surface, given that Python relies on naming conventions rather than enforced access modifiers: Number of Public Fields (NOPF) and Number of Public Methods (NOPM)~\cite{lorenz1994object}. The post-LLM and post-human delta distributions of these two metrics appear in Figures~\ref{fig:nopf} and~\ref{fig:nopm}. NOPF shows no meaningful difference between LLMs and humans for any of the seven LLMs (all $|\delta| \leq 0.11$, all medians zero), indicating that neither source widens or narrows the public attribute surface of the classes it modifies. NOPM shows a more nuanced pattern. Four LLMs (Sonnet, Codex, GLM, GPT-5H) reach nominal significance in the direction of more public methods than the matched human patch, but only GPT-5H produces a small effect ($\delta = 0.199$), the others remain in the negligible range despite the low $p$-values. The four LLMs that exhibit this tendency belong to the verbose and verbose-rewriter clusters identified in RQ1, which produce more methods overall. Gemini, Haiku, and GPT-OSS show no NOPM effect. Overall, Python's convention-based access control is preserved across patch sources, although LLMs in the verbose clusters generate a slightly higher proportion of public method declarations than humans.

\faBook\, \textit{\textbf{Abstraction}.} To evaluate abstraction, the generalization-specialization aspect of class design~\cite{alomar2019impact}, we use three metrics: Declared Methods, NOM, and NOF. Their post-LLM and post-human delta distributions are presented in Figures~\ref{fig:wmcdecl}, \ref{fig:nom}, and~\ref{fig:nof}. Declared Methods and NOF do not separate LLM and human patches: for every LLM the median $\Delta$ is zero and Cliff's $\delta$ is negligible. NOM, by contrast, shows a small effect for two LLMs, Codex and GPT-5H, both in the direction of more methods in the LLM patch than in the human patch. These are the same two LLMs that produce the largest complexity surplus, so the NOM effect is consistent with the helper-extraction behaviour when these LLMs fix a bug by introducing new helper functions or methods, NOM rises because the helpers become part of the class's method count. Sonnet, GLM, Gemini, Haiku, and GPT-OSS show no meaningful NOM effect. As an illustration, consider the OpenLibrary example (instance \texttt{openlibrary-62d224}\footnote{\url{https://github.com/issam0ukhay/Replication-Package-TOSEM/tree/main/abstraction}}), where the task is to make author documents carry ratings and reading-log roll-ups aggregated over all of an author's works. The required interface is identical for every patch, the human and all six LLMs that solve the instance add the same three public methods to \texttt{AuthorSolrBuilder}, raising its NOM from 11 to 14. The human, Haiku, Sonnet, GLM, and GPT-5H stop there, so the instance-level $\Delta$NOM is $+3$ for both sources. Codex and GPT-5D instead decompose the facet-query and response-handling logic into six additional private methods on the sibling class, lifting that class from one method to seven and the instance-level $\Delta$NOM to $+9$, three times the human value, the same patch raises $\Delta$WMC from 10 to 48. Sonnet performs a comparable decomposition but keeps it local, as a nested \texttt{safe\_int} function inside the method it is editing, leaving the class's method count untouched. The example isolates the mechanism behind the NOM effect, the divergence is not that these LLMs solve a different problem, since all six satisfy the same API contract, but that they promote intermediate logic to class-level methods where the human and the other LLMs keep it inline or nested.

\faBook\, \textit{\textbf{Design Size}.} We evaluate the design size using nine metrics that capture the volume of the code, documentation, executable statements, and class-level structure: LOC, CLOC, NL, BLOC, STMTC, CDL, NF, NIM, and NIV~\cite{fenton2014software,alomar2019impact}. Their LLM and human delta distributions are reported in Figures~\ref{fig:loc}, \ref{fig:cloc}, \ref{fig:nl}, \ref{fig:bloc}, \ref{fig:stmtc}, \ref{fig:cdl}, \ref{fig:nf}, \ref{fig:nim}, and~\ref{fig:niv}. The results reveal a distinction between code-volume and class-structure measures. For NL, LOC, BLOC, and STMTC, five of the seven LLMs produce larger changes than their matched human patches, with effect sizes ranging from small to medium. Codex and GPT-5H exhibit the largest differences; for example, Codex increases LOC by a median of 23 lines per patch, compared with 13 lines for the corresponding human patches ($\delta \approx 0.26$, small). Conversely, Gemini and GPT-OSS produce smaller changes than humans, consistent with their conservative patch profiles. The class-structure metrics show a different pattern. For the number of classes, NIM, and NIV, all comparisons are negligible ($|\delta|<0.06$), indicating that the additional code produced by most LLMs rarely introduces new classes or instance state. CLOC is more heterogeneous: three LLMs add more comments than humans, whereas Codex removes more comments ($\delta \approx -0.30$, small), and Gemini shows no meaningful difference. The number of functions differs meaningfully only for Codex, which exhibits a small positive effect ($\delta=0.182$). Considered together with the complexity results, these findings indicate that the larger LLM-generated patches primarily expand functions and helper methods through additional lines and statements rather than through new classes or instance variables.

\begin{tcolorbox}
\textbf{Summary of RQ2.} Complexity is higher in LLM patches than in human patches. Gemini is the outlier toward human-like quality, while Codex and GPT-5H pay the largest quality cost for their resolution rate.
\end{tcolorbox}

\subsection{\RQthree}

Table~\ref{tab:pylint_all_models_llm_vs_gold} reports the introduced, removed, and net counts for each selected Pylint symbol, comparing each of the seven LLMs with its matched human-written patches. The results are organized by Pylint category and discussed in the following order: convention, refactor, warning, error, and fatal.

\begin{table*}[]
\centering
\setlength{\tabcolsep}{3pt}
\renewcommand{\arraystretch}{1.1}
\caption{Pylint diagnostic differences between LLM-generated and human-written patches.}
\label{tab:pylint_all_models_llm_vs_gold}
\resizebox{\textwidth}{!}{
\begin{tabular}{lll r r r r c r r r r c r r r r c r r r r c r r r r c r r r r c r r r r c}
\toprule
\textbf{Type} & \textbf{Symbol} & \textbf{Direction} & \multicolumn{5}{c}{\textbf{Haiku}} & \multicolumn{5}{c}{\textbf{Sonnet}} & \multicolumn{5}{c}{\textbf{Codex}} & \multicolumn{5}{c}{\textbf{Gemini}} & \multicolumn{5}{c}{\textbf{GLM}} & \multicolumn{5}{c}{\textbf{GPT-5H}} & \multicolumn{5}{c}{\textbf{GPT-OSS}} \\
\cmidrule(lr){4-8} \cmidrule(lr){9-13} \cmidrule(lr){14-18} \cmidrule(lr){19-23} \cmidrule(lr){24-28} \cmidrule(lr){29-33} \cmidrule(lr){34-38}
\textbf{} & \textbf{} & \textbf{} & \textbf{Human} & \textbf{LLM} & \textbf{$p$} & \textbf{$\delta$} & \textbf{Mag.} & \textbf{Human} & \textbf{LLM} & \textbf{$p$} & \textbf{$\delta$} & \textbf{Mag.} & \textbf{Human} & \textbf{LLM} & \textbf{$p$} & \textbf{$\delta$} & \textbf{Mag.} & \textbf{Human} & \textbf{LLM} & \textbf{$p$} & \textbf{$\delta$} & \textbf{Mag.} & \textbf{Human} & \textbf{LLM} & \textbf{$p$} & \textbf{$\delta$} & \textbf{Mag.} & \textbf{Human} & \textbf{LLM} & \textbf{$p$} & \textbf{$\delta$} & \textbf{Mag.} & \textbf{Human} & \textbf{LLM} & \textbf{$p$} & \textbf{$\delta$} & \textbf{Mag.} \\
\midrule
\multirow{15}{*}{\rotatebox{90}{\textit{convention}}} & \multirow{3}{*}{\texttt{line\text{-}too\text{-}long}} & \textit{intro.} & 0.00 & 1.00 & 0.294 & 0.168 & \cellcolor{magnitudeS}(S) & 0.00 & 1.00 & 0.693 & 0.072 & \cellcolor{magnitudeN}(N) & 1.00 & 1.00 & 0.417 & -0.028 & \cellcolor{magnitudeN}(N) & 1.00 & 0.00 & \textbf{**} & -0.340 & \cellcolor{magnitudeM}(M) & 0.00 & 1.00 & \textbf{*} & 0.274 & \cellcolor{magnitudeS}(S) & 0.00 & 1.00 & \textbf{*} & 0.331 & \cellcolor{magnitudeM}(M) & 0.00 & 1.00 & 0.302 & 0.171 & \cellcolor{magnitudeS}(S) \\
\cmidrule(lr){3-38}
 &  & \textit{rem.} & 0.00 & 0.00 & 0.718 & -0.027 & \cellcolor{magnitudeN}(N) & 0.00 & 0.00 & 0.157 & -0.054 & \cellcolor{magnitudeN}(N) & 0.00 & 0.00 & 0.494 & 0.060 & \cellcolor{magnitudeN}(N) & 0.00 & 0.00 & 0.442 & 0.053 & \cellcolor{magnitudeN}(N) & 0.00 & 0.00 & 0.321 & -0.029 & \cellcolor{magnitudeN}(N) & 0.00 & 0.00 & 0.101 & -0.078 & \cellcolor{magnitudeN}(N) & 0.00 & 0.00 & 0.629 & 0.010 & \cellcolor{magnitudeN}(N) \\
\cmidrule(lr){3-38}
 &  & \textit{net} & 0.00 & 1.00 & 0.330 & 0.164 & \cellcolor{magnitudeS}(S) & 0.00 & 1.00 & 0.345 & 0.091 & \cellcolor{magnitudeN}(N) & 1.00 & 1.00 & 0.410 & -0.063 & \cellcolor{magnitudeN}(N) & 1.00 & 0.00 & \textbf{*} & -0.355 & \cellcolor{magnitudeM}(M) & 0.00 & 1.00 & \textbf{*} & 0.264 & \cellcolor{magnitudeS}(S) & 0.00 & 1.00 & \textbf{**} & 0.338 & \cellcolor{magnitudeM}(M) & 0.00 & 1.00 & 0.491 & 0.150 & \cellcolor{magnitudeS}(S) \\
\cmidrule(lr){2-38}
 & \multirow{3}{*}{\texttt{invalid\text{-}name}} & \textit{intro.} & 2.00 & 1.00 & 0.074 & -0.206 & \cellcolor{magnitudeS}(S) & 1.00 & 1.00 & 0.452 & -0.085 & \cellcolor{magnitudeN}(N) & 1.00 & 0.00 & \textbf{*} & -0.289 & \cellcolor{magnitudeS}(S) & 1.00 & 0.00 & \textbf{*} & -0.365 & \cellcolor{magnitudeM}(M) & 1.00 & 0.00 & 0.126 & -0.216 & \cellcolor{magnitudeS}(S) & 1.00 & 2.00 & \textbf{**} & 0.279 & \cellcolor{magnitudeS}(S) & 1.00 & 0.00 & \textbf{*} & -0.455 & \cellcolor{magnitudeM}(M) \\
\cmidrule(lr){3-38}
 &  & \textit{rem.} & 0.00 & 0.00 & 0.080 & -0.216 & \cellcolor{magnitudeS}(S) & 0.00 & 0.00 & \textbf{**} & -0.234 & \cellcolor{magnitudeS}(S) & 0.00 & 0.00 & 0.481 & -0.015 & \cellcolor{magnitudeN}(N) & 0.00 & 0.00 & 0.450 & -0.120 & \cellcolor{magnitudeN}(N) & 0.00 & 0.00 & \textbf{*} & -0.231 & \cellcolor{magnitudeS}(S) & 0.00 & 0.00 & \textbf{**} & -0.204 & \cellcolor{magnitudeS}(S) & 0.00 & 0.00 & 0.936 & -0.075 & \cellcolor{magnitudeN}(N) \\
\cmidrule(lr){3-38}
 &  & \textit{net} & 1.00 & 0.00 & 0.880 & -0.015 & \cellcolor{magnitudeN}(N) & 0.50 & 0.00 & 0.544 & 0.053 & \cellcolor{magnitudeN}(N) & 1.00 & 0.00 & \textbf{*} & -0.208 & \cellcolor{magnitudeS}(S) & 1.00 & 0.00 & \textbf{*} & -0.246 & \cellcolor{magnitudeS}(S) & 0.50 & 0.00 & 0.914 & -0.019 & \cellcolor{magnitudeN}(N) & 0.00 & 2.00 & \textbf{**} & 0.379 & \cellcolor{magnitudeM}(M) & 0.50 & 0.00 & 0.059 & -0.295 & \cellcolor{magnitudeS}(S) \\
\cmidrule(lr){2-38}
& \multirow{3}{*}{\texttt{consider\text{-}using\text{-}f\text{-}string}} & \textit{intro.} & 1.00 & 1.00 & 0.613 & -0.077 & \cellcolor{magnitudeN}(N) & 1.00 & 1.00 & 0.833 & -0.032 & \cellcolor{magnitudeN}(N) & 0.00 & 1.00 & 0.394 & 0.157 & \cellcolor{magnitudeS}(S) & 1.00 & 1.00 & 0.241 & -0.174 & \cellcolor{magnitudeS}(S) & 1.00 & 0.00 & \textbf{*} & -0.293 & \cellcolor{magnitudeS}(S) & 0.50 & 1.00 & 0.080 & 0.188 & \cellcolor{magnitudeS}(S) & 2.00 & 0.00 & \textbf{**} & -0.480 & \cellcolor{magnitudeL}(L) \\
\cmidrule(lr){3-38}
&  & \textit{rem.} & 0.00 & 0.00 & \textbf{*} & -0.193 & \cellcolor{magnitudeS}(S) & 0.00 & 0.00 & \textbf{**} & -0.239 & \cellcolor{magnitudeS}(S) & 0.00 & 0.00 & 0.123 & -0.160 & \cellcolor{magnitudeS}(S) & 0.00 & 0.00 & 0.077 & -0.167 & \cellcolor{magnitudeS}(S) & 0.50 & 0.00 & \textbf{***} & -0.386 & \cellcolor{magnitudeM}(M) & 0.00 & 0.00 & \textbf{*} & -0.212 & \cellcolor{magnitudeS}(S) & 0.00 & 0.00 & \textbf{*} & -0.262 & \cellcolor{magnitudeS}(S) \\
\cmidrule(lr){3-38}
 &  & \textit{net} & 0.50 & 1.00 & 0.316 & 0.094 & \cellcolor{magnitudeN}(N) & 0.00 & 1.00 & \textbf{*} & 0.118 & \cellcolor{magnitudeN}(N) & 0.00 & 1.00 & 0.117 & 0.208 & \cellcolor{magnitudeS}(S) & 0.00 & 0.00 & 0.881 & -0.010 & \cellcolor{magnitudeN}(N) & 0.00 & 0.00 & 0.907 & 0.055 & \cellcolor{magnitudeN}(N) & 0.00 & 1.00 & \textbf{*} & 0.267 & \cellcolor{magnitudeS}(S) & 0.00 & 0.00 & 0.143 & -0.178 & \cellcolor{magnitudeS}(S) \\
\cmidrule(lr){2-38}
& \multirow{3}{*}{\texttt{wrong\text{-}import\text{-}order}} & \textit{intro.} & 1.00 & 0.00 & 0.288 & -0.213 & \cellcolor{magnitudeS}(S) & 1.00 & 0.00 & 0.124 & -0.324 & \cellcolor{magnitudeS}(S) & 1.00 & 0.00 & 0.504 & -0.160 & \cellcolor{magnitudeS}(S) & 1.00 & 0.00 & 0.188 & -0.389 & \cellcolor{magnitudeM}(M) & 0.00 & 0.00 & 0.788 & 0.018 & \cellcolor{magnitudeN}(N) & 0.00 & 0.00 & 0.562 & -0.148 & \cellcolor{magnitudeS}(S) & 1.00 & 0.00 & 0.781 & -0.132 & \cellcolor{magnitudeN}(N) \\
\cmidrule(lr){3-38}
 &  & \textit{rem.} & 0.00 & 0.00 & 0.158 & -0.142 & \cellcolor{magnitudeN}(N) & 0.00 & 0.00 & 0.084 & -0.195 & \cellcolor{magnitudeS}(S) & 0.00 & 0.00 & 0.883 & -0.027 & \cellcolor{magnitudeN}(N) & 0.00 & 0.00 & 0.500 & -0.111 & \cellcolor{magnitudeN}(N) & 0.00 & 0.00 & 0.158 & -0.142 & \cellcolor{magnitudeN}(N) & 0.00 & 0.00 & 0.500 & -0.154 & \cellcolor{magnitudeS}(S) & 0.00 & 0.00 & 1.000 & -0.099 & \cellcolor{magnitudeN}(N) \\
\cmidrule(lr){3-38}
 &  & \textit{net} & 1.00 & 0.00 & 0.929 & -0.129 & \cellcolor{magnitudeN}(N) & 0.50 & 0.00 & 0.832 & -0.164 & \cellcolor{magnitudeS}(S) & 0.00 & 0.00 & 0.862 & -0.120 & \cellcolor{magnitudeN}(N) & 1.00 & 0.00 & 0.516 & -0.250 & \cellcolor{magnitudeS}(S) & 0.00 & 0.00 & 0.352 & 0.138 & \cellcolor{magnitudeN}(N) & 0.00 & 0.00 & 0.836 & -0.041 & \cellcolor{magnitudeN}(N) & 0.00 & 0.00 & 1.000 & -0.033 & \cellcolor{magnitudeN}(N) \\
\cmidrule(lr){2-38}
 & \multirow{3}{*}{\texttt{missing\text{-}function\text{-}docstring}} & \textit{intro.} & 1.00 & 0.00 & \textbf{***} & -0.636 & \cellcolor{magnitudeL}(L) & 1.00 & 0.00 & \textbf{***} & -0.648 & \cellcolor{magnitudeL}(L) & 1.00 & 1.00 & 0.916 & 0.019 & \cellcolor{magnitudeN}(N) & 1.00 & 0.00 & 0.087 & -0.293 & \cellcolor{magnitudeS}(S) & 1.00 & 0.00 & \textbf{***} & -0.657 & \cellcolor{magnitudeL}(L) & 1.00 & 0.50 & \textbf{*} & -0.279 & \cellcolor{magnitudeS}(S) & 1.00 & 0.00 & \textbf{*} & -0.521 & \cellcolor{magnitudeL}(L) \\
\cmidrule(lr){3-38}
 &  & \textit{rem.} & 0.00 & 0.00 & 0.884 & -0.020 & \cellcolor{magnitudeN}(N) & 0.00 & 0.00 & 0.809 & -0.029 & \cellcolor{magnitudeN}(N) & 0.00 & 0.00 & \textbf{*} & -0.133 & \cellcolor{magnitudeN}(N) & 0.00 & 0.00 & \textbf{*} & -0.205 & \cellcolor{magnitudeS}(S) & 0.00 & 0.00 & 0.152 & -0.142 & \cellcolor{magnitudeN}(N) & 0.00 & 0.00 & 0.095 & -0.126 & \cellcolor{magnitudeN}(N) & 0.00 & 0.00 & 0.844 & -0.062 & \cellcolor{magnitudeN}(N) \\
\cmidrule(lr){3-38}
 &  & \textit{net} & 1.00 & 0.00 & \textbf{***} & -0.505 & \cellcolor{magnitudeL}(L) & 1.00 & 0.00 & \textbf{***} & -0.520 & \cellcolor{magnitudeL}(L) & 1.00 & 1.00 & 0.313 & 0.091 & \cellcolor{magnitudeN}(N) & 1.00 & 0.00 & 0.945 & -0.130 & \cellcolor{magnitudeN}(N) & 1.00 & 0.00 & \textbf{*} & -0.462 & \cellcolor{magnitudeM}(M) & 1.00 & 0.50 & 0.639 & -0.112 & \cellcolor{magnitudeN}(N) & 0.50 & 0.00 & 0.176 & -0.319 & \cellcolor{magnitudeS}(S) \\
\midrule
\multirow{6}{*}{\rotatebox{90}{\textit{error}}} & \multirow{3}{*}{\texttt{import\text{-}error}} & \textit{intro.} & 1.00 & 0.00 & 1.000 & -0.090 & \cellcolor{magnitudeN}(N) & 0.50 & 0.00 & 1.000 & -0.031 & \cellcolor{magnitudeN}(N) & \text{--} & \text{--} & \text{--} & \text{--} & \cellcolor{magnitudeN}(N) & \text{--} & \text{--} & \text{--} & \text{--} & \cellcolor{magnitudeN}(N) & \text{--} & \text{--} & \text{--} & \text{--} & \cellcolor{magnitudeN}(N) & \text{--} & \text{--} & \text{--} & \text{--} & \cellcolor{magnitudeN}(N) & \text{--} & \text{--} & \text{--} & \text{--} & \cellcolor{magnitudeN}(N) \\
\cmidrule(lr){3-38}
 &  & \textit{rem.} & 0.00 & 0.00 & 0.250 & -0.300 & \cellcolor{magnitudeS}(S) & 0.00 & 0.00 & \textbf{*} & -0.286 & \cellcolor{magnitudeS}(S) & \text{--} & \text{--} & \text{--} & \text{--} & \cellcolor{magnitudeN}(N) & \text{--} & \text{--} & \text{--} & \text{--} & \cellcolor{magnitudeN}(N) & \text{--} & \text{--} & \text{--} & \text{--} & \cellcolor{magnitudeN}(N) & \text{--} & \text{--} & \text{--} & \text{--} & \cellcolor{magnitudeN}(N) & \text{--} & \text{--} & \text{--} & \text{--} & \cellcolor{magnitudeN}(N) \\
\cmidrule(lr){3-38}
 &  & \textit{net} & 1.00 & 0.00 & 0.398 & 0.090 & \cellcolor{magnitudeN}(N) & 0.50 & 0.00 & 0.248 & 0.133 & \cellcolor{magnitudeN}(N) & \text{--} & \text{--} & \text{--} & \text{--} & \cellcolor{magnitudeN}(N) & \text{--} & \text{--} & \text{--} & \text{--} & \cellcolor{magnitudeN}(N) & \text{--} & \text{--} & \text{--} & \text{--} & \cellcolor{magnitudeN}(N) & \text{--} & \text{--} & \text{--} & \text{--} & \cellcolor{magnitudeN}(N) & \text{--} & \text{--} & \text{--} & \text{--} & \cellcolor{magnitudeN}(N) \\
\cmidrule(lr){2-38}
 & \multirow{3}{*}{\texttt{no\text{-}member}} & \textit{intro.} & \text{--} & \text{--} & \text{--} & \text{--} & \cellcolor{magnitudeN}(N) & 0.50 & 0.00 & 0.531 & -0.130 & \cellcolor{magnitudeN}(N) & \text{--} & \text{--} & \text{--} & \text{--} & \cellcolor{magnitudeN}(N) & \text{--} & \text{--} & \text{--} & \text{--} & \cellcolor{magnitudeN}(N) & \text{--} & \text{--} & \text{--} & \text{--} & \cellcolor{magnitudeN}(N) & \text{--} & \text{--} & \text{--} & \text{--} & \cellcolor{magnitudeN}(N) & \text{--} & \text{--} & \text{--} & \text{--} & \text{--} \\
\cmidrule(lr){3-38}
 &  & \textit{rem.} & \text{--} & \text{--} & \text{--} & \text{--} & \cellcolor{magnitudeN}(N) & 0.00 & 0.00 & 1.000 & -0.040 & \cellcolor{magnitudeN}(N) & \text{--} & \text{--} & \text{--} & \text{--} & \cellcolor{magnitudeN}(N) & \text{--} & \text{--} & \text{--} & \text{--} & \cellcolor{magnitudeN}(N) & \text{--} & \text{--} & \text{--} & \text{--} & \cellcolor{magnitudeN}(N) & \text{--} & \text{--} & \text{--} & \text{--} & \cellcolor{magnitudeN}(N) & \text{--} & \text{--} & \text{--} & \text{--} & \text{--} \\
\cmidrule(lr){3-38}
 &  & \textit{net} & \text{--} & \text{--} & \text{--} & \text{--} & \cellcolor{magnitudeN}(N) & 0.00 & 0.00 & 0.984 & -0.010 & \cellcolor{magnitudeN}(N) & \text{--} & \text{--} & \text{--} & \text{--} & \cellcolor{magnitudeN}(N) & \text{--} & \text{--} & \text{--} & \text{--} & \cellcolor{magnitudeN}(N) & \text{--} & \text{--} & \text{--} & \text{--} & \cellcolor{magnitudeN}(N) & \text{--} & \text{--} & \text{--} & \text{--} & \cellcolor{magnitudeN}(N) & \text{--} & \text{--} & \text{--} & \text{--} & \text{--} \\
\midrule
\multirow{15}{*}{\rotatebox{90}{\textit{refactor}}} & \multirow{3}{*}{\texttt{too\text{-}many\text{-}branches}} & \textit{intro.} & 0.00 & 0.00 & 0.352 & 0.082 & \cellcolor{magnitudeN}(N) & 0.00 & 0.00 & 0.098 & 0.177 & \cellcolor{magnitudeS}(S) & 0.00 & 0.00 & 0.299 & 0.141 & \cellcolor{magnitudeN}(N) & 0.00 & 0.00 & 0.655 & -0.067 & \cellcolor{magnitudeN}(N) & 0.00 & 0.00 & 0.257 & 0.125 & \cellcolor{magnitudeN}(N) & 0.00 & 0.00 & 0.237 & 0.190 & \cellcolor{magnitudeS}(S) & \text{--} & \text{--} & \text{--} & \text{--} & \cellcolor{magnitudeN}(N) \\
\cmidrule(lr){3-38}
 &  & \textit{rem.} & 0.00 & 0.00 & 0.059 & -0.124 & \cellcolor{magnitudeN}(N) & 0.00 & 0.00 & 0.157 & -0.111 & \cellcolor{magnitudeN}(N) & 0.00 & 0.00 & 0.655 & 0.038 & \cellcolor{magnitudeN}(N) & 0.00 & 0.00 & 0.414 & -0.133 & \cellcolor{magnitudeN}(N) & 0.00 & 0.00 & 0.083 & -0.125 & \cellcolor{magnitudeN}(N) & 0.00 & 0.00 & 0.317 & -0.118 & \cellcolor{magnitudeN}(N) & \text{--} & \text{--} & \text{--} & \text{--} & \cellcolor{magnitudeN}(N) \\
\cmidrule(lr){3-38}
 &  & \textit{net} & 0.00 & 0.00 & \textbf{*} & 0.180 & \cellcolor{magnitudeS}(S) & 0.00 & 0.00 & \textbf{*} & 0.224 & \cellcolor{magnitudeS}(S) & 0.00 & 0.00 & 0.527 & 0.065 & \cellcolor{magnitudeN}(N) & 0.00 & 0.00 & 0.705 & 0.049 & \cellcolor{magnitudeN}(N) & 0.00 & 0.00 & \textbf{*} & 0.212 & \cellcolor{magnitudeS}(S) & 0.00 & 0.00 & 0.093 & 0.242 & \cellcolor{magnitudeS}(S) & \text{--} & \text{--} & \text{--} & \text{--} & \cellcolor{magnitudeN}(N) \\
\cmidrule(lr){2-38}
 & \multirow{3}{*}{\texttt{too\text{-}many\text{-}locals}} & \textit{intro.} & 0.00 & 0.00 & 1.000 & 0.000 & \cellcolor{magnitudeN}(N) & 0.00 & 0.00 & 0.424 & 0.086 & \cellcolor{magnitudeN}(N) & 0.00 & 0.00 & 0.480 & 0.087 & \cellcolor{magnitudeN}(N) & 0.00 & 0.00 & \textbf{*} & -0.222 & \cellcolor{magnitudeS}(S) & 0.00 & 0.00 & 1.000 & 0.000 & \cellcolor{magnitudeN}(N) & 0.00 & 0.00 & 0.248 & 0.154 & \cellcolor{magnitudeS}(S) & \text{--} & \text{--} & \text{--} & \text{--} & \cellcolor{magnitudeN}(N) \\
\cmidrule(lr){3-38}
 &  & \textit{rem.} & 0.00 & 0.00 & 1.000 & 0.000 & \cellcolor{magnitudeN}(N) & 0.00 & 0.00 & 1.000 & 0.000 & \cellcolor{magnitudeN}(N) & 0.00 & 0.00 & 1.000 & 0.000 & \cellcolor{magnitudeN}(N) & 0.00 & 0.00 & 0.157 & -0.111 & \cellcolor{magnitudeN}(N) & 0.00 & 0.00 & 0.083 & -0.095 & \cellcolor{magnitudeN}(N) & 0.00 & 0.00 & 0.157 & -0.077 & \cellcolor{magnitudeN}(N) & \text{--} & \text{--} & \text{--} & \text{--} & \cellcolor{magnitudeN}(N) \\
\cmidrule(lr){3-38}
 &  & \textit{net} & 0.00 & 0.00 & 1.000 & 0.000 & \cellcolor{magnitudeN}(N) & 0.00 & 0.00 & 0.384 & 0.079 & \cellcolor{magnitudeN}(N) & 0.00 & 0.00 & 0.480 & 0.095 & \cellcolor{magnitudeN}(N) & 0.00 & 0.00 & 0.317 & -0.111 & \cellcolor{magnitudeN}(N) & 0.00 & 0.00 & 0.446 & 0.070 & \cellcolor{magnitudeN}(N) & 0.00 & 0.00 & 0.083 & 0.214 & \cellcolor{magnitudeS}(S) & \text{--} & \text{--} & \text{--} & \text{--} & \cellcolor{magnitudeN}(N) \\
\cmidrule(lr){2-38}
 & \multirow{3}{*}{\texttt{no\text{-}else\text{-}return}} & \textit{intro.} & 1.00 & 1.00 & 0.865 & 0.011 & \cellcolor{magnitudeN}(N) & 1.00 & 1.00 & 0.594 & -0.047 & \cellcolor{magnitudeN}(N) & 1.00 & 0.00 & 0.246 & -0.450 & \cellcolor{magnitudeM}(M) & 1.00 & 1.00 & 1.000 & 0.000 & \cellcolor{magnitudeN}(N) & 1.00 & 1.00 & 0.256 & 0.229 & \cellcolor{magnitudeS}(S) & 1.00 & 0.50 & 0.676 & -0.112 & \cellcolor{magnitudeN}(N) & \text{--} & \text{--} & \text{--} & \text{--} & \cellcolor{magnitudeN}(N) \\
\cmidrule(lr){3-38}
 &  & \textit{rem.} & 0.00 & 0.00 & \textbf{*} & -0.225 & \cellcolor{magnitudeS}(S) & 0.00 & 0.00 & \textbf{*} & -0.222 & \cellcolor{magnitudeS}(S) & 0.00 & 0.00 & 0.500 & -0.200 & \cellcolor{magnitudeS}(S) & 0.00 & 0.00 & 0.083 & -0.148 & \cellcolor{magnitudeS}(S) & 0.00 & 0.00 & \textbf{*} & -0.277 & \cellcolor{magnitudeS}(S) & 0.00 & 0.00 & \textbf{*} & -0.357 & \cellcolor{magnitudeM}(M) & \text{--} & \text{--} & \text{--} & \text{--} & \cellcolor{magnitudeN}(N) \\
\cmidrule(lr){3-38}
 &  & \textit{net} & 0.00 & 0.00 & 0.435 & 0.151 & \cellcolor{magnitudeS}(S) & 0.00 & 0.50 & 0.353 & 0.126 & \cellcolor{magnitudeN}(N) & 1.00 & 0.00 & 0.465 & -0.310 & \cellcolor{magnitudeS}(S) & 0.50 & 1.00 & 0.450 & 0.128 & \cellcolor{magnitudeN}(N) & 0.00 & 1.00 & \textbf{*} & 0.429 & \cellcolor{magnitudeM}(M) & 0.00 & 0.50 & 0.238 & 0.204 & \cellcolor{magnitudeS}(S) & \text{--} & \text{--} & \text{--} & \text{--} & \cellcolor{magnitudeN}(N) \\
\cmidrule(lr){2-38}
 & \multirow{3}{*}{\texttt{no\text{-}self\text{-}use}} & \textit{intro.} & 0.00 & 0.50 & 0.625 & 0.125 & \cellcolor{magnitudeN}(N) & 0.00 & 0.00 & 1.000 & -0.065 & \cellcolor{magnitudeN}(N) & \text{--} & \text{--} & \text{--} & \text{--} & \cellcolor{magnitudeN}(N) & \text{--} & \text{--} & \text{--} & \text{--} & \cellcolor{magnitudeN}(N) & 0.00 & 0.00 & 1.000 & -0.083 & \cellcolor{magnitudeN}(N) & \text{--} & \text{--} & \text{--} & \text{--} & \cellcolor{magnitudeN}(N) & \text{--} & \text{--} & \text{--} & \text{--} & \cellcolor{magnitudeN}(N) \\
\cmidrule(lr){3-38}
 &  & \textit{rem.} & 0.50 & 0.00 & 0.125 & -0.347 & \cellcolor{magnitudeM}(M) & 1.00 & 0.00 & 0.125 & -0.337 & \cellcolor{magnitudeM}(M) & \text{--} & \text{--} & \text{--} & \text{--} & \cellcolor{magnitudeN}(N) & \text{--} & \text{--} & \text{--} & \text{--} & \cellcolor{magnitudeN}(N) & 1.00 & 0.00 & 0.062 & -0.396 & \cellcolor{magnitudeM}(M) & \text{--} & \text{--} & \text{--} & \text{--} & \cellcolor{magnitudeN}(N) & \text{--} & \text{--} & \text{--} & \text{--} & \cellcolor{magnitudeN}(N) \\
\cmidrule(lr){3-38}
 &  & \textit{net} & -0.50 & 0.50 & 0.125 & 0.278 & \cellcolor{magnitudeS}(S) & -1.00 & 0.00 & 0.188 & 0.207 & \cellcolor{magnitudeS}(S) & \text{--} & \text{--} & \text{--} & \text{--} & \cellcolor{magnitudeN}(N) & \text{--} & \text{--} & \text{--} & \text{--} & \cellcolor{magnitudeN}(N) & 0.00 & 0.00 & 0.202 & 0.213 & \cellcolor{magnitudeS}(S) & \text{--} & \text{--} & \text{--} & \text{--} & \cellcolor{magnitudeN}(N) & \text{--} & \text{--} & \text{--} & \text{--} & \cellcolor{magnitudeN}(N) \\
\cmidrule(lr){2-38}
 & \multirow{3}{*}{\texttt{duplicate\text{-}code}} & \textit{intro.} & 0.00 & 0.00 & 1.000 & -0.006 & \cellcolor{magnitudeN}(N) & 0.00 & 0.00 & 0.286 & 0.141 & \cellcolor{magnitudeN}(N) & \text{--} & \text{--} & \text{--} & \text{--} & \cellcolor{magnitudeN}(N) & \text{--} & \text{--} & \text{--} & \text{--} & \cellcolor{magnitudeN}(N) & 0.00 & 0.00 & 0.500 & -0.033 & \cellcolor{magnitudeN}(N) & \text{--} & \text{--} & \text{--} & \text{--} & \cellcolor{magnitudeN}(N) & \text{--} & \text{--} & \text{--} & \text{--} & \cellcolor{magnitudeN}(N) \\
\cmidrule(lr){3-38}
 &  & \textit{rem.} & 0.00 & 0.00 & 1.000 & 0.000 & \cellcolor{magnitudeN}(N) & 0.00 & 0.00 & 0.564 & 0.062 & \cellcolor{magnitudeN}(N) & \text{--} & \text{--} & \text{--} & \text{--} & \cellcolor{magnitudeN}(N) & \text{--} & \text{--} & \text{--} & \text{--} & \cellcolor{magnitudeN}(N) & 0.00 & 0.00 & 0.500 & 0.182 & \cellcolor{magnitudeS}(S) & \text{--} & \text{--} & \text{--} & \text{--} & \cellcolor{magnitudeN}(N) & \text{--} & \text{--} & \text{--} & \text{--} & \cellcolor{magnitudeN}(N) \\
\cmidrule(lr){3-38}
 &  & \textit{net} & 0.00 & 0.00 & 1.000 & 0.000 & \cellcolor{magnitudeN}(N) & 0.00 & 0.00 & 0.434 & 0.086 & \cellcolor{magnitudeN}(N) & \text{--} & \text{--} & \text{--} & \text{--} & \cellcolor{magnitudeN}(N) & \text{--} & \text{--} & \text{--} & \text{--} & \cellcolor{magnitudeN}(N) & 0.00 & 0.00 & 0.250 & -0.182 & \cellcolor{magnitudeS}(S) & \text{--} & \text{--} & \text{--} & \text{--} & \cellcolor{magnitudeN}(N) & \text{--} & \text{--} & \text{--} & \text{--} & \cellcolor{magnitudeN}(N) \\
\midrule
\multirow{15}{*}{\rotatebox{90}{\textit{warning}}} & \multirow{3}{*}{\texttt{redefined\text{-}outer\text{-}name}} & \textit{intro.} & 0.00 & 0.00 & 0.157 & -0.189 & \cellcolor{magnitudeS}(S) & 0.00 & 0.00 & 0.317 & -0.083 & \cellcolor{magnitudeN}(N) & 0.00 & 0.00 & 0.059 & -0.263 & \cellcolor{magnitudeS}(S) & 0.00 & 0.00 & 0.219 & -0.308 & \cellcolor{magnitudeS}(S) & 0.00 & 0.00 & 0.594 & -0.071 & \cellcolor{magnitudeN}(N) & 0.00 & 0.00 & 0.102 & -0.222 & \cellcolor{magnitudeS}(S) & \text{--} & \text{--} & \text{--} & \text{--} & \cellcolor{magnitudeN}(N) \\
\cmidrule(lr){3-38}
 &  & \textit{rem.} & 0.00 & 0.00 & 0.977 & -0.035 & \cellcolor{magnitudeN}(N) & 0.00 & 0.00 & 0.083 & -0.083 & \cellcolor{magnitudeN}(N) & 0.00 & 0.00 & 1.000 & 0.000 & \cellcolor{magnitudeN}(N) & 0.00 & 0.00 & 1.000 & -0.077 & \cellcolor{magnitudeN}(N) & 0.00 & 0.00 & 0.317 & -0.042 & \cellcolor{magnitudeN}(N) & 0.00 & 0.00 & 0.083 & -0.167 & \cellcolor{magnitudeS}(S) & \text{--} & \text{--} & \text{--} & \text{--} & \cellcolor{magnitudeN}(N) \\
\cmidrule(lr){3-38}
 &  & \textit{net} & 0.00 & 0.00 & 0.191 & -0.141 & \cellcolor{magnitudeN}(N) & 0.00 & 0.00 & 1.000 & -0.009 & \cellcolor{magnitudeN}(N) & 0.00 & 0.00 & 0.096 & -0.235 & \cellcolor{magnitudeS}(S) & 0.00 & 0.00 & 0.453 & -0.237 & \cellcolor{magnitudeS}(S) & 0.00 & 0.00 & 0.837 & -0.038 & \cellcolor{magnitudeN}(N) & 0.00 & 0.00 & 0.560 & -0.065 & \cellcolor{magnitudeN}(N) & \text{--} & \text{--} & \text{--} & \text{--} & \cellcolor{magnitudeN}(N) \\
\cmidrule(lr){2-38}
 & \multirow{3}{*}{\texttt{unused\text{-}import}} & \textit{intro.} & 0.00 & 0.50 & 0.169 & 0.215 & \cellcolor{magnitudeS}(S) & 0.00 & 0.50 & 0.196 & 0.200 & \cellcolor{magnitudeS}(S) & 0.00 & 1.00 & 0.505 & 0.137 & \cellcolor{magnitudeN}(N) & 0.00 & 1.00 & \textbf{*} & 0.352 & \cellcolor{magnitudeM}(M) & 0.00 & 1.00 & \textbf{**} & 0.438 & \cellcolor{magnitudeM}(M) & 0.00 & 1.00 & 0.319 & 0.231 & \cellcolor{magnitudeS}(S) & 0.00 & 0.00 & 1.000 & 0.076 & \cellcolor{magnitudeN}(N) \\
\cmidrule(lr){3-38}
 &  & \textit{rem.} & 0.00 & 0.00 & \textbf{*} & -0.248 & \cellcolor{magnitudeS}(S) & 0.00 & 0.00 & \textbf{**} & -0.286 & \cellcolor{magnitudeS}(S) & 0.00 & 0.00 & 0.158 & -0.117 & \cellcolor{magnitudeN}(N) & 0.00 & 0.00 & 0.083 & -0.150 & \cellcolor{magnitudeS}(S) & 0.00 & 0.00 & \textbf{*} & -0.149 & \cellcolor{magnitudeS}(S) & 0.00 & 0.00 & 0.080 & -0.284 & \cellcolor{magnitudeS}(S) & 1.00 & 0.00 & \textbf{*} & -0.465 & \cellcolor{magnitudeM}(M) \\
\cmidrule(lr){3-38}
 &  & \textit{net} & 0.00 & 0.00 & \textbf{*} & 0.358 & \cellcolor{magnitudeM}(M) & 0.00 & 0.00 & \textbf{*} & 0.360 & \cellcolor{magnitudeM}(M) & 0.00 & 0.50 & 0.220 & 0.207 & \cellcolor{magnitudeS}(S) & 0.00 & 1.00 & \textbf{**} & 0.460 & \cellcolor{magnitudeM}(M) & 0.00 & 1.00 & \textbf{***} & 0.518 & \cellcolor{magnitudeL}(L) & 0.00 & 1.00 & 0.068 & 0.360 & \cellcolor{magnitudeM}(M) & -0.50 & 0.00 & \textbf{*} & 0.458 & \cellcolor{magnitudeM}(M) \\
\cmidrule(lr){2-38}
 & \multirow{3}{*}{\texttt{fixme}} & \textit{intro.} & 0.00 & 0.00 & 0.500 & -0.174 & \cellcolor{magnitudeS}(S) & 0.00 & 0.00 & 0.084 & -0.214 & \cellcolor{magnitudeS}(S) & 0.00 & 0.00 & 0.625 & -0.153 & \cellcolor{magnitudeS}(S) & \text{--} & \text{--} & \text{--} & \text{--} & \cellcolor{magnitudeN}(N) & 0.00 & 0.00 & \textbf{*} & -0.286 & \cellcolor{magnitudeS}(S) & 0.00 & 0.00 & 0.375 & -0.256 & \cellcolor{magnitudeS}(S) & \text{--} & \text{--} & \text{--} & \text{--} & \cellcolor{magnitudeN}(N) \\
\cmidrule(lr){3-38}
 &  & \textit{rem.} & 1.00 & 0.00 & 0.062 & -0.465 & \cellcolor{magnitudeM}(M) & 1.00 & 0.00 & \textbf{**} & -0.597 & \cellcolor{magnitudeL}(L) & 1.00 & 0.00 & 0.055 & -0.396 & \cellcolor{magnitudeM}(M) & \text{--} & \text{--} & \text{--} & \text{--} & \cellcolor{magnitudeN}(N) & 1.00 & 0.00 & \textbf{**} & -0.485 & \cellcolor{magnitudeL}(L) & 1.00 & 0.00 & 0.125 & -0.322 & \cellcolor{magnitudeS}(S) & \text{--} & \text{--} & \text{--} & \text{--} & \cellcolor{magnitudeN}(N) \\
\cmidrule(lr){3-38}
 &  & \textit{net} & -1.00 & 0.00 & 0.513 & 0.278 & \cellcolor{magnitudeS}(S) & -1.00 & 0.00 & 0.094 & 0.398 & \cellcolor{magnitudeM}(M) & -1.00 & 0.00 & 0.292 & 0.257 & \cellcolor{magnitudeS}(S) & \text{--} & \text{--} & \text{--} & \text{--} & \cellcolor{magnitudeN}(N) & -1.00 & 0.00 & 0.349 & 0.260 & \cellcolor{magnitudeS}(S) & -1.00 & 0.00 & 0.922 & 0.116 & \cellcolor{magnitudeN}(N) & \text{--} & \text{--} & \text{--} & \text{--} & \cellcolor{magnitudeN}(N) \\
\cmidrule(lr){2-38}
 & \multirow{3}{*}{\texttt{broad\text{-}except}} & \textit{intro.} & 0.00 & 1.00 & 0.277 & 0.390 & \cellcolor{magnitudeM}(M) & 0.00 & 1.00 & 0.272 & 0.293 & \cellcolor{magnitudeS}(S) & 0.00 & 1.50 & 0.062 & 0.620 & \cellcolor{magnitudeL}(L) & \text{--} & \text{--} & \text{--} & \text{--} & \cellcolor{magnitudeN}(N) & \text{--} & \text{--} & \text{--} & \text{--} & \cellcolor{magnitudeN}(N) & 0.00 & 2.00 & \textbf{***} & 0.909 & \cellcolor{magnitudeL}(L) & \text{--} & \text{--} & \text{--} & \text{--} & \cellcolor{magnitudeN}(N) \\
\cmidrule(lr){3-38}
 &  & \textit{rem.} & 0.00 & 0.00 & 0.500 & -0.200 & \cellcolor{magnitudeS}(S) & 0.00 & 0.00 & 0.317 & -0.062 & \cellcolor{magnitudeN}(N) & 0.00 & 0.00 & 1.000 & -0.100 & \cellcolor{magnitudeN}(N) & \text{--} & \text{--} & \text{--} & \text{--} & \cellcolor{magnitudeN}(N) & \text{--} & \text{--} & \text{--} & \text{--} & \cellcolor{magnitudeN}(N) & 0.00 & 0.00 & 0.157 & -0.091 & \cellcolor{magnitudeN}(N) & \text{--} & \text{--} & \text{--} & \text{--} & \cellcolor{magnitudeN}(N) \\
\cmidrule(lr){3-38}
 &  & \textit{net} & 0.00 & 1.00 & 0.195 & 0.450 & \cellcolor{magnitudeM}(M) & 0.00 & 1.00 & 0.213 & 0.289 & \cellcolor{magnitudeS}(S) & 0.00 & 1.50 & 0.059 & 0.630 & \cellcolor{magnitudeL}(L) & \text{--} & \text{--} & \text{--} & \text{--} & \cellcolor{magnitudeN}(N) & \text{--} & \text{--} & \text{--} & \text{--} & \cellcolor{magnitudeN}(N) & 0.00 & 2.00 & \textbf{***} & 0.913 & \cellcolor{magnitudeL}(L) & \text{--} & \text{--} & \text{--} & \text{--} & \cellcolor{magnitudeN}(N) \\
\cmidrule(lr){2-38}
 & \multirow{3}{*}{\texttt{protected\text{-}access}} & \textit{intro.} & 0.00 & 1.50 & \textbf{*} & 0.230 & \cellcolor{magnitudeS}(S) & 0.00 & 1.50 & \textbf{*} & 0.230 & \cellcolor{magnitudeS}(S) & 0.00 & 0.00 & 0.750 & 0.132 & \cellcolor{magnitudeN}(N) & 0.00 & 0.50 & 0.062 & 0.390 & \cellcolor{magnitudeM}(M) & 0.00 & 0.00 & 0.250 & 0.070 & \cellcolor{magnitudeN}(N) & \text{--} & \text{--} & \text{--} & \text{--} & \cellcolor{magnitudeN}(N) & \text{--} & \text{--} & \text{--} & \text{--} & \cellcolor{magnitudeN}(N) \\
\cmidrule(lr){3-38}
 &  & \textit{rem.} & 2.00 & 0.00 & 0.062 & -0.530 & \cellcolor{magnitudeL}(L) & 0.50 & 0.00 & \textbf{*} & -0.324 & \cellcolor{magnitudeS}(S) & 1.00 & 0.00 & 0.250 & -0.331 & \cellcolor{magnitudeM}(M) & 1.50 & 0.00 & 0.125 & -0.360 & \cellcolor{magnitudeM}(M) & 2.00 & 0.00 & 0.250 & -0.370 & \cellcolor{magnitudeM}(M) & \text{--} & \text{--} & \text{--} & \text{--} & \cellcolor{magnitudeN}(N) & \text{--} & \text{--} & \text{--} & \text{--} & \cellcolor{magnitudeN}(N) \\
\cmidrule(lr){3-38}
 &  & \textit{net} & -1.50 & 1.00 & \textbf{**} & 0.630 & \cellcolor{magnitudeL}(L) & 0.00 & 1.50 & \textbf{**} & 0.430 & \cellcolor{magnitudeM}(M) & -1.00 & 0.00 & 0.143 & 0.347 & \cellcolor{magnitudeM}(M) & -1.50 & 0.00 & \textbf{**} & 0.530 & \cellcolor{magnitudeL}(L) & -1.50 & 0.00 & 0.051 & 0.320 & \cellcolor{magnitudeS}(S) & \text{--} & \text{--} & \text{--} & \text{--} & \cellcolor{magnitudeN}(N) & \text{--} & \text{--} & \text{--} & \text{--} & \cellcolor{magnitudeN}(N) \\

\midrule
\multirow{3}{*}{\rotatebox{90}{\textit{fatal}}} & \multirow{3}{*}{\texttt{fatal}} & \textit{intro.} & 0.00 & 0.00 & 1.000 & 0.000 & \cellcolor{magnitudeN}(N) & \text{--} & \text{--} & \text{--} & \text{--} & \cellcolor{magnitudeN}(N) & 0.00 & 0.00 & 1.000 & 0.000 & \cellcolor{magnitudeN}(N) & \text{--} & \text{--} & \text{--} & \text{--} & \cellcolor{magnitudeN}(N) & \text{--} & \text{--} & \text{--} & \text{--} & \cellcolor{magnitudeN}(N) & 0.00 & 0.00 & 1.000 & 0.000 & \cellcolor{magnitudeN}(N) & \text{--} & \text{--} & \text{--} & \text{--} & \cellcolor{magnitudeN}(N) \\
\cmidrule(lr){3-38}
 &  & \textit{rem.} & 1.00 & 1.00 & 0.500 & -0.180 & \cellcolor{magnitudeS}(S) & \text{--} & \text{--} & \text{--} & \text{--} & \cellcolor{magnitudeN}(N) & 1.00 & 1.00 & 0.688 & 0.120 & \cellcolor{magnitudeN}(N) & \text{--} & \text{--} & \text{--} & \text{--} & \cellcolor{magnitudeN}(N) & \text{--} & \text{--} & \text{--} & \text{--} & \cellcolor{magnitudeN}(N) & 1.00 & 1.00 & 0.500 & -0.091 & \cellcolor{magnitudeN}(N) & \text{--} & \text{--} & \text{--} & \text{--} & \cellcolor{magnitudeN}(N) \\
\cmidrule(lr){3-38}
 &  & \textit{net} & -1.00 & -1.00 & 0.500 & 0.180 & \cellcolor{magnitudeS}(S) & \text{--} & \text{--} & \text{--} & \text{--} & \cellcolor{magnitudeN}(N) & -1.00 & -1.00 & 0.688 & -0.120 & \cellcolor{magnitudeN}(N) & \text{--} & \text{--} & \text{--} & \text{--} & \cellcolor{magnitudeN}(N) & \text{--} & \text{--} & \text{--} & \text{--} & \cellcolor{magnitudeN}(N) & -1.00 & -1.00 & 0.500 & 0.091 & \cellcolor{magnitudeN}(N) & \text{--} & \text{--} & \text{--} & \text{--} & \cellcolor{magnitudeN}(N) \\
\bottomrule
\end{tabular}
}
\vspace{-.5cm}
\end{table*}

\textit{\textbf{Convention.}} Convention diagnostics appear in most of every model's pairs, from 35 of GPT-OSS's 47 to 122 of Sonnet's 142. The one consistently LLM-favourable symbol is \texttt{missing-function-} \texttt{docstring}, Haiku, Sonnet, GLM, GPT-5H, and GPT-OSS introduce significantly fewer of these diagnostics than their matched human-written patches, with large effects for all except GPT-5H. This fits a picture in which, when these models synthesize a new function or helper, they attach a docstring as part of the generated unit. Naming and line length move the other way for the models that write the most new code. GPT-5H is the weakest on this category: its patches introduce significantly more \texttt{invalid-name} (medium), \texttt{line-too-long} (medium), and \texttt{consider-using-f-string} (small) diagnostics than the matched human patches, and on net its docstring advantage disappears. GLM is next, adding significantly more \texttt{line-too-long} diagnostics even while it also records a large reduction in missing docstrings. Codex and Gemini, in contrast, are as clean as or cleaner than their human counterparts: both introduce significantly fewer \texttt{invalid-name} diagnostics, and Gemini also introduces fewer \texttt{line-too-long} diagnostics, both with medium effects. No model shows a significant \texttt{wrong-import-order} difference. The split between \texttt{missing-function-docstring} on one side and \texttt{line-too-long} and \texttt{invalid-name} on the other indicates that conformance is applied to the generated unit rather than to the surrounding file: several LLMs introduce fewer f-string diagnostics but remove fewer pre-existing ones, a generation cleanup asymmetry that mirrors the additive, low-deletion profile from RQ1.

\textit{\textbf{Refactor.}} Refactor diagnostics are observable for roughly half of each model's pairs, from 18 of GPT-OSS's 47 to 68 of Sonnet's 142; GPT-OSS has too few for any refactor symbol to be tested. The recurring result is a small but significant net increase in \texttt{too-many-branches} for Haiku, Sonnet, and GLM, with GPT-5H trending the same way just short of significance; GLM additionally has a medium net increase in \texttt{no-else-return}. Codex and Gemini are indistinguishable from their human counterparts here, so GLM is the weakest model on this category, followed by Haiku and Sonnet. These diagnostics align with the RQ2 increases in cyclomatic complexity, nesting, and execution paths: rather than reorganizing a broader control-flow structure, an LLM can satisfy additional cases by inserting guards, branches, or fallback paths into the function already identified as relevant. To illustrate this pattern, manual inspection of the Ansible package-manager detection issue (\texttt{ansible-748f53})\footnote{\url{https://github.com/issam0ukhay/Replication-Package-TOSEM/tree/main/too-many-branches}} shows that \texttt{PkgMgrFactCollector.\_check\_rh\_versions()} contained 15 branches before modification, already exceeding Pylint's threshold of 12. The human patch reorganizes the distribution-specific decision logic and removes the existing \texttt{too-many-branches} diagnostic, whereas Sonnet adds conditional cases to the same function and increases the branch count to 18, and GLM increases it to 22. Pylint records the previous diagnostic as removed and a new diagnostic as introduced for the LLM patches, leaving their net count at zero, while the human patch has a net count of $-1$. Although all three patches pass the required tests, only the human patch eliminates the excessive-branching condition, directly connecting the Pylint result to the higher cyclomatic-complexity and execution-path counts reported in RQ2. The other refactor symbols show no significant differences for any model.

\textit{\textbf{Warning.}} Warning diagnostics appear in 29 of GPT-OSS's 47 pairs and as many as 80 of Sonnet's 142, and this is the category where LLM patches diverge from human patches most broadly. The \texttt{unused-import} symbol provides a second manifestation of additive repair. Every model with enough data leaves a significantly higher net count than its matched human patch: medium effects for Haiku, Sonnet, and Gemini, a large effect for GLM, and a medium effect for GPT-OSS, while Codex and GPT-5H move the same way without quite reaching significance. The fact that several LLMs also remove fewer existing unused imports supports the interpretation that their patches prioritize the immediate failing behaviour over cleanup of the surrounding file. Through manual inspection, the Ansible identifier-validation issue (\texttt{ansible-1ee70f})\footnote{\url{https://github.com/issam0ukhay/Replication-Package-TOSEM/tree/main/unused-import}} makes it more clear. Before either patch, \texttt{isidentifier()} relied on \texttt{ast.parse()}, making \texttt{import ast} necessary. Both the human and Haiku patches replace this AST-based implementation, but the human patch also replaces \texttt{import ast} with \texttt{import keyword}, keeping the imports consistent with the new implementation. Haiku retains \texttt{ast} and additionally imports \texttt{re}, although neither module is used by its final implementation; Pylint consequently reports two newly introduced \texttt{unused-import} diagnostics for Haiku and none for the matched human patch. GPT-OSS exhibits the same mechanism on this issue, retaining the now-unused \texttt{ast} import and producing one new diagnostic. This example shows that an unused-import diagnostic need not result from adding an unnecessary import: replacing the code that consumed a previously valid import can strand the dependency. The second broad signal is \texttt{protected-access}, where Haiku and Gemini show large net increases and Sonnet a medium one, patches that reach into an existing implementation rather than extending a public interface. One example that helps explain this mechanism is the OpenLibrary language-metadata issue (\texttt{openlibrary-6e889f})\footnote{\url{https://github.com/issam0ukhay/Replication-Package-TOSEM/tree/main/protected-access}}, which requires a helper that maps a full language name to its three-character code while considering canonical and translated names. Sonnet implements the lookup by accessing the internal \texttt{lang.\_data} representation at six locations, including the storage used for translated names and alternative labels, and Pylint reports six newly introduced \texttt{protected-access} diagnostics. The matched human patch instead uses the exposed \texttt{language.name}, \texttt{language.name\_translated}, and \texttt{language.code} attributes and introduces no corresponding diagnostic. Although both patches satisfy the functional tests, the Sonnet implementation is coupled to OpenLibrary's internal object representation and may therefore be affected by an internal representation change even if the public language interface remains stable. Finally, \texttt{broad-except} singles out GPT-5H as the weakest model here: it has a large, highly significant net increase in broad exception handling, with Codex trending the same way just short of significance. Catching a general exception can preserve execution across multiple runtime paths, but it also obscures which failures are expected and may suppress unrelated defects. Only \texttt{redefined-outer-name} and \texttt{fixme} show no significant differences for any model.

\textit{\textbf{Error.}} Error diagnostics are observable for at most 22 pairs per model; only Haiku and Sonnet reach the minimum sample for \texttt{import-error} and only Sonnet for \texttt{no-member}, and no comparison is significant. This scarcity follows from retaining only test-passing patches in production files that analyse cleanly, so the non-significant results reflect insufficient evidence rather than equivalence between the two patch sources.

\textit{\textbf{Fatal.}} Fatal diagnostics appear for at most three models (Haiku, Codex, GPT-5H), sit near zero for both patch sources, and yield no significant differences; as with the error category, this reflects the analyzability filter and not a measured equivalence.

No single quality ranking is warranted, because each model solves a different subset of issues, but the direction of the evidence is consistent. GPT-5H diverges from its matched human patches on the most fronts: it is the weakest model on the convention category and on \texttt{broad-except}, and it trends worse on \texttt{too-many-branches}. GLM is the weakest on refactor and on \texttt{unused-import}, and it adds line-length diagnostics even while it also reduces missing docstrings. Haiku and Sonnet are strong on documentation but significantly worse than their human counterparts on \texttt{too-many-branches}, \texttt{unused-import}, and \texttt{protected-access}. Gemini is the only model that significantly improves convention signals, yet it still shows large increases in \texttt{unused-import} and \texttt{protected-access}. Codex stays closest to its human counterparts, with its one significant difference among the curated symbols (\texttt{invalid-name}) favouring the model, and GPT-OSS has too little coverage for a firm verdict outside the warning category.

\begin{tcolorbox}
\textbf{Summary of RQ3.} LLMs often generate conventionally styled code but do not consistently integrate it cleanly with the surrounding system. The resulting unused imports, protected accesses, and additional branches expose a \emph{generation--integration gap}: test-passing and locally well-styled code can still introduce repository-level maintenance risks.
\end{tcolorbox}

\section{Related Work}

\label{sec:related}
We position this study at the intersection of repository-level issue resolution, empirical evaluation of LLM-generated code quality, comparisons between LLM-generated and human-written changes, and static analysis for quality assurance.

\subsection{Repository-Level Issue Resolution by LLM Agents}
Early code-generation benchmarks, including HumanEval~\cite{chen2021evaluating} and MBPP~\cite{austin2021program}, evaluate self-contained programming tasks and have been instrumental in measuring functional correctness. Repository-level benchmarks impose a different setting, an agent must interpret an issue, navigate an existing codebase, identify the relevant implementation context, and construct a patch that integrates with the surrounding system. SWE-bench~\cite{jimenez2023swe} established this evaluation paradigm using issues and patches from open-source repositories, and SWE-Bench Pro~\cite{deng2025swe} extends it with larger and more context-dependent tasks.

Recent work has examined both the capabilities and the limitations of agents in this setting. Xia et al.~\cite{xia2025demystifying} showed that a comparatively simple localization repair validdation workflow can compete with more elaborate agent architectures, while also identifying problematic benchmark instances. Rondon et al.~\cite{rondon2025google} evaluated agent-based repair on 178 bugs from Google's issue tracker and found that industrial bugs differ from SWE-bench tasks in language diversity, size, and the distribution of changes. Closest to our study, Chen and Jiang~\cite{chen2025evaluating} analyzed 4,892 patches produced by ten agents for 500 SWE-bench Verified issues. Their results show that test-passing agent and developer patches can differ in the files and functions they modify and in selected quality indicators. These studies establish repository-level patching as a distinct empirical setting and motivate analyses that look beyond the final pass/fail result.

\subsection{Quality Beyond Functional Correctness}
An expanding body of work evaluates generated code along dimensions other than test-suite correctness. Yeti\c{s}tiren et al.~\cite{yeticstiren2023evaluating} compared code produced by Copilot, CodeWhisperer, and ChatGPT using correctness, security, reliability, and maintainability indicators. Liu et al.~\cite{liu2024nofinger} assessed ChatGPT-generated solutions across 728 algorithmic problems in five programming languages, combining correctness, complexity, and security analyses. In a complementary study, Liu et al.~\cite{liu2024refining} analyzed 4,066 Java and Python programs with compiler, runtime, and static-analysis feedback and showed that some detected quality problems can be reduced through iterative feedback, although they are not eliminated consistently. Tambon et al.~\cite{tambon2025bugs} developed a taxonomy of recurrent bugs from 333 LLM-generated programs, demonstrating that generated code can fail through mechanisms such as missing corner cases, incomplete generation, and prompt misinterpretation.

Recent studies broaden this evidence. Li et al.~\cite{li2026multidimensional} evaluated 65,325 suggestions produced by five coding tools for 2,613 tasks in five languages, considering functional correctness, reliability, maintainability, and complexity. Sun et al.~\cite{sun2026quality} combined a systematic review, industry workshops, and an empirical evaluation of functionally correct patches, finding that non-functional outcomes vary across security, maintainability, and performance measures. Together, these studies demonstrate the value of multidimensional evaluation, but most analyze generated programs or suggestions rather than issue-matched changes to an existing repository.

\subsection{LLM-Generated and Human-Written Changes}
Recent research compares LLM-generated changes with developer contributions. Chen and Jiang~\cite{chen2025evaluating} compare agent and developer patches at the level of change patterns and selected quality measures. Cordeiro et al.~\cite{cordeiro2026refactoring} compare StarCoder2 and developer refactorings across 30 Java projects, showing that LLMs and developers address different categories of refactoring opportunities. Horikawa et al.~\cite{horikawa2025agenticrefactoring} analyze 15,451 agentic refactoring instances from the AIDev dataset using RefactoringMiner and DesigniteJava. They find that agents concentrate more strongly on low-level, localized refactorings than the human refactoring patterns used as their comparison baseline. Their RQ4 before--after analysis reports small improvements in selected structural metrics, particularly for medium-level refactorings, but negligible reductions in design- and implementation-smell counts. Watanabe et al.~\cite{watanabe2026agentic} study 567 Claude Code pull requests across 157 open-source projects and report that, although most accepted contributions are merged, a substantial fraction undergoes additional human revision. This in-the-wild evidence captures integration and refactoring practices, whereas our benchmark-based pairing directly compares an LLM-generated patch with the human-written patch for the same issue and starting revision. Test-suite success also does not guarantee equivalence to the developer solution. Wang et al.~\cite{wang2025solved} manually analyzed plausible SWE-bench patches and identified test-passing solutions that were incomplete or behaviorally different from the corresponding developer fixes. Martinez and Franch~\cite{martinez2026benchmark} likewise examine SWE-bench from an automated-program-repair perspective and emphasize that benchmark construction and interpretation affect the conclusions drawn from leaderboard results. These findings motivate treating functional correctness as one evaluation dimension rather than as a complete characterization of a patch.

\textbf{Positioning of this study.} Prior research has separately examined repository-level agent behavior~\cite{xia2025demystifying,rondon2025google,chen2025evaluating}, multidimensional quality of generated programs~\cite{yeticstiren2023evaluating,liu2024nofinger,liu2024refining,tambon2025bugs,li2026multidimensional,sun2026quality}, real-world agentic pull requests~\cite{watanabe2026agentic}, human--LLM refactoring differences~\cite{cordeiro2026refactoring,horikawa2025agenticrefactoring}, and the adequacy of test-based benchmarks~\cite{wang2025solved,martinez2026benchmark}. Relatively little work combines these perspectives in an issue-matched design across multiple repository-level agents. We extend the literature by comparing test-passing LLM-generated and human-written patches for the same SWE-Bench Pro issues and base commits. The comparison covers patch structure (RQ1), 26 structural metrics spanning seven quality attributes (RQ2), and changes in Pylint diagnostics (RQ3). This design does not assume that one patch source is uniformly superior; instead, it identifies where functionally successful patches exhibit different structural and coding-standard profiles.

\section{Study Implications}
\label{sec:discussion}
Our findings show that test-passing LLM-generated and human-written patches can have different change structures, structural-metric profiles, and coding-standard signals. They do not establish that improvements in functional correctness cause reductions in structural quality, nor do they support a uniform ranking of the evaluated LLMs because each model succeeds on a different subset of issues. The implications therefore concern how functionally successful patches should be reviewed, evaluated, and improved. Because passing tests and being well structured are shown here to be independent outcomes, we argue that code quality must become a first-class evaluation criterion in agent benchmarks, reported and improved alongside pass rate rather than inferred from it.

\subsection{Implications for Practitioners}
Passing the available tests should be treated as a necessary acceptance criterion rather than as a complete assessment of a generated patch. RQ1 shows that LLM-generated patches are generally more localized and addition-oriented than their matched human-written patches. Such locality can reduce the immediate review surface, but it can also leave obsolete code or surrounding design inconsistencies untouched. Reviewers should therefore examine whether newly added conditions, helper functions, or abstractions replace existing logic or merely accumulate beside it. RQ2 identifies complexity as the structural attribute that most consistently separates the two patch sources: six of the seven LLMs exhibit higher changes in cyclomatic complexity, weighted-method complexity, nesting, or execution paths than their matched human patches. By contrast, most comparisons for coupling, cohesion, and inheritance are negligible. This pattern supports a targeted review strategy rather than a blanket assumption that every structural property is worse. Review effort should concentrate on control-flow growth, duplicated decision logic, unnecessary helper extraction, and opportunities to remove superseded code. RQ3 further shows that coding-standard differences are heterogeneous. Some LLMs introduce fewer missing-docstring or invalid-name diagnostics, while particular models produce more long-line or excessive-branching signals. Consequently, organizations should run project-configured linters and static analyzers on generated patches, but interpret individual diagnostics in context rather than using the total warning count as a universal quality score. The human revisions observed in real-world agentic pull requests by Watanabe et al.~\cite{watanabe2026agentic} similarly reinforce the continued role of review after an agent produces a functionally acceptable contribution. Organizations evaluating coding agents should use a representative internal task set and measure both functional and non-functional outcomes. Cross-model comparisons in our dataset must be interpreted cautiously because each LLM solves a different collection of issues. A model-level quality profile based on one benchmark should therefore not be treated as a context-independent ranking.

\subsection{Implications for Researchers}
Our results support evaluations that complement test-suite outcomes with patch-level and code-level evidence. Recent multidimensional studies reach a similar conclusion for generated programs and patches~\cite{li2026multidimensional,sun2026quality}; our findings extend this perspective to issue-matched LLM and human patches. Future benchmarks should report not only whether an issue is resolved, but also how the patch distributes its changes, alters structural metrics, and affects project-specific static-analysis diagnostics. Issue-level pairing is important because structural measurements are sensitive to task content. Researchers should publish the solved-instance set for every model, retain the matched human observation, and report per-model sample sizes. Comparisons between models should either use a common solved subset or explicitly control for issue-level differences. Statistical analyses should also preserve the paired design, document the treatment of zero differences and ties, and address multiple testing when many models, metrics, and diagnostic symbols are examined. The qualitative examples in RQ2 demonstrate that similar aggregate values can arise from different implementation strategies. For example, an LLM may preserve a complexity total by moving logic into helpers, or preserve an inheritance metric while retaining an obsolete abstraction. Combining quantitative distributions with issue-level inspection is therefore valuable for explaining the mechanisms behind a metric difference and for avoiding interpretations that equate every increase or decrease with a quality improvement. Finally, benchmark validity remains part of quality evaluation. Test-passing patches may still diverge from the intended developer behavior~\cite{wang2025solved}, and benchmark construction influences what a successful repair represents~\cite{martinez2026benchmark}. Structural metrics and Pylint diagnostics do not replace semantic validation; they provide additional evidence about patches that have already satisfied the benchmark's functional tests.

\subsection{Implications for AI Agent Developers}
The recurrent complexity differences suggest that agent pipelines could benefit from a quality-aware validation stage after tests pass. A practical loop could measure changed-function complexity, nesting, execution paths, and selected project lint rules; identify regressions relative to the base revision; and ask the agent to simplify the patch without changing its tested behavior. CORE demonstrates that LLMs can use static-analysis feedback to resolve detected code-quality issues~\cite{wadhwa2024core}, although the effectiveness of such a loop for autonomous repository-level agents requires direct evaluation. Quality signals should guide generation rather than operate as unconditional optimization targets. Adding a method, increasing a coupling measure, or retaining an additional branch can be justified by the task, and aggressively minimizing a metric may harm clarity or correctness. A more appropriate objective is to avoid unnecessary structural growth while respecting the repository's existing conventions and architecture. Candidate-patch reranking could therefore combine test outcomes with change locality, complexity deltas, and project-specific diagnostic changes, while retaining human review for trade-offs that cannot be reduced to a single score.

\section{Threats to Validity}
\label{sec:threats}
We discuss threats to construct, internal, conclusion, external, and reliability validity. The paired design reduces several sources of variation by comparing an LLM-generated patch and a human-written patch for the same issue and base commit, but it does not eliminate all alternative explanations.

\subsection{Construct Validity}
Our analysis operationalizes structural quality through 26 metrics spanning cohesion, coupling, complexity, inheritance, encapsulation, abstraction, and design size. It complements these measures with Pylint diagnostics across five coding-standard categories. These measures capture internal structure and static-analysis signals, not maintainability, readability, review effort, defect proneness, or technical debt directly. Moreover, some metrics are context-dependent: an increase in methods, coupling, or lines of code can be justified by the task and should not automatically be interpreted as degradation. We therefore report individual metrics and effect directions rather than collapsing them into a single quality score.  SciTools Understand and DesignitePy implement metric definitions at different entity levels, and their results may be affected by parsing limitations or language features. Pylint diagnostics depend on the analyzer version, configuration, dependency environment, and project conventions. A diagnostic may also move or change when surrounding lines are edited even if the underlying concern remains similar. We reduce systematic tool bias by applying the same versions, configurations, filtering rules, and before-and-after procedure to both patch sources. Nevertheless, false positives, false negatives, and tool-specific interpretations remain possible. Functional correctness is defined by the benchmark's available tests. Passing those tests does not establish behavioral equivalence to the developer patch, and prior work has identified plausible SWE-bench patches that remain incomplete or behaviorally different~\cite{wang2025solved}. Conversely, the human-written patch is not an error-free quality oracle and may contain task-specific compromises or unrelated cleanup. Our comparisons should therefore be interpreted as differences between two functionally accepted implementations.

\subsection{Internal Validity}
Pairing patches by issue and base commit controls for much of the variation in task requirements and starting code. However, the analysis includes only LLM patches that pass the benchmark tests, so it excludes failed attempts, and it measures only the production-code portion of each patch. The findings consequently characterize the production-code portions of successful patches, not the complete behavior of each agent.

The seven LLMs solve different subsets of issues. Within each LLM--human comparison, the paired design holds the task constant, but comparisons across LLMs can still be confounded by differences in issue difficulty, repository composition, and task type. We therefore avoid interpreting cross-model differences as causal effects of model architecture, training, or benchmark performance. A common solved-instance subset or an issue-level hierarchical analysis would be required for stronger cross-model conclusions. The production-code classifier applies deterministic path and file-type rules to every patch, but borderline files may be categorized differently under project-specific conventions. In addition, the issue-level examples used to explain quantitative patterns were selected for their explanatory value and do not estimate how frequently a mechanism occurs. These examples support the interpretation of the measured distributions but should not be treated as an independent prevalence analysis.

\subsection{External Validity}
The study is restricted to Python issues from three open-source repositories in SWE-Bench Pro. The results may not be generalized to other programming languages, repository architectures, proprietary systems, safety-critical domains, or projects with different coding conventions. Industrial repair tasks can also differ from SWE-bench issues in language, size, and change distribution~\cite{rondon2025google}. Replication across languages, organizations, and task sources is needed before treating the observed patterns as universal properties of coding agents. The evaluated LLMs' submissions represent a snapshot of rapidly evolving systems. Changes to model versions, prompts, tools, inference budgets, or agent scaffolding may result in different patch profiles. Similarly, the human patches were created by contributors to open-source projects and may not represent development practices in all professional settings. Because SWE-Bench Pro is a public benchmark, training-data contamination, benchmark-specific tuning, or repeated exposure to related repositories cannot be ruled out for every evaluated system. Benchmark design also influences what is counted as a successful repair~\cite{martinez2026benchmark}. We do not have evidence that contamination or leaderboard optimization caused the observed structural differences; these factors are therefore potential limits on generalization rather than explanations of our results.

\section{Conclusion}
\label{sec:conclusion}
This paired study compares test-passing LLM-generated and human-written patches for the same SWE-Bench Pro issues and base commits. Across seven LLMs and three Python repositories, the results reveal a consistent difference in implementation strategies rather than a uniform ordering of quality. LLM-generated patches tend to be more localized, more addition-oriented, and less deletion-intensive. Complexity is the structural attribute that most consistently distinguishes patch sources, whereas coupling, cohesion, and inheritance are generally similar. Coding-standard differences are more heterogeneous: particular LLMs improve some documentation or naming signals while increasing selected line-length or branching diagnostics.

The central contribution is evidence that functionally accepted patches can reach the same observable outcome through measurably different internal structures. The issue-matched comparison also shows why neither test success nor a single aggregate quality score are sufficient to characterize generated patches. LLM-generated code is not uniformly inferior to human-written code; instead, the two sources exhibit distinct and context-dependent profiles across patch composition, structural metrics, and coding-standard diagnostics.

\section*{Disclaimer}
Generative AI tools assisted with language editing and table formatting in compliance with ACM policies on AI use in publications. The authors are responsible for verifying the analyses, citations, interpretations and final text.

\section*{Data Availability}
A replication package containing the datasets and source code used in this study are publicly available at \cite{replication_package}.

\section*{Acknowledgments}
This work was supported by the Natural Sciences and Engineering Research Council of Canada (NSERC).

\bibliographystyle{unsrtnat}
\bibliography{references}

@misc{replication_package,
  title        = {Replication Package for "Same Issues, Different Fixes: Code Quality in LLM-Generated and Human-Written Patches"},
  howpublished = {\url{https://github.com/stilab-ets/LLMcodequality}},
  year         = {2026}
}

@article{sharma2020we,
  title={Do we need improved code quality metrics?},
  author={Sharma, Tushar and Spinellis, Diomidis},
  journal={arXiv preprint arXiv:2012.12324},
  year={2020}
}

@inproceedings{boloori2025dpy,
  title={DPy: Code Smells Detection Tool for Python},
  author={Boloori, Aryan and Sharma, Tushar},
  booktitle={International Conference on Mining Software Repositories (MSR)},
  pages={826--830},
  year={2025},
}

@article{jiang2024survey,
  title={A survey on large language models for code generation},
  author={Jiang, Juyong and Wang, Fan and Shen, Jiasi and Kim, Sungju and Kim, Sunghun},
  journal={arXiv preprint arXiv:2406.00515},
  year={2024}
}

@article{tosi2024studying,
  title={Studying the quality of source code generated by different ai generative engines: An empirical evaluation},
  author={Tosi, Davide},
  journal={Future Internet},
  volume={16},
  number={6},
  pages={188},
  year={2024},
  publisher={MDPI}
}

@article{suh2024empirical,
  title={An empirical study on automatically detecting AI-generated source code: How far are we?},
  author={Suh, Hyunjae and Tafreshipour, Mahan and Li, Jiawei and Bhattiprolu, Adithya and Ahmed, Iftekhar},
  journal={arXiv preprint arXiv:2411.04299},
  year={2024}
}

@inproceedings{chen2025evaluating,
  title={Evaluating software development agents: Patch patterns, code quality, and issue complexity in real-world github scenarios},
  author={Chen, Zhi and Jiang, Lingxiao},
  booktitle={IEEE International Conference on Software Analysis, Evolution and Reengineering (SANER)},
  pages={657--668},
  year={2025},
}

@article{xia2025demystifying,
  title={Demystifying {LLM}-Based Software Engineering Agents},
  author={Xia, Chunqiu Steven and Deng, Yinlin and Dunn, Soren and Zhang, Lingming},
  journal={Proceedings of the ACM on Software Engineering},
  volume={2},
  number={FSE},
  pages={801--824},
  year={2025},
  doi={10.1145/3715754}
}

@inproceedings{rondon2025google,
  title={Evaluating Agent-Based Program Repair at {Google}},
  author={Rondon, Pat and Wei, Renyao and Cambronero, Jos\'{e} and Cito, J\"{u}rgen and Sun, Aaron and Sanyam, Siddhant and Tufano, Michele and Chandra, Satish},
  booktitle={2025 IEEE/ACM 47th International Conference on Software Engineering: Software Engineering in Practice (ICSE-SEIP)},
  year={2025},
  organization={IEEE},
  doi={10.1109/ICSE-SEIP66354.2025.00038}
}

@article{liu2024nofinger,
  title={No Need to Lift a Finger Anymore? Assessing the Quality of Code Generation by {ChatGPT}},
  author={Liu, Zhijie and Tang, Yutian and Luo, Xiapu and Zhou, Yuming and Zhang, Liang Feng},
  journal={IEEE Transactions on Software Engineering},
  volume={50},
  number={6},
  pages={1548--1584},
  year={2024},
  doi={10.1109/TSE.2024.3392499}
}

@article{liu2024refining,
  title={Refining {ChatGPT}-Generated Code: Characterizing and Mitigating Code Quality Issues},
  author={Liu, Yue and Le-Cong, Thanh and Widyasari, Ratnadira and Tantithamthavorn, Chakkrit and Li, Li and Le, Xuan-Bach D. and Lo, David},
  journal={ACM Transactions on Software Engineering and Methodology},
  year={2024},
  doi={10.1145/3643674}
}

@article{tambon2025bugs,
  title={Bugs in Large Language Models Generated Code: An Empirical Study},
  author={Tambon, Florian and Moradi-Dakhel, Arghavan and Nikanjam, Amin and Khomh, Foutse and Desmarais, Michel C. and Antoniol, Giuliano},
  journal={Empirical Software Engineering},
  volume={30},
  number={3},
  pages={65},
  year={2025},
  doi={10.1007/s10664-025-10614-4}
}

@article{li2026multidimensional,
  title={A Multi-Dimensional Quality Evaluation of Code Generated by {LLM}-Based Tools Across Multiple Programming Languages},
  author={Li, Ruimeng and Mo, Ran and Zeng, Yao and Liu, Zili and Li, Zengyang and Ma, Yutao},
  journal={ACM Transactions on Software Engineering and Methodology},
  year={2026},
  doi={10.1145/3800582}
}

@article{sun2026quality,
  title={Quality Assurance of {LLM}-Generated Code: Addressing Non-Functional Quality Characteristics},
  author={Sun, Xin and St\r{a}hl, Daniel and Sandahl, Kristian and Kessler, Christoph},
  journal={Journal of Systems and Software},
  volume={238},
  pages={112885},
  year={2026},
  doi={10.1016/j.jss.2026.112885}
}

@article{cordeiro2026refactoring,
  title={An Empirical Study on the Code Refactoring Capability of Large Language Models},
  author={Cordeiro, Jonathan and Noei, Shayan and Zou, Ying},
  journal={ACM Transactions on Software Engineering and Methodology},
  year={2026},
  doi={10.1145/3801158}
}

@article{horikawa2025agenticrefactoring,
  title={Agentic Refactoring: An Empirical Study of {AI} Coding Agents},
  author={Horikawa, Kosei and Li, Hao and Kashiwa, Yutaro and Adams, Bram and Iida, Hajimu and Hassan, Ahmed E.},
  journal={arXiv preprint arXiv:2511.04824},
  year={2025},
  eprint={2511.04824},
  archivePrefix={arXiv},
  primaryClass={cs.SE},
  doi={10.48550/arXiv.2511.04824}
}

@article{watanabe2026agentic,
  title={On the Use of Agentic Coding: An Empirical Study of Pull Requests on {GitHub}},
  author={Watanabe, Miku and Li, Hao and Kashiwa, Yutaro and Reid, Brittany and Iida, Hajimu and Hassan, Ahmed E.},
  journal={ACM Transactions on Software Engineering and Methodology},
  year={2026},
  doi={10.1145/3798166}
}

@article{wadhwa2024core,
  title={{CORE}: Resolving Code Quality Issues Using {LLM}s},
  author={Wadhwa, Nalin and Pradhan, Jui and Sonwane, Atharv and Sahu, Surya Prakash and Natarajan, Nagarajan and Kanade, Aditya and Parthasarathy, Suresh and Rajamani, Sriram},
  journal={Proceedings of the ACM on Software Engineering},
  volume={1},
  number={FSE},
  pages={789--811},
  year={2024},
  doi={10.1145/3643762}
}

@inproceedings{martinez2026benchmark,
  title={What's in a Benchmark? The Case of {SWE-Bench} in Automated Program Repair},
  author={Martinez, Matias and Franch, Xavier},
  booktitle={2026 IEEE/ACM 48th International Conference on Software Engineering: Software Engineering in Practice (ICSE-SEIP)},
  year={2026},
  doi={10.1145/3786583.3786904}
}

@article{chen2021evaluating,
  title={Evaluating large language models trained on code},
  author={Chen, Mark and Tworek, Jerry and Jun, Heewoo and Yuan, Qiming and Pinto, Henrique Ponde De Oliveira and Kaplan, Jared and Edwards, Harri and Burda, Yuri and Joseph, Nicholas and Brockman, Greg and others},
  journal={arXiv preprint arXiv:2107.03374},
  year={2021}
}

@article{harding2024coding,
  title={Coding on copilot: 2023 data suggests downward pressure on code quality},
  author={Harding, William and Kloster, Matthew},
  journal={https://www. gitclear. com/coding\_on\_copilot\_data\_shows\_ais\_downward\_pressure\_on\_code\_quality/},
  year={2024}
}

@article{jimenez2023swe,
  title={Swe-bench: Can language models resolve real-world github issues?},
  author={Jimenez, Carlos E and Yang, John and Wettig, Alexander and Yao, Shunyu and Pei, Kexin and Press, Ofir and Narasimhan, Karthik},
  journal={arXiv preprint arXiv:2310.06770},
  year={2023}
}

@article{mccabe1976complexity,
  title={A complexity measure},
  author={McCabe, Thomas J},
  journal={IEEE Transactions on software Engineering},
  number={4},
  pages={308--320},
  year={1976},
  publisher={IEEE}
}

@article{kruchten2012technical,
  title={Technical debt: From metaphor to theory and practice},
  author={Kruchten, Philippe and Nord, Robert L and Ozkaya, Ipek},
  journal={Ieee software},
  volume={29},
  number={6},
  pages={18--21},
  year={2012},
  publisher={IEEE}
}

@article{austin2021program,
  title={Program synthesis with large language models},
  author={Austin, Jacob and Odena, Augustus and Nye, Maxwell and Bosma, Maarten and Michalewski, Henryk and Dohan, David and Jiang, Ellen and Cai, Carrie and Terry, Michael and Le, Quoc and others},
  journal={arXiv preprint arXiv:2108.07732},
  year={2021}
}

@article{yang2024swe,
  title={Swe-agent: Agent-computer interfaces enable automated software engineering},
  author={Yang, John and Jimenez, Carlos E and Wettig, Alexander and Lieret, Kilian and Yao, Shunyu and Narasimhan, Karthik and Press, Ofir},
  journal={Advances in Neural Information Processing Systems},
  volume={37},
  pages={50528--50652},
  year={2024}
}

@article{yeticstiren2023evaluating,
  title={Evaluating the code quality of ai-assisted code generation tools: An empirical study on github copilot, amazon codewhisperer, and chatgpt},
  author={Yeti{\c{s}}tiren, Burak and {\"O}zsoy, I{\c{s}}{\i}k and Ayerdem, Miray and T{\"u}z{\"u}n, Eray},
  journal={arXiv preprint arXiv:2304.10778},
  year={2023}
}

@article{lavazza2023empirical,
  title={An empirical study on software understandability and its dependence on code characteristics},
  author={Lavazza, Luigi and Morasca, Sandro and Gatto, Marco},
  journal={Empirical Software Engineering},
  volume={28},
  number={6},
  pages={155},
  year={2023},
  publisher={Springer}
}

@article{chowdhury2011using,
  title={Using complexity, coupling, and cohesion metrics as early indicators of vulnerabilities},
  author={Chowdhury, Istehad and Zulkernine, Mohammad},
  journal={Journal of Systems Architecture},
  volume={57},
  number={3},
  pages={294--313},
  year={2011},
  publisher={Elsevier}
}

@inproceedings{alomar2019impact,
  title={On the impact of refactoring on the relationship between quality attributes and design metrics},
  author={AlOmar, Eman Abdullah and Mkaouer, Mohamed Wiem and Ouni, Ali and Kessentini, Marouane},
  booktitle={International Symposium on Empirical Software Engineering and Measurement (ESEM)},
  pages={1--11},
  year={2019},
}

@article{cliff1993dominance,
  title={Dominance statistics: Ordinal analyses to answer ordinal questions.},
  author={Cliff, Norman},
  journal={Psychological bulletin},
  volume={114},
  number={3},
  pages={494},
  year={1993},
  publisher={American Psychological Association}
}

@incollection{wilcoxon1992individual,
  title={Individual comparisons by ranking methods},
  author={Wilcoxon, Frank},
  booktitle={Breakthroughs in statistics: Methodology and distribution},
  pages={196--202},
  year={1992},
  publisher={Springer}
}

@article{han2022code,
  title={Code smells detection via modern code review: A study of the openstack and qt communities},
  author={Han, Xiaofeng and Tahir, Amjed and Liang, Peng and Counsell, Steve and Blincoe, Kelly and Li, Bing and Luo, Yajing},
  journal={Empirical Software Engineering},
  volume={27},
  number={6},
  pages={127},
  year={2022},
  publisher={Springer}
}

@article{sharma2020empirical,
  title={An empirical investigation on the relationship between design and architecture smells},
  author={Sharma, Tushar and Singh, Paramvir and Spinellis, Diomidis},
  journal={Empirical Software Engineering},
  volume={25},
  number={5},
  pages={4020--4068},
  year={2020},
  publisher={Springer}
}

@article{das2022technical,
  title={Technical debt resulting from architectural degradation and code smells: a systematic mapping study},
  author={Das, Dipta and Maruf, Abdullah Al and Islam, Rofiqul and Lambaria, Noah and Kim, Samuel and Abdelfattah, Amr S and Cerny, Tomas and Frajtak, Karel and Bures, Miroslav and Tisnovsky, Pavel},
  journal={ACM SIGAPP Applied Computing Review},
  volume={21},
  number={4},
  pages={20--36},
  year={2022},
  publisher={ACM New York, NY, USA}
}

@inproceedings{hassan2009predicting,
  title={Predicting faults using the complexity of code changes},
  author={Hassan, Ahmed E},
  booktitle={2009 IEEE 31st international conference on software engineering},
  pages={78--88},
  year={2009},
  organization={IEEE}
}

@article{ehsani2026ai,
  title={Where Do AI Coding Agents Fail? An Empirical Study of Failed Agentic Pull Requests in GitHub},
  author={Ehsani, Ramtin and Pathak, Sakshi and Rawal, Shriya and Mujahid, Abdullah Al and Imran, Mia Mohammad and Chatterjee, Preetha},
  journal={arXiv preprint arXiv:2601.15195},
  year={2026}
}

@article{kamei2012large,
  title={A large-scale empirical study of just-in-time quality assurance},
  author={Kamei, Yasutaka and Shihab, Emad and Adams, Bram and Hassan, Ahmed E and Mockus, Audris and Sinha, Anand and Ubayashi, Naoyasu},
  journal={IEEE Transactions on Software Engineering},
  volume={39},
  number={6},
  pages={757--773},
  year={2012},
  publisher={IEEE}
}

@article{ogenrwot2026ai,
  title={How AI Coding Agents Modify Code: A Large-Scale Study of GitHub Pull Requests},
  author={Ogenrwot, Daniel and Businge, John},
  journal={arXiv preprint arXiv:2601.17581},
  year={2026}
}

@inproceedings{nagappan2005use,
  title={Use of relative code churn measures to predict system defect density},
  author={Nagappan, Nachiappan and Ball, Thomas},
  booktitle={International conference on Software engineering},
  pages={284--292},
  year={2005}
}

@book{fenton2014software,
  title={Software metrics: a rigorous and practical approach},
  author={Fenton, Norman and Bieman, James},
  year={2014},
  publisher={CRC press}
}

@article{misra2018suite,
  title={A suite of object oriented cognitive complexity metrics},
  author={Misra, Sanjay and Adewumi, Adewole and Fernandez-Sanz, Luis and Damasevicius, Robertas},
  journal={IEEE Access},
  volume={6},
  pages={8782--8796},
  year={2018},
  publisher={IEEE}
}

@article{shivashankar2024better,
  title={Better Python Programming for all: With the focus on Maintainability},
  author={Shivashankar, Karthik and Martini, Antonio},
  journal={arXiv preprint arXiv:2408.09134},
  year={2024}
}

@inproceedings{shivashankar2025enhancing,
  title={Enhancing Python Code Maintainability Through Large Language Model-Based Approaches},
  author={Shivashankar, Karthik and Martini, Antonio},
  booktitle={International Conference on Product-Focused Software Process Improvement},
  pages={137--152},
  year={2025},
  organization={Springer}
}

@article{liu2023your,
  title={Is your code generated by chatgpt really correct? rigorous evaluation of large language models for code generation},
  author={Liu, Jiawei and Xia, Chunqiu Steven and Wang, Yuyao and Zhang, Lingming},
  journal={Advances in Neural Information Processing Systems},
  volume={36},
  pages={21558--21572},
  year={2023}
}

@inproceedings{tornhill2022code,
  title={Code red: the business impact of code quality-a quantitative study of 39 proprietary production codebases},
  author={Tornhill, Adam and Borg, Markus},
  booktitle={Proceedings of the International Conference on Technical Debt},
  pages={11--20},
  year={2022}
}

@article{achiam2023gpt,
  title={Gpt-4 technical report},
  author={Achiam, Josh and Adler, Steven and Agarwal, Sandhini and Ahmad, Lama and Akkaya, Ilge and Aleman, Florencia Leoni and Almeida, Diogo and Altenschmidt, Janko and Altman, Sam and Anadkat, Shyamal and others},
  journal={arXiv preprint arXiv:2303.08774},
  year={2023}
}

@article{peng2023impact,
  title={The impact of ai on developer productivity: Evidence from github copilot},
  author={Peng, Sida and Kalliamvakou, Eirini and Cihon, Peter and Demirer, Mert},
  journal={arXiv preprint arXiv:2302.06590},
  year={2023}
}

@book{cohen2006best,
  title={Best kept secrets of peer code review},
  author={Cohen, Jason and Teleki, Steven and Brown, Eric},
  year={2006},
  publisher={Smart Bear Incorporated}
}

@article{purushothaman2005toward,
  title={Toward understanding the rhetoric of small source code changes},
  author={Purushothaman, Ranjith and Perry, Dewayne E},
  journal={IEEE Transactions on Software Engineering},
  volume={31},
  number={6},
  pages={511--526},
  year={2005},
  publisher={IEEE}
}

@article{ziegler2024measuring,
  title={Measuring github copilot's impact on productivity},
  author={Ziegler, Albert and Kalliamvakou, Eirini and Li, X Alice and Rice, Andrew and Rifkin, Devon and Simister, Shawn and Sittampalam, Ganesh and Aftandilian, Edward},
  journal={Communications of the ACM},
  volume={67},
  number={3},
  pages={54--63},
  year={2024},
  publisher={ACM New York, NY, USA}
}

@article{fu2023security,
  title={Security weaknesses of copilot generated code in github},
  author={Fu, Yujia and Liang, Peng and Tahir, Amjed and Li, Zengyang and Shahin, Mojtaba and Yu, Jiaxin and Chen, Jinfu},
  journal={arXiv preprint arXiv:2310.02059},
  year={2023}
}

@inproceedings{wang2025solved,
  title={Are ``Solved Issues'' in {SWE-bench} Really Solved Correctly? An Empirical Study},
  author={Wang, You and Pradel, Michael and Liu, Zhongxin},
  booktitle={Proceedings of the 48th IEEE/ACM International Conference on Software Engineering (ICSE)},
  year={2026},
  doi={10.1145/3744916.3764576}
}

@article{chidamber1994metrics,
  title={A metrics suite for object oriented design},
  author={Chidamber, Shyam R and Kemerer, Chris F},
  journal={IEEE Transactions on software engineering},
  volume={20},
  number={6},
  pages={476--493},
  year={1994},
  publisher={IEEE}
}

@article{henry1981software,
  title={Software structure metrics based on information flow},
  author={Henry, Sallie and Kafura, Dennis},
  journal={IEEE transactions on Software Engineering},
  number={5},
  pages={510--518},
  year={1981},
  publisher={IEEE}
}

@article{nejmeh1988npath,
  title={NPATH: A measure of execution path complexity and its applications},
  author={Nejmeh, Brian A},
  journal={Communications of the ACM},
  volume={31},
  number={2},
  pages={188--200},
  year={1988},
  publisher={ACM New York, NY, USA}
}

@book{lorenz1994object,
  title={Object-oriented software metrics: a practical guide},
  author={Lorenz, Mark and Kidd, Jeff},
  year={1994},
  publisher={Prentice-Hall, Inc.}
}

@article{li2025rise,
  title={The rise of ai teammates in software engineering (se) 3.0: How autonomous coding agents are reshaping software engineering},
  author={Li, Hao and Zhang, Haoxiang and Hassan, Ahmed E},
  journal={arXiv preprint arXiv:2507.15003},
  year={2025}
}

@inproceedings{jin2024pyanalyzer,
  title={Pyanalyzer: An effective and practical approach for dependency extraction from python code},
  author={Jin, Wuxia and Xu, Shuo and Chen, Dawei and He, Jiajun and Zhong, Dinghong and Fan, Ming and Chen, Hongxu and Zhang, Huijia and Liu, Ting},
  booktitle={International Conference on Software Engineering},
  pages={1--12},
  year={2024}
}

@article{noei2025empirical,
  title={An Empirical Study on Release-Wise Refactoring Patterns},
  author={Noei, Shayan and Li, Heng and Zou, Ying},
  journal={Proceedings of the ACM on Software Engineering},
  volume={2},
  number={FSE},
  pages={403--424},
  year={2025},
  publisher={ACM New York, NY, USA}
}

@article{zhan2025just,
  title={Just-in-Time Prediction of Software Architectural Changes Through Commit-Level Analyses},
  author={Zhan, Wenjing and Mo, Ran and Jiang, Yingjie and Wang, Dongyu},
  journal={IEEE Transactions on Software Engineering},
  year={2025},
  publisher={IEEE}
}

@article{deng2025swe,
  title={Swe-bench pro: Can ai agents solve long-horizon software engineering tasks?},
  author={Deng, Xiang and Da, Jeff and Pan, Edwin and He, Yannis Yiming and Ide, Charles and Garg, Kanak and Lauffer, Niklas and Park, Andrew and Pasari, Nitin and Rane, Chetan and others},
  journal={arXiv preprint arXiv:2509.16941},
  year={2025}
}

@inproceedings{bacchelli2013expectations,
  title={Expectations, outcomes, and challenges of modern code review},
  author={Bacchelli, Alberto and Bird, Christian},
  booktitle={International conference on software engineering},
  pages={712--721},
  year={2013},
}

@inproceedings{bafatakis2019python,
  title={Python coding style compliance on stack overflow},
  author={Bafatakis, Nikolaos and Boecker, Niels and Boon, Wenjie and Salazar, Martin Cabello and Krinke, Jens and Oznacar, Gazi and White, Robert},
  booktitle={International Conference on Mining Software Repositories},
  pages={210--214},
  year={2019},
}

@article{vassallo2020developers,
  title={How developers engage with static analysis tools in different contexts},
  author={Vassallo, Carmine and Panichella, Sebastiano and Palomba, Fabio and Proksch, Sebastian and Gall, Harald C and Zaidman, Andy},
  journal={Empirical Software Engineering},
  volume={25},
  number={2},
  pages={1419--1457},
  year={2020},
}

@inproceedings{beller2016analyzing,
  title={Analyzing the state of static analysis: A large-scale evaluation in open source software},
  author={Beller, Moritz and Bholanath, Radjino and McIntosh, Shane and Zaidman, Andy},
  booktitle={International Conference on Software Analysis, Evolution, and Reengineering (SANER)},
  volume={1},
  pages={470--481},
  year={2016},
}

@article{duma2026these,
  title={These Aren't the Reviews You're Looking For How Humans Review AI-Generated Pull Requests},
  author={Duma, Kacper and Wr{\'o}blewski, Patryk and Bobi{\'n}ska, Jagoda and Winiarska, Julia and Przymus, Piotr},
  journal={arXiv preprint arXiv:2605.02273},
  year={2026}
}

@article{he2025speed,
  title={Speed at the Cost of Quality: How Cursor AI Increases Short-Term Velocity and Long-Term Complexity in Open-Source Projects},
  author={He, Hao and Miller, Courtney and Agarwal, Shyam and K{\"a}stner, Christian and Vasilescu, Bogdan},
  journal={arXiv preprint arXiv:2511.04427},
  year={2025}
}

@article{robbes2026agentic,
  title={Agentic much? adoption of coding agents on github},
  author={Robbes, Romain and Matricon, Th{\'e}o and Degueule, Thomas and Hora, Andre and Zacchiroli, Stefano},
  journal={ACM Transactions on Software Engineering and Methodology},
  year={2026},
  publisher={ACM New York, NY}
}

@inproceedings{romano2006appropriate,
  title={Appropriate statistics for ordinal level data: Should we really be using t-test and Cohen’sd for evaluating group differences on the NSSE and other surveys},
  author={Romano, Jeanine and Kromrey, Jeffrey D and Coraggio, Jesse and Skowronek, Jeff},
  booktitle={annual meeting of the Florida Association of Institutional Research},
  volume={177},
  number={34},
  year={2006}
}

@article{yap2011comparisons,
  title={Comparisons of various types of normality tests},
  author={Yap, Bee Wah and Sim, Chiaw Hock},
  journal={Journal of statistical computation and simulation},
  volume={81},
  number={12},
  pages={2141--2155},
  year={2011},
  publisher={Taylor \& Francis}
}

\end{document}